\documentclass[11pt,letterpaper]{article}
\def\arxivpaper{1}
\def\fullpaper{1}
\ifdefined\arxivpaper
\usepackage[margin=1in]{geometry}
\usepackage{times}
\else

\fi

\usepackage{amsmath,amssymb,amsthm,mathtools}
\usepackage{booktabs,array,multirow}
\usepackage{graphicx}
\usepackage{xcolor}
\usepackage{url}
\usepackage{cite}
\ifdefined\arxivpaper
\usepackage[expansion=false]{microtype}
\else
\usepackage{balance}
\fi
\ifdefined\fullpaper
\usepackage[hidelinks,bookmarks=true,bookmarksnumbered=true]{hyperref}

\else

\let\small\normalsize

\AtBeginDocument{}
\fi
\definecolor{draftred}{RGB}{155,28,28}

\newcommand{\TV}{\operatorname{TV}}
\newcommand{\spn}{\operatorname{sp}}
\newcommand{\E}{\mathbb E}
\newcommand{\Prb}{\mathbb P}
\newcommand{\cM}{\mathcal M}
\newcommand{\cP}{\mathcal P}
\newcommand{\cH}{\mathcal H}
\newcommand{\cS}{\mathcal S}
\newcommand{\Reg}{\mathcal R}

\newtheorem{theorem}{Theorem}
\ifdefined\fullpaper
\newtheorem{prelim}{Preliminary Lemma}
\ifdefined\arxivpaper
\allowdisplaybreaks[1]
\else
\fi
\fi
\newtheorem{lemma}{Lemma}
\newtheorem{proposition}{Proposition}
\newtheorem{corollary}{Corollary}
\theoremstyle{definition}
\newtheorem{assumption}{Assumption}

\theoremstyle{remark}

\title{Learning Restless Matchings:\\
Dynamic-Oracle Regret and Efficient Approximation}

\ifdefined\arxivpaper
\author{Bhaskar Krishnamachari \and Mevan Wijewardena}
\date{\small Ming Hsieh Department of Electrical and Computer Engineering\\
University of Southern California, Los Angeles, CA, USA\\
\texttt{bkrishna@usc.edu, mpathira@usc.edu}}
\hypersetup{pdftitle={Learning Restless Matchings: Dynamic-Oracle Regret and Efficient Approximation},pdfauthor={Bhaskar Krishnamachari and Mevan Wijewardena}}
\else
\author{\IEEEauthorblockN{Bhaskar Krishnamachari and Mevan Wijewardena}
\IEEEauthorblockA{Ming Hsieh Department of Electrical and Computer Engineering\\
University of Southern California, Los Angeles, CA, USA\\
bkrishna@usc.edu, mpathira@usc.edu}}

\fi
\begin{document}
\maketitle
\ifdefined\fullpaper
\pagestyle{plain}\thispagestyle{plain}
\fi

\begin{abstract}
We propose Cyclic-Cover Match (CCM) for learning to assign users to channels whose independent Markov states evolve even when unobserved. CCM repeatedly plays matchings that cover all edges, estimates their transition laws, and uses the estimates to plan future assignments. We compare CCM with an optimal scheduler that knows the laws and observes only the edges it selects. Under uniform positivity and contraction, CCM with exact planning has expected regret bounded by $\widetilde O(T^{2/3})$ over $T$ slots, with polynomial statistical dependence on graph size. We also present a computationally efficient learner that combines CCM with Balanced-Price Matching (BPM), which prices the two endpoints of an edge. For uniformly positive chains that either keep their state or redraw it from a fixed distribution, its expected reward is at least one third of the dynamic optimum minus $\widetilde O(T^{2/3})$. Its planning time is polynomial in graph size, input precision, $\log T$, and the numerical mixing parameter $(1-\rho)^{-1}$, where $\rho<1$ bounds one-step contraction. We show that persistent redraw characterizes the positive finite-state Markov chains with monotone separability. On a heterogeneous 24-edge instance, CCM--BPM earns $76.8\%$ of a finite-horizon linear programming (LP) upper bound. Fitted myopic scheduling earns $0.125$ more successes per slot on this instance.
\end{abstract}

\ifdefined\arxivpaper\else
\fi

\section{Introduction}
\ifdefined\fullpaper
We study sequential bipartite matching with unknown Markov transition laws and semi-bandit feedback. Each user receives one channel per slot, and each channel serves at most one user. The scheduler observes only the states of the selected user--channel pairs. Its objective is to maximize expected cumulative reward over a finite horizon.

These channels are \emph{restless}: they evolve during idle slots as well as active ones. Persistent states model burst errors and primary-user occupancy~\cite{gilbert1960,elliott1963,zhao2008myopic,ahmad2010multiplay,kaushik2014primary}. Matching adds a resource constraint: serving one user on a channel makes it unavailable to every other user in that slot. Related assignment constraints arise in switching and scheduling~\cite{mckeown1999switch,tassiulas1992stability}.

CLRMR learns unknown Markov edge rewards with a guarantee against the best fixed assignment~\cite{gai2012clrmr}. The dynamic optimum can be strictly larger. For example, let the four edges of $K_{2,2}$ be independent stationary symmetric binary chains with stay probability $0.9$ and unit reward in the good state. Either fixed assignment earns one expected success per slot. Following two failures in the first slot, repeating the assignment gives $0.2$ expected successes in the next slot, while switching gives one. A policy that switches only after two failures therefore improves on the fixed assignment.

\begin{itemize}
\item \emph{Cyclic-Cover Match (CCM) with exact planning.} On a complete $m$-by-$n$ graph, repeating each of $n$ cover matchings supplies one-step transition samples for all $mn$ edges. A coupling on observed edges bounds how their estimation errors affect future decisions. This gives $\widetilde O(T^{2/3})$ regret to the full dynamic optimum without a statistical factor counting the feasible assignments.
\item \emph{Planning with a known model.} For monotone observation kernels, we extend the balanced-price method of Guha, Munagala, and Shi~\cite{guha2010approx} to partial matchings and obtain one third of the optimal average reward. On $K_{m,n}$ with autonomous channels, filling unmatched users and ignoring filler feedback preserves predictions.
\item \emph{Efficient learning under persistent redraw.} Theorem~\ref{thm:redraw} constructs both a model fit and a finite BPM planner with a one-third benchmark. Proposition~\ref{prop:character} characterizes precisely which positive Markov chains the result covers.
\end{itemize}

\else
We study sequential bipartite matching with unknown Markov transition laws and semi-bandit feedback. Links evolve even while idle, as in models of burst errors and channel occupancy~\cite{gilbert1960,zhao2008myopic}. The scheduler observes only the selected links. For two users and two channels with independent stationary symmetric binary links and stay probability $0.9$, either fixed assignment earns one expected success per slot. After two initial failures, switching gives one expected success next slot, while repeating gives $0.2$.

CCM collects consecutive samples of every link. With exact planning, we bound regret against a dynamic scheduler with the same feedback. With efficient planning, we obtain a one-third benchmark for persistent-redraw channels.
\fi
\ifdefined\fullpaper
The two regret guarantees answer different questions about the same finite-horizon value $V^*$. If $R$ denotes the learner's expected total reward, the identity
\[
 V^*-R=\tfrac23 V^*+(\tfrac13 V^*-R)
\]
shows exactly what the efficient guarantee leaves open. The expression in parentheses can even be negative. Theorem~\ref{thm:main} controls the entire left side with access to an exact planner. Theorem~\ref{thm:redraw} controls the parenthesized term with a polynomial-time implementation.
\paragraph{Guide to the proofs}
The two comparisons in this paper answer different questions. Theorem~\ref{thm:main} asks what learning costs when planning is exact. Theorem~\ref{thm:redraw} asks what guarantee survives when both estimation and scheduling must be efficient. The intermediate planning theorem supplies a certificate that can be evaluated one decision at a time. The following page references link to the corresponding statements.

\begin{center}
\small
\begin{tabular}{@{}p{.72\columnwidth}r@{}}
\toprule
\phantomsection\label{guide:proofs}Question & Page\\
\midrule
\multicolumn{2}{@{}l}{\textit{Learning with exact planning}}\\
How many usable departures are there? & \pageref{lem:estimate}\\
How does a row error affect a matching? & \pageref{lem:tensor}\\
How long can an observation matter? & \pageref{lem:span}\\
Why compare one coordinate at a time? & \pageref{lem:biaspert}\\
What does deploying the fitted policy cost? & \pageref{lem:transfer}\\
How long should exploration last? & \pageref{thm:main}\\
How much history can the planner forget? & \pageref{cor:finite}\\
\midrule
\multicolumn{2}{@{}l}{\textit{Efficient approximation}}\\
When is an edge ready to play? & \pageref{lem:gmsthreshold}\\
Why does a maximal matching suffice? & \pageref{thm:gmsmatching}\\
Does the certificate survive model error? & \pageref{lem:certificate}\\
Which Markov laws admit separation? & \pageref{prop:character}\\
How do fitting and scheduling combine? & \pageref{thm:redraw}\\
\midrule
\multicolumn{2}{@{}l}{\textit{Supplementary arguments}}\\
What if the fitted policy is suboptimal? & \pageref{prop:planning}\\
How many bits do the prices require? & \pageref{app:pricebits}\\
\bottomrule
\end{tabular}
\end{center}
\fi

\section{Related Work}
In the classic restless multi-armed bandit, arms evolve even while idle. Whittle relaxed the per-slot activation budget to an average constraint and used its price to define an index~\cite{whittle1988}. Weber and Weiss gave conditions for the index policy to be asymptotically optimal as the number of arms grows~\cite{weber1990}. In our setting each active edge occupies both a user and a channel.

\emph{Regret benchmarks.} For i.i.d.\ rewards, edge means determine assignment values~\cite{gai2010dyspan,gai2012ton,chen2013combinatorial,kveton2015tight}. For Markov rewards, Tekin and Liu used regenerative cycles to learn the best channel by stationary mean and extended their method to multiple plays~\cite{tekin2011osa,tekin2012restless}. CLRMR obtains nearly logarithmic regret for general combinatorial actions against the best fixed structure~\cite{gai2012clrmr}. Our comparator can change its matching after each observation.

\emph{Action constraints.} For one arm per slot, Tekin and Liu obtain logarithmic strong regret under policy stability and suitable exploration tuning~\cite{tekin2011strong}. Ortner et al.\ obtain $\widetilde O(\sqrt T)$ regret for irreducible arms~\cite{ortner2014}. Posterior sampling gives Bayesian $\widetilde O(\sqrt T)$ bounds under episodic or policy-mapping assumptions~\cite{jung2019episodic,jung2020nonepisodic}; Restless-UCB gives $\widetilde O(T^{2/3})$ for structured single-play chains~\cite{wang2020restlessucb}. CCM observes several edges simultaneously under matching constraints.

\emph{Exploration schedules.} Deterministic sequencing of exploration and exploitation (DSEE) fixes when to collect samples and uses those samples to choose exploitation actions. Prior work applies DSEE to multi-armed bandits~\cite{vakili2013dsee}, restless arms with a best-fixed-set benchmark~\cite{liu2013changing}, and distributed flow scheduling with unknown link costs~\cite{yang2013flow}. CCM holds a matching for consecutive slots to obtain one-step transition samples on every selected edge.

\emph{Planning under matching constraints.} Guha, Munagala, and Shi (GMS) give a factor-two approximation for known monotone bandits sharing an activation budget~\cite{guha2010approx}. Tekin and Liu adapt this approach to learning on binary Markov channels for a single user~\cite{tekin2012approx}. Under matching constraints two eligible edges can compete for either endpoint. Our proof charges both endpoints and uses maximality to account for edges left unserved. The resulting one-slot bound transfers from the fitted model to the true channels.

\ifdefined\fullpaper
The comparisons below separate information from computation. Fixing one assignment removes adaptation even if the transition law is known. A myopic policy adapts to observations but values a decision only through its current reward. The dynamic oracle also values what that decision will reveal. Only the clairvoyant benchmark changes which current states can be seen before the decision.
\fi

\section{Problem Formulation}
\subsection{Restless Markov Matching}
Let $G=(U,V,\mathcal E)$ have users $U$, channels $V$, and $E=|\mathcal E|$ edges. On the complete graph $K_{m,n}$ with $m\le n$, a feasible action $A\in\cM$ matches every user to a distinct channel. Each assignment has $H=m$ edges, the graph has $E=mn$, and the number of feasible assignments is
\begin{equation}
|\cM|=n(n-1)\cdots(n-m+1)=\frac{n!}{(n-m)!}.
\end{equation}
Edge $e$ has an independent autonomous Markov state
\begin{equation}
X_e(t)\in\cS_e,\qquad
\Prb(X_e(t+1)=y\mid X_e(t)=x)=P_e(x,y),
\end{equation}
where $2\le |\cS_e|\le S$.  ``Autonomous'' means the same transition occurs whether or not $e$ is selected.  The known state reward $r_e:\cS_e\to[0,1]$ can incorporate rate, successful packet delivery, or idle-channel availability.

At the start of round $t$, the learner chooses $A_t\in\cM$ before seeing current states.  It receives
\begin{equation}
Y_t=\sum_{e\in A_t}r_e(X_e(t))\in[0,H]
\end{equation}
and observes the state of each selected edge separately. This feedback is called \emph{semi-bandit} feedback. For a matching $A$, write $\cS_A=\prod_{e\in A}\cS_e$ and $X_A(t)=(X_e(t))_{e\in A}$. Its realized value is $x_A=(x_e)_{e\in A}\in\cS_A$. The pre-action history is
\begin{equation}
\cH_t=\sigma(A_1,X_{A_1}(1),\ldots,A_{t-1},X_{A_{t-1}}(t-1)).
\end{equation}

\subsection{Information State and Beliefs}
For each edge, let $s_e$ be its last observed state and $y_e$ the number of transitions since that observation.  Before its first observation, use a distinguished symbol representing a known initial distribution.  The pre-action information label collects these states and ages:
\begin{equation}
z=((s_e,y_e):e\in\mathcal E)\in\mathcal Z.
\end{equation}
Use the product of all state and positive-age pairs, also allowing the unobserved symbol with any nonnegative elapsed time on each edge. This includes hypothetical starting labels.
Under model $P=(P_e:e\in\mathcal E)$, the predicted current law on edge $e$ is
\begin{equation}
b_e^P(z)=\delta_{s_e}P_e^{y_e},                                      \label{eq:belief}
\end{equation}
where $\delta_s$ is point mass at $s$. Before the first observation, propagate the known initial law instead. Given $z,A$, independence gives the observation vector law $\bigotimes_{e\in A}b_e^P(z)$. After seeing $x_A$, the next label $U(z,A,x_A)$ records $(x_e,1)$ on each selected edge and increments ages on the others. Its law $K_P(\cdot\mid z,A)$ is the transition kernel on labels. The expected reward and the expected next value of any bounded function $v$ are
\begin{align}
\bar r_P(z,A)&=\sum_{e\in A}\langle b_e^P(z),r_e\rangle,             \label{eq:barreward}\\
K_P^A v(z)&=\E_P[v(U(z,A,X_A))\mid z,A]\nonumber\\
 &=\sum_{x_A\in\cS_A}\left[\prod_{e\in A} b_e^P(z)(x_e)\right]v(U(z,A,x_A)).
 \label{eq:kernel}
\end{align}
\ifdefined\fullpaper
\paragraph{Why adaptive selection preserves the product law}
Fix a realized history of positive probability. Its likelihood for a collection of hidden paths is the product of the action probabilities given the recorded prefixes and the indicators that the selected coordinates match the recorded observations. The action factors are constants once the history is fixed. Each indicator concerns just one edge at one time. Multiplying the independent path laws by these indicators and normalizing therefore preserves independence across edges. Histories giving the same label induce the same product of predictions by the Markov property. For instance, observing $x$ at slot $s$ gives $\delta_xP_e$ at $s+1$ and $\delta_xP_e^3$ at $s+3$ if the two intervening decisions skip the edge. Until its first observation the corresponding prediction at slot $t$ uses the initial law advanced $t-1$ steps.
\subsection{Four Oracles and Strong Regret}

\begin{enumerate}
\item A \emph{full-state clairvoyant oracle} sees every $X_e(t)$ before acting.  It has strictly more information than the learner; sublinear regret to it is generally impossible because unobserved current innovations cannot be predicted.
\item The \emph{same-information dynamic oracle} knows $P$ but observes only the edges in the matchings that it selects.  It may switch matchings as a function of its own history $\cH_t^\pi$.
\item A \emph{myopic matching oracle} solves $\max_{A\in\cM}\bar r_P(z,A)$ each round.  It ignores future information and may be strictly suboptimal.
\item A \emph{static oracle} uses one matching maximizing stationary mean reward for every round.  This is the CLRMR comparator.
\end{enumerate}
\else
\subsection{Strong Regret}
The dynamic oracle knows $P$ and can sacrifice immediate reward for future information. A myopic rule maximizes only the current expected reward. Neither sees unselected states.
\fi
We measure regret against the same-information dynamic oracle. Both policies start at $z_1$ and obey the same feedback rule. Each sees the outcomes of its own selected edges, so different actions can produce different histories. Let $\Pi$ be the randomized policies based on such histories. The oracle's value is
\begin{equation}
V_{P,T}^*(z_1)=\sup_{\pi\in\Pi}\E_P^\pi\!\left[\sum_{t=1}^T Y_t\mid z_1\right],             \label{eq:comparator}
\end{equation}
and the regret of learner $\pi$ is
\begin{equation}
\Reg_T(P)=V_{P,T}^*(z_1)-\E_P^{\pi}\!\left[\sum_{t=1}^T Y_t\right].                         \label{eq:regret}
\end{equation}

\subsection{Regularity Assumptions}
\begin{assumption}[Uniform component regularity]\label{ass:regularity}
Let $\cP$ be the known admissible class of models. Each $Q=(Q_e:e\in\mathcal E)\in\cP$ specifies one transition matrix $Q_e$ on $\cS_e$ per edge. Assume $P\in\cP$ and fix a nearest feasible fit in maximum row TV for every empirical input. Closedness of $\cP$ suffices by compactness. For every $Q\in\cP$, edge $e$, and states $x,y$,
\begin{equation}
Q_e(x,y)\ge p_0>0,
\quad
\operatorname{Dob}(Q_e)\le\rho<1.
\end{equation}
The \emph{Dobrushin coefficient} $\operatorname{Dob}(Q_e)=\max_{x,x'}\TV(Q_e(x,\cdot),Q_e(x',\cdot))$ is the largest total variation (TV) distance between two rows. We use $\TV(\mu,\nu)=\frac12\sum_j|\mu(j)-\nu(j)|$. For two state laws $\mu,\nu$, one transition satisfies
\[
 \TV(\mu Q_e,\nu Q_e)\le\operatorname{Dob}(Q_e)\TV(\mu,\nu).
\]
Write $\Lambda=(1-\rho)^{-1}$ for the sum of the geometric contraction bounds.
\end{assumption}

\begin{assumption}[Dynamic planning access]\label{ass:planner}
Lemma~\ref{lem:span} supplies a bounded optimal bias (relative value function) whose value changes by at most $\Lambda$ when one edge label changes. Given $Q$, we assume access to a planner that returns a maximizing action at each label for that bias in~\eqref{eq:ACOE}.
\end{assumption}

The projection and tuned exploration budget use known bounds $S,p_0,\rho$. Positivity implies contraction at most $1-|\cS_e|p_0$ and excludes zero transitions, including those of nearest-neighbor birth--death chains on three or more states. A separately known $\rho$ may sharpen the bound.

\section{Cyclic-Cover Match and the Dynamic Oracle}\label{sec:policy}
\subsection{Cyclic Matching Cover}
Index users by $i\in\{0,\ldots,m-1\}$ and channels by $j\in\{0,\ldots,n-1\}$.  For $c=0,\ldots,n-1$, let
\begin{equation}
M_c=\{(i,(i+c)\bmod n):i=0,\ldots,m-1\}.                              \label{eq:cover}
\end{equation}
\ifdefined\fullpaper
For fixed $c$, two users assigned the same channel would differ by a multiple of $n$. Their indices differ by less than $n$, so they coincide. Conversely, the unique block for $(i,j)$ is $c=(j-i)\bmod n$. Thus even for $m<n$ each edge has one block. The observations in that block overlap in adjacent pairs. A pair contributes a departure from $x$ only if its first state is $x$, which explains the random denominator in Lemma~\ref{lem:estimate}.
\fi
These $C=n$ matchings partition all $E=mn$ edges.  Playing each cover matching for $q+1$ \emph{consecutive} rounds provides $q$ one-step transitions for each of its edges.  If the cover were merely cycled one round at a time, an edge would be observed every $C$ rounds and the data would identify $P_e^C$, not $P_e$; stochastic roots need not be unique.

The storage cost is $O(ES^2)$ for transition counts and $O(E)$ for last-state/age labels.  Cover construction and counting are polynomial. Projection cost depends on $\cP$.  For a noncomplete bipartite graph, K\H{o}nig's edge-coloring theorem supplies at most $\Delta(G)$ color-class matchings if partial matchings are feasible or can be padded by dummy edges.

\subsection{Exact Dynamic Belief-Policy Oracle}\label{sec:oracle}
For a known model $Q$, choosing $A$ earns $\bar r_Q(z,A)$ and produces the next label in~\eqref{eq:kernel}. With $\ell$ slots remaining, backward induction gives $V_{Q,0}=0$ and
\begin{equation}
 V_{Q,\ell}(z)=\max_{A\in\cM}
 \{\bar r_Q(z,A)+K_Q^A V_{Q,\ell-1}(z)\}.                 \label{eq:finiteDP}
\end{equation}
At $Q=P$ this gives the finite-horizon comparator~\eqref{eq:comparator}. CCM exploits a fitted model using its average-reward optimality equation (ACOE):
\begin{equation}
 g_Q+h_Q(z)=\max_{A\in\cM}
 \{\bar r_Q(z,A)+K_Q^A h_Q(z)\}.                           \label{eq:ACOE}
\end{equation}
\ifdefined\fullpaper
At one remaining slot, $V_{Q,0}=0$ makes the finite-horizon choice myopic. With two slots left, the second term is the expected best one-slot reward after seeing the chosen edges. A different first assignment can change that expectation even though all physical paths evolve autonomously. To compare a stationary rule to this horizon-dependent optimum we will use~\eqref{eq:bridge}, uniformly in the starting label.
Both equations add immediate reward to the conditional expected next value. In~\eqref{eq:ACOE}, $g_Q$ is the optimal average reward per slot and the bias $h_Q$ measures the effect of the initial label. The \emph{span} $\spn(v)=\sup_z v(z)-\inf_z v(z)$ measures the largest variation of $v$ across labels. For the bias of Lemma~\ref{lem:span}, fix a selector $\pi_Q$ that assigns to each $z$ a maximizing action in~\eqref{eq:ACOE}. Assumption~\ref{ass:planner} gives CCM access to this selector. Figure~\ref{fig:algorithm} uses it with $Q=\widehat P$. Table~\ref{tab:notation} collects the notation used in planning and in the regret bounds.

Even if the planner records every observation older than $D$ slots as $D$ slots old, the joint label count can grow as $(1+SD)^E$. For a single slot the Hungarian algorithm maximizes expected immediate reward~\cite{kuhn1955hungarian}. With several slots left, today's assignment also determines which edges will be observed. Section~\ref{sec:indexmatching} exploits the local edge structure to avoid joint backward induction.
\else
Here $g_Q$ is the optimal average reward and $h_Q$ the bias, with $\spn(h_Q)=\sup h_Q-\inf h_Q$. A maximizing selector $\pi_Q$ in~\eqref{eq:ACOE} accounts for future observations, whereas the Hungarian algorithm~\cite{kuhn1955hungarian} maximizes immediate reward. Even capping ages at $D$ leaves exponentially many joint labels. Figure~\ref{fig:algorithm} summarizes CCM.
\fi
\ifdefined\fullpaper
\begin{table}[t]
\centering
\caption{Notation for observations, planning and regret.}\label{tab:notation}
\begin{tabular}{@{}l >{\raggedright\arraybackslash}p{0.61\columnwidth}@{}}
\toprule
Symbol & Meaning\\
\midrule
$E,H,C$ & Number of edges, edges per full assignment, and matchings in the exploration cover\\
$P,Q,\widehat P$ & True model, candidate model, and fitted model\\
$z,\ b_e^Q(z)$ & Pre-action label and predicted state law of edge $e$\\
$x_A,\ U(z,A,x_A)$ & Observed states on $A$ and the resulting next label\\
$\bar r_Q(z,A),\ K_Q^A v(z)$ & Expected reward and expected next value under $Q$\\
$V^*_{P,T},\ g_Q,\ h_Q$ & Optimal $T$-slot reward under $P$; optimal gain and bias under $Q$\\
$\spn(h_Q),\ \pi_Q(z)$ & Bias span and a maximizing action at $z$\\
$\Delta(P,Q),\ \beta$ & Maximum row error and its confidence radius\\
$\rho,\ \Lambda$ & Contraction bound and its geometric sum $1/(1-\rho)$\\
\bottomrule
\end{tabular}
\end{table}
\fi

\begin{figure*}[t]
\centering
\fbox{\begin{minipage}{0.94\textwidth}
\textbf{CCM$(T,q)$}

\emph{Exploration.} For $c=0,\ldots,C-1$, play $M_c$ for $q+1$ consecutive rounds.  Retain the $q$ observed one-step pairs for every $e\in M_c$.

\emph{Estimation.} Form empirical transition rows and project them onto $\cP$ in maximum row total variation, producing $\widehat P=(\widehat P_e:e\in\mathcal E)$.

\emph{Dynamic exploitation.} Obtain the maximizing selector $\pi_{\widehat P}$ using Assumption~\ref{ass:planner}. In each remaining slot choose $A_t=\pi_{\widehat P}(z_t)$, observe $x_{A_t}$, and set $z_{t+1}=U(z_t,A_t,x_{A_t})$.

\emph{Anytime form.} In dyadic epoch $j$ of nominal length $L_j=2^j$, collect a fresh block of $q_j=\lceil(L_j/C)^{2/3}\rceil$ consecutive transitions per edge through the cover, re-estimate, and exploit for the remainder. Stop at the epoch boundary even during a cover.
\end{minipage}}
\caption{The proposed frequentist policy.  Exploration and exploitation blocks grow deterministically, following deterministic sequencing of exploration and exploitation (DSEE).}
\label{fig:algorithm}
\end{figure*}

\section{Regret Analysis}\label{sec:analysis}
How long should the scheduler explore? For fixed graph and mixing parameters, obtaining $q$ transitions per edge costs order $q$ slots. The resulting estimation error costs order $T/\sqrt q$ in exploitation, up to logarithms. Balancing these terms gives the $T^{2/3}$ rate. To track how error accumulates over one matching, measure the largest transition-row discrepancy across edges:
\begin{equation}
\Delta(P,Q)=\max_{e\in\mathcal E}\max_{x\in\cS_e}\TV(P_e(x,\cdot),Q_e(x,\cdot)).   \label{eq:distance}
\end{equation}

\ifdefined\fullpaper
\subsection{Preliminary lemmas}
\begin{prelim}[Conditional Hoeffding]\label{pre:hoeff}
Let $\mathcal G$ be a sigma algebra. Suppose $\E[Z\mid\mathcal G]=0$ and $a\le Z\le b$ almost surely, where $a$ and $b$ are $\mathcal G$-measurable. Then, for every $\theta\in\mathbb R$,
\[
 \E[e^{\theta Z}\mid\mathcal G]\le
 \exp\left(\frac{\theta^2(b-a)^2}{8}\right)\quad\text{almost surely}.
\]
\end{prelim}
\begin{proof}
The endpoints are known when we condition. The conditional mean lies between them, so $a\le0\le b$. On $a=b$ we have $Z=0$. Otherwise put $d=b-a$, $p=-a/d$ and $s=\theta d$. Convexity bounds the exponential on the interval by the line through its endpoint values:
\[
 e^{\theta Z}\le \frac{b-Z}{d}e^{\theta a}
                      +\frac{Z-a}{d}e^{\theta b}.
\]
Taking conditional expectations replaces the two weights by $1-p$ and $p$. Thus the logarithm of our upper bound is
\[
 \psi(s)=\log(1-p+p e^s)-ps.
\]
We have $\psi(0)=\psi'(0)=0$. For $u=p e^s/(1-p+p e^s)$, differentiation gives
$\psi''(s)=u(1-u)\le1/4$. Taylor's formula with its integral remainder gives, for either sign of $s$,
\[
 \psi(s)=s^2\int_0^1(1-t)\psi''(ts)\,dt\le s^2/8.
\]
Exponentiating proves the claim. All computations may first be restricted to the events $|a|+|b|\le n$, $d\ge1/n$ and then extended by taking their union.
\end{proof}

\begin{prelim}[Maximal coupling of finite distributions]\label{pre:couple}
Let $p$ and $q$ be probability distributions on a finite set $S$. There is a joint distribution $C(u,v)$ on $S\times S$ such that
\[
 \sum_v C(u,v)=p(u),\qquad \sum_u C(u,v)=q(v),
\]
and
\[
 \sum_{u\ne v} C(u,v)=\TV(p,q).
\]
Moreover, one can generate a pair with joint law $C$ by first observing $v$ with distribution $q$ and then generating $u$ with conditional probability $C(u,v)/q(v)$ whenever $q(v)>0$.
\end{prelim}
\begin{proof}
Set $c_y=\min\{p(y),q(y)\}$ and
\[
 d=1-\sum_{y\in S}c_y=\TV(p,q).
\]
If $d>0$, define
\[
 C(u,v)=\mathbf1\{u=v\}c_u+
 \frac{(p(u)-c_u)(q(v)-c_v)}{d}.
\]
Since $\sum_u(p(u)-c_u)=\sum_v(q(v)-c_v)=d$, summing this expression over $v$ gives $p(u)$, and summing it over $u$ gives $q(v)$. For each $y$, at least one of $p(y)-c_y$ and $q(y)-c_y$ is zero. Hence $C(y,y)=c_y$, so
\[
 \sum_{u\ne v}C(u,v)=1-\sum_y C(y,y)=1-\sum_y c_y=d.
\]
If $d=0$, then $p=q$. Set $C(u,v)=\mathbf1\{u=v\}p(u)$ instead.

Finally, the second marginal of $C$ is $q$. Thus, when $q(v)>0$, the numbers $C(u,v)/q(v)$ sum to one over $u$ and define the stated conditional sampling rule. Values of this rule when $q(v)=0$ are immaterial.
\end{proof}

\begin{prelim}[Dobrushin contraction]\label{pre:dob}
Let $Q$ be a transition matrix on a finite state space $S$, and suppose
\[
 \max_{x,y\in S}\TV\big(Q(x,\cdot),Q(y,\cdot)\big)\le\rho.
\]
Then, for any probability distributions $p,q$ on $S$,
\[
 \TV(pQ,qQ)\le\rho\,\TV(p,q).
\]
Consequently, for any states $x,y$ and integer $d\ge0$,
\[
 \TV(\delta_xQ^d,\delta_yQ^d)\le\rho^d\TV(\delta_x,\delta_y)\le\rho^d.
\]
\end{prelim}
\begin{proof}
For a distribution $p$ and a subset $F\subseteq S$, write
\[
 (pQ)(F)=\sum_{u\in S}p(u)Q(u,F),\quad
 Q(u,F)=\sum_{v\in F}Q(u,v).
\]
Fix $p,q$, and put $m=\TV(p,q)$. If $m=0$, then $p=q$, so the first inequality is immediate.

Suppose $m>0$. Define two distributions
\[
 \alpha(u)=\frac{(p(u)-q(u))_+}{m},\qquad
 \beta(u)=\frac{(q(u)-p(u))_+}{m}.
\]
Indeed, the positive entries of $p-q$ sum to $m$, as do the positive entries of $q-p$. Moreover,
\[
 p(u)-q(u)=m\big(\alpha(u)-\beta(u)\big).
\]
For any $F\subseteq S$, we therefore have
\begin{align*}
 &(pQ)(F)-(qQ)(F)\\
 &\quad=m\sum_u\big(\alpha(u)-\beta(u)\big)Q(u,F)\\
 &\quad=m\sum_{u,v}\alpha(u)\beta(v)\big(Q(u,F)-Q(v,F)\big).
\end{align*}
The second equality holds because $\sum_u\alpha(u)=\sum_v\beta(v)=1$. By the assumption on $Q$,
\[
 |Q(u,F)-Q(v,F)|\le\TV\big(Q(u,\cdot),Q(v,\cdot)\big)\le\rho.
\]
Hence
\[
 |(pQ)(F)-(qQ)(F)|\le m\rho\sum_{u,v}\alpha(u)\beta(v)=m\rho.
\]
Taking the maximum over $F$ proves $\TV(pQ,qQ)\le\rho\,\TV(p,q)$.

Finally, apply this inequality repeatedly:
\begin{align*}
 \TV(\delta_xQ^d,\delta_yQ^d)&\le\rho\,\TV(\delta_x Q^{d-1},\delta_y Q^{d-1})\\
 &\le\cdots\le\rho^d\TV(\delta_x,\delta_y)\le\rho^d.
\end{align*}
For $d=0$, the same statement holds with $Q^0$ equal to the identity matrix.
\end{proof}

\begin{prelim}[Expectation difference and total variation]\label{pre:tv}
Let $p,q$ be distributions on the same finite set and let the range of $f$ lie in an interval of length $D$. Then
\begin{equation}
 \left|\sum_y(p(y)-q(y))f(y)\right|\le D\,\TV(p,q).\label{eq:tvtest}
\end{equation}
\end{prelim}
\begin{proof}
Put $a=\min_y f(y)$ and $v=p-q$. Write $v_+(y)=\max\{v(y),0\}$ and $v_-(y)=\max\{-v(y),0\}$. Since $\sum_y v(y)=0$ and $v_++v_-=|v|$, each part has mass $\TV(p,q)$. Subtracting $a$ from $f$ leaves the signed sum unchanged. As $0\le f-a\le D$,
\[
 -D\sum_y v_-(y)\le\sum_y v(y)(f(y)-a)\le D\sum_y v_+(y).
\]
Substitution gives both sides of the claim, including the constant case $D=0$.
\end{proof}
\subsection{Uniform transition estimation}
Let $\mathcal E$ be the edge set and $E=|\mathcal E|$. Edge $e$ has a finite state space $\cS_e$. Set $S=\max_e|\cS_e|$. The true transition model is $P=(P_e:e\in\mathcal E)\in\cP$, where $\cP$ is the admissible model class. Assume $P_e(x,y)\ge p_0>0$ for every $e$ and $x,y\in\cS_e$ (Assumption~\ref{ass:regularity}). During its cover block, edge $e$ is played in $q+1$ consecutive slots, yielding observations $X_{e,0},X_{e,1},\ldots,X_{e,q}$ and exactly $q$ adjacent pairs $(X_{e,i},X_{e,i+1})$, $0\le i<q$.

For $x,y\in\cS_e$, define the observed departure and transition counts
\begin{align}
 N_e(x)&=\sum_{i=0}^{q-1}\mathbf1\{X_{e,i}=x\},\nonumber\\
 C_e(x,y)&=\sum_{i=0}^{q-1}\mathbf1\{X_{e,i}=x,X_{e,i+1}=y\}.\label{eq:counts}
\end{align}
Thus $N_e(x)=\sum_y C_e(x,y)$. Define every entry of the empirical transition matrix by
\begin{equation}
 \widetilde P_e(x,y)=
 \begin{cases}C_e(x,y)/N_e(x),&N_e(x)>0,\\
 \mathbf1\{y=x\},&N_e(x)=0.
 \end{cases}\label{eq:empirical}
\end{equation}
The second line specifies the paper's arbitrary zero-count row, a point mass at $x$. In particular, $\widetilde P_e$ is a stochastic matrix even when some states are not visited.

For probability laws $\mu,\nu$ on a common finite set, and for any two collections of stochastic matrices $Q=(Q_e)$ and $R=(R_e)$ on the respective edge state spaces, define
\begin{align*}
 \TV(\mu,\nu)&=\tfrac12\sum_y|\mu(y)-\nu(y)|,\\
 \Delta(Q,R)&=\max_{e\in\mathcal E}\max_{x\in\cS_e}\TV\big(Q_e(x,\cdot),R_e(x,\cdot)\big).
\end{align*}
The definition of $\Delta$ also applies when one argument is $\widetilde P$, which need not belong to $\cP$. Assume the minimum below is attained and choose any
\begin{equation}
 \widehat P\in\arg\min_{Q\in\cP}\Delta(\widetilde P,Q).\label{eq:project}
\end{equation}

\begin{lemma}[Uniform transition estimation]\label{lem:estimate}
For $0<\delta<1$, if
\begin{equation}
 q\ge16p_0^{-1}\log\frac{4ES}{\delta},\label{eq:minimumq}
\end{equation}
then the projected CCM estimate satisfies, with probability at least $1-\delta$,
\begin{equation}
 \Delta(P,\widehat P)\le\beta(q,\delta):=
 4\sqrt{\frac{S+\log(2ES/\delta)}{p_0q}}.\label{eq:confidence}
\end{equation}
The union covers at most $ES$ transition rows.
\end{lemma}
\begin{proof}
Fix $0<\delta<1$, an edge $e$, and an origin state $x\in\cS_e$. For this proof abbreviate $X_i=X_{e,i}$. $X_0$ may have any distribution. For $i=0,\ldots,q-1$ set
\[
 I_i=\mathbf1\{X_i=x\},\qquad N=\sum_{i=0}^{q-1}I_i=N_e(x).
\]
Thus $N$ is exactly the number of observed transitions $(X_i,X_{i+1})$ whose origin is $x$. For a destination set $F\subseteq\cS_e$, let
\begin{align*}
 p_F&=P_e(x,F)=\sum_{y\in F}P_e(x,y),\\
 M_F&=\sum_{i=0}^{q-1} I_i\big(\mathbf1\{X_{i+1}\in F\}-p_F\big).
\end{align*}
Indeed, $\sum_{y\in F} C_e(x,y)=\sum_{i=0}^{q-1}I_i\mathbf1\{X_{i+1}\in F\}$ (see the definition of $C_e$ in~\eqref{eq:counts}). Thus, when $N>0$, the definition~\eqref{eq:empirical} gives the exact identity
\begin{equation}
 \widetilde P_e(x,F)-P_e(x,F)=\frac{M_F}{N}.\label{eq:ratio}
\end{equation}
The sums start at $i=0$ because $(X_0,X_1)$ is the first eligible transition. Only the lower bound on the count below omits $i=0$, since the law of $X_0$ is unrestricted.

\medskip\noindent\emph{Visits to the origin state.}
Put $N'=\sum_{i=1}^{q-1}I_i$, so $N\ge N'$, and let $\mathcal F_i=\sigma(X_0,\ldots,X_i)$ be the sigma algebra generated by the observations of this edge through index $i$. For $1\le i<q$, the Markov property and the positivity assumption imply
\[
 \E[I_i\mid\mathcal F_{i-1}]=\Pr(X_i=x\mid\mathcal F_{i-1})
 =P_e(X_{i-1},x)\ge p_0 .
\]
For any $\lambda>0$, because $I_i$ is a zero--one variable,
\begin{align*}
 &\E[e^{-\lambda I_i}\mid\mathcal F_{i-1}]\\
 &=e^{-\lambda}\Pr(I_i=1\mid\mathcal F_{i-1})+\Pr(I_i=0\mid\mathcal F_{i-1})\\
 &=e^{-\lambda}\E[I_i\mid\mathcal F_{i-1}]+[1-\E[I_i\mid\mathcal F_{i-1}]]\\
 &=1-(1-e^{-\lambda})\E[I_i\mid\mathcal F_{i-1}]\\
 &\le1-p_0(1-e^{-\lambda})\le\exp\{-p_0(1-e^{-\lambda})\}.
\end{align*}
The final inequality is $1-v\le e^{-v}$. Applying conditional expectation successively for $i=q-1,q-2,\ldots,1$ yields
\begin{equation}
 \E[e^{-\lambda N'}]\le\exp\{-p_0(q-1)(1-e^{-\lambda})\}.\label{eq:visitsmgf}
\end{equation}
Set $\mu=p_0(q-1)$ and $k=\mu/2$. Markov's inequality applied to $e^{-\lambda N'}$, followed by~\eqref{eq:visitsmgf}, gives
\begin{align*}
 \Pr(N'<k)&\le\Pr(e^{-\lambda N'}>e^{-\lambda k})\\
 &\le\exp\{\lambda k-\mu(1-e^{-\lambda})\}.
\end{align*}
Take $\lambda=\log 2$. The exponent becomes $-\mu(1-\log 2)/2\le-\mu/8$. Since $N\ge N'$,
\begin{equation}
 \Pr(N<k)\le\exp\{-p_0(q-1)/8\}.\label{eq:visits}
\end{equation}

\medskip\noindent\emph{Conditional concentration at the random departure count.}
For fixed $F$ write $D_i=I_i(\mathbf1\{X_{i+1}\in F\}-p_F)$. Hence $M_F=\sum_{i=0}^{q-1}D_i$. Since $I_i$ and $X_i$ are $\mathcal F_i$-measurable,
\begin{align*}
 &\E[D_i\mid\mathcal F_i]\\
 &=I_i\big(P_e(X_i,F)-P_e(x,F)\big)\\
 &=\begin{cases}
 P_e(x,F)-P_e(x,F)=0,&\text{if } I_i=1\text{ (so }X_i=x\text{)},\\
 0,&\text{if }I_i=0.
 \end{cases}
\end{align*}
Moreover,
\[
 -I_i p_F\le D_i\le I_i(1-p_F).
\]
Conditional on $\mathcal F_i$, both endpoints are known, and the interval containing $D_i$ has length
\[
 I_i(1-p_F)-(-I_i p_F)=I_i.
\]
Conditional Hoeffding's lemma (Preliminary Lemma~\ref{pre:hoeff}) therefore gives, for every $\theta>0$,
\begin{equation}
 \E\left[\left.\exp\left\{\theta D_i-\frac{\theta^2}{8}I_i\right\}\right|\mathcal F_i\right]\le1.\label{eq:increment}
\end{equation}
For $j=0,\ldots,q$, define
\[
 Z_j=\exp\left\{\theta\sum_{i=0}^{j-1}D_i-\frac{\theta^2}{8}\sum_{i=0}^{j-1}I_i\right\},\qquad Z_0=1 .
\]
Here $Z_j$ is $\mathcal F_j$-measurable, and~\eqref{eq:increment} gives $\E[Z_{i+1}\mid\mathcal F_i]\le Z_i$. Iterating the tower property yields $\E Z_q\le Z_0=1$, which is
\begin{equation}
 \E\left[\exp\left\{\theta M_F-\frac{\theta^2}{8}N\right\}\right]\le1.\label{eq:super}
\end{equation}
Fix $r>0$. Set $\theta=4r$. On the event $\{M_F\ge rN,N\ge k\}$ (recall that $k=\mu/2=p_0(q-1)/2$), the exponent in~\eqref{eq:super} is at least
\[
 4r(rN)-\frac{(4r)^2}{8}N=2r^2N\ge2r^2k .
\]
Markov's inequality and~\eqref{eq:super} give
\begin{align}
 &\Pr(M_F\ge rN,N\ge k)\nonumber\\
 &\le\Pr\left(\theta M_F-\frac{\theta^2}{8}N\ge2r^2k\right)\nonumber\\
 &\le\Pr\left(\exp\left\{\theta M_F-\frac{\theta^2}{8}N\right\}\ge\exp\{2r^2k\}\right)
 \nonumber\\
 &\le e^{-2kr^2}.\label{eq:subset}
\end{align}
For every $F\subseteq\cS_e$, its complement satisfies $M_{F^c}=-M_F$, because both $P_e(x,\cdot)$ and $\widetilde P_e(x,\cdot)$ are probability distributions. Hence, the same bound applied to $F^c$ also gives
\begin{align*}
 \Pr(M_F\le-rN,N\ge k)
 &=\Pr(M_{F^c}\ge rN,N\ge k)\\
 &\le e^{-2kr^2}.
\end{align*}

\medskip\noindent\emph{Uniform bound and projection.}
For probability distributions $\mu,\nu$ on $\cS_e$, let $F_+=\{y:\mu(y)>\nu(y)\}$. Since $\sum_y(\mu(y)-\nu(y))=0$,
\begin{align*}
 \TV(\mu,\nu)&=\frac12\sum_y|\mu(y)-\nu(y)|\\
 &=\sum_{y\in F_+}(\mu(y)-\nu(y))\\
 &=\max_{F\subseteq\cS_e}\big(\mu(F)-\nu(F)\big).
\end{align*}
On $\{N\ge k\}$, we have $N>0$ and~\eqref{eq:ratio} consequently gives
\[
 \TV\big(\widetilde P_e(x,\cdot),P_e(x,\cdot)\big)
 =\max_{F\subseteq\cS_e}\frac{M_F}{N}.
\]
Hence,
\begin{align*}
 &\Pr\big(\TV(\widetilde P_e(x,\cdot),P_e(x,\cdot))>r\big)\\
 &=\Pr(\TV>r,N<k)+\Pr(\TV>r,N\ge k)\\
 &\le\Pr(N<k)+\Pr(\exists F\subseteq\cS_e:M_F>rN,N\ge k)\\
 &\le\Pr(N<k)+\sum_{F\subseteq\cS_e}\Pr(M_F\ge rN,N\ge k)\\
 &\le e^{-p_0(q-1)/8}+2^{|\cS_e|}e^{-2kr^2},
\end{align*}
where the last inequality follows from~\eqref{eq:visits} and~\eqref{eq:subset}.

There are $\sum_{e\in\mathcal E}|\cS_e|\le ES$ rows, and $|\cS_e|\le S$. Applying the preceding bound to each row and taking a union bound gives
\begin{align}
 &\Pr\left(\max_{e\in\mathcal E}\max_{x\in\cS_e}\TV\big(\widetilde P_e(x,\cdot),P_e(x,\cdot)\big)>r\right)\nonumber\\
 &\le\sum_{e\in\mathcal E}\sum_{x\in\cS_e}\Pr\big(\TV(\widetilde P_e(x,\cdot),P_e(x,\cdot))>r\big)\nonumber\\
 &\le ES e^{-p_0(q-1)/8}+ES\,2^S e^{-2kr^2}.\label{eq:union}
\end{align}
Set
\[
 r^2=\frac{\log(2ES\,2^S/\delta)}{2k}
 =\frac{\log(2ES\,2^S/\delta)}{p_0(q-1)}.
\]
Then the second term in~\eqref{eq:union} equals $\delta/2$. If $q\ge(16/p_0)\log(4ES/\delta)$, then $q\ge2$ and
\[
 \frac{p_0(q-1)}8\ge\frac{p_0q}{16}\ge\log\frac{4ES}{\delta}.
\]
The first term in~\eqref{eq:union} is therefore at most $\delta/4$. It follows that, with probability at least $1-\delta$,
\[
 \Delta(P,\widetilde P)\le r .
\]
On this event, $P\in\cP$ is feasible in the minimization~\eqref{eq:project} that defines $\widehat P$. Thus
\[
 \Delta(\widetilde P,\widehat P)\le\Delta(\widetilde P,P)\le r .
\]
For every $e$ and $x$, the triangle inequality gives
\begin{align*}
 &\TV\big(P_e(x,\cdot),\widehat P_e(x,\cdot)\big)\\
 &\le\TV\big(P_e(x,\cdot),\widetilde P_e(x,\cdot)\big)
    +\TV\big(\widetilde P_e(x,\cdot),\widehat P_e(x,\cdot)\big)\\
 &\le2r .
\end{align*}
Taking the maximum over $e$ and $x$ yields $\Delta(P,\widehat P)\le2r$. Finally, $q-1\ge q/2$ and
\[
 S\log 2+\log(2ES/\delta)\le S+\log(2ES/\delta),
\]
so
\[
 2r\le4\sqrt{\frac{S+\log(2ES/\delta)}{p_0q}},
\]
which establishes the lemma.
\end{proof}
\else
For an unseen edge, its age counts transitions since the initial law. Thus the initial prediction also evolves during exploration. For an unvisited origin use a point mass there, or a uniform row for the redraw learner.

\begin{lemma}[Uniform transition estimation]\label{lem:estimate}
For $0<\delta<1$ and $q\ge16p_0^{-1}\log(4ES/\delta)$, with probability at least $1-\delta$,
\begin{equation}
\Delta(P,\widehat P)\le
\beta(q,\delta):=4\sqrt{\frac{S+\log(2ES/\delta)}{p_0q}}. \label{eq:confidence}
\end{equation}
The union covers at most $ES$ rows.
\end{lemma}
\noindent\emph{Argument.} For one edge's block $X_0,\ldots,X_q$, fix an origin $x$ and a destination set $F$. Put $I_i=\mathbf1\{X_i=x\}$. The departure count and centered count into $F$ are
\[
 N=\sum_{i=0}^{q-1}I_i,\qquad
 M_F=\sum_{i=0}^{q-1}I_i\big(\mathbf1\{X_{i+1}\in F\}-P_e(x,F)\big),
\]
where $P_e(x,F)$ is the row mass of $F$. Each of the last $q-1$ origins visits $x$ with conditional probability at least $p_0$. Thus for $k=p_0(q-1)/2$, conditional Chernoff gives $\Pr(N<k)\le e^{-k/4}$. Given the history through $X_i$, the centered increment has mean zero and range length $I_i$. Hoeffding's lemma at $4r$ bounds its conditional exponential moment by $e^{2r^2 I_i}$. Iterating gives $\E\exp(4rM_F-2r^2N)\le1$, so $\Pr(M_F\ge rN,N\ge k)\le e^{-2kr^2}$. Take $r=\beta/2$. Union over at most $ES$ rows and $2^S$ subsets per row, including complements. The failure probability is at most $ES(e^{-k/4}+2^Se^{-2kr^2})\le\delta$. Projection at most doubles the error since $P$ is feasible.
\fi

\ifdefined\fullpaper
\subsection{Prediction and matching tensorization}
\begin{lemma}[Prediction and matching tensorization]\label{lem:tensor}
Let $P,Q\in\cP$, and put
\begin{equation}
 \epsilon_e=\max_{x\in\cS_e}\TV\big(P_e(x,\cdot),Q_e(x,\cdot)\big),
 \qquad\Lambda=\frac1{1-\rho}.\label{eq:epsilon}
\end{equation}
For every edge $e$, state $x\in\cS_e$, and integer $d\ge0$,
\begin{equation}
 \TV(\delta_xP_e^d,\delta_xQ_e^d)\le\Lambda\epsilon_e\le\Lambda\Delta(P,Q)\label{eq:power}
\end{equation}
and, for every label $z$,
\begin{equation}
 \TV\big(b_e^P(z),b_e^Q(z)\big)\le\Lambda\epsilon_e.\label{eq:belieftv}
\end{equation}
For every information label $z$ and assignment $A$,
\begin{equation}
 |\bar r_P(z,A)-\bar r_Q(z,A)|\le\Lambda\sum_{e\in A}\epsilon_e\le|A|\Lambda\Delta(P,Q),\label{eq:rpert}
\end{equation}
and
\begin{equation}\begin{aligned}
 \TV\big(K_P(\cdot\mid z,A),K_Q(\cdot\mid z,A)\big)
 &\le\Lambda\sum_{e\in A}\epsilon_e\\
 &\le|A|\Lambda\Delta(P,Q).
\end{aligned}\label{eq:kpert}\end{equation}
Here $\delta_x$ is the point mass at $x$, and $K_R(\cdot\mid z,A)$ denotes the distribution of the next information label when the selected observations are generated under model $R$.
\end{lemma}
\begin{proof}
Fix an edge $e$ and abbreviate $P_e,Q_e$ by $P,Q$ in the first part of the proof. Assumption~\ref{ass:regularity} gives
\[
 \max_{u,v\in\cS_e}\TV\big(Q(u,\cdot),Q(v,\cdot)\big)\le\rho<1.
\]
Let $\eta$ be a signed vector with $\sum_y\eta(y)=0$, and set $m=\|\eta\|_{\rm TV}=\frac12\sum_y|\eta(y)|$. We first establish $\|\eta Q^j\|_{\rm TV}\le\rho^j\|\eta\|_{\rm TV}$, for all $j\ge0$.

If $m=0$, then $\eta=0$ and the claim is immediate. Otherwise, define
\[
 \alpha(y)=\frac{\max\{\eta(y),0\}}m,\qquad
 \gamma(y)=\frac{\max\{-\eta(y),0\}}m.
\]
Because $\eta$ has total mass zero, both $\alpha$ and $\gamma$ are probability distributions, and $\eta=m(\alpha-\gamma)$. By linearity of multiplication by $Q^j$,
\[
 \eta Q^j=m(\alpha Q^j-\gamma Q^j).
\]
Both $\alpha Q^j$ and $\gamma Q^j$ are probability distributions. Preliminary Lemma~\ref{pre:dob} therefore gives
\begin{align}
 \|\eta Q^j\|_{\rm TV}&=m\,\TV(\alpha Q^j,\gamma Q^j)\nonumber\\
 &\le m\rho^j\TV(\alpha,\gamma)\nonumber\\
 &\le\rho^j\|\eta\|_{\rm TV},\qquad j\ge0.\label{eq:signed}
\end{align}
Now, for $d\ge1$, the matrix identity
\[
 P^d-Q^d=\sum_{i=0}^{d-1}P^i(P-Q)Q^{d-1-i}
\]
follows by writing its $i$th summand as $P^{i+1}Q^{d-1-i}-P^iQ^{d-i}$. All intermediate terms cancel. Multiplying by $\delta_x$ gives
\begin{equation}
 \delta_xP^d-\delta_xQ^d=\sum_{i=0}^{d-1}\delta_xP^i(P-Q)Q^{d-1-i}.\label{eq:telpower}
\end{equation}
For each $i$, set $\mu_i=\delta_xP^i$ and $\eta_i=\mu_i(P-Q)$. The vector $\mu_i$ is a probability distribution. Also $\sum_y\eta_i(y)=0$, since every row of both $P$ and $Q$ sums to one. The triangle inequality for finite sums gives
\begin{align}
 \|\eta_i\|_{\rm TV}
 &=\tfrac12\sum_y\left|\sum_u\mu_i(u)[P(u,y)-Q(u,y)]\right|\label{eq:rowone}\\
 &\le\sum_u\mu_i(u)\tfrac12\sum_y|P(u,y)-Q(u,y)|\label{eq:rowtwo}\\
 &=\sum_u\mu_i(u)\TV\big(P(u,\cdot),Q(u,\cdot)\big)\le\epsilon_e.\label{eq:rowthree}
\end{align}
Equations~\eqref{eq:signed} and~\eqref{eq:telpower} therefore imply
\begin{align*}
 &\TV(\delta_xP^d,\delta_xQ^d)\\
 &=\tfrac12\sum_y\left|(\delta_xP^d)(y)-(\delta_xQ^d)(y)\right|\\
 &\overset{(a)}{=}\|\delta_xP^d-\delta_xQ^d\|_{\rm TV}\\
 &=\left\|\sum_{i=0}^{d-1}\eta_iQ^{d-1-i}\right\|_{\rm TV}\\
 &\le\sum_{i=0}^{d-1}\|\eta_iQ^{d-1-i}\|_{\rm TV}\\
 &\le\sum_{i=0}^{d-1}\rho^{d-1-i}\|\eta_i\|_{\rm TV}\\
 &\overset{(b)}{\le}\epsilon_e\sum_{i=0}^{d-1}\rho^{d-1-i}\\
 &\le\frac{\epsilon_e}{1-\rho}=\Lambda\epsilon_e,
\end{align*}
where (a) follows by the definition of total variation and the TV norm of a zero-mass signed vector and (b) follows from~\eqref{eq:rowone}--\eqref{eq:rowthree}. For $d=0$, both distributions equal $\delta_x$, so the same bound holds. This proves the first inequality of~\eqref{eq:power}. The second inequality of~\eqref{eq:power} follows simply from the definition of $\Delta(P,Q)$.

We next compare predicted observations at an information label $z$. If edge $e$ was last seen in state $s_e$ and has age $a_e$, its observation distribution under model $R$ is $b_e^R(z)=\delta_{s_e}R_e^{a_e}$. Thus~\eqref{eq:power} gives
\begin{equation}
 \TV\big(b_e^P(z),b_e^Q(z)\big)\le\Lambda\epsilon_e.\label{eq:observed}
\end{equation}
Before the first observation of $e$, both models start from the same known initial distribution $\nu_e$. In that case $b_e^R(z)=\nu_e R_e^{a_e}$. Since $\nu_e R_e^{a_e}=\sum_x\nu_e(x)\delta_x R_e^{a_e}$, the triangle inequality and~\eqref{eq:power} give~\eqref{eq:observed} in this case as well. This proves~\eqref{eq:belieftv}.

To prove~\eqref{eq:rpert}, apply Preliminary Lemma~\ref{pre:tv} with $f=r_e$ and $D=1$ to the two predictions. This gives
\begin{equation}
 \left|\sum_y[b_e^P(z)(y)-b_e^Q(z)(y)]r_e(y)\right|
 \le\TV\big(b_e^P(z),b_e^Q(z)\big).\label{eq:rewardone}
\end{equation}
By the definition of the expected assignment reward,
\[
 \bar r_R(z,A)=\sum_{e\in A}\sum_{y\in\cS_e}b_e^R(z)(y)r_e(y).
\]
Applying the triangle inequality, then~\eqref{eq:rewardone} and~\eqref{eq:observed}, gives
\begin{align*}
 &|\bar r_P(z,A)-\bar r_Q(z,A)|\\
 &\le\sum_{e\in A}\left|\sum_y[b_e^P(z)(y)-b_e^Q(z)(y)]r_e(y)\right|\\
 &\le\sum_{e\in A}\TV\big(b_e^P(z),b_e^Q(z)\big)\\
 &\le\Lambda\sum_{e\in A}\epsilon_e\\
 &\le |A|\Lambda\Delta(P,Q).
\end{align*}

It remains to prove~\eqref{eq:kpert}. Order the selected edges as $A=\{e_1,\ldots,e_k\}$. For each $j$ put $p_j=b_{e_j}^P(z)$ and $q_j=b_{e_j}^Q(z)$. The selected observation vector $X_A=(X_{e_1},\ldots,X_{e_k})$ has distribution $\prod_{j=1}^k p_j(x_{e_j})$ under $P$ and $\prod_{j=1}^k q_j(x_{e_j})$ under $Q$. For $i=0,\ldots,k$, define a probability distribution on $\cS_A=\prod_{j=1}^k\cS_{e_j}$ by
\[
 \nu_i(x_A)=\left(\prod_{j=1}^i p_j(x_{e_j})\right)
             \left(\prod_{j=i+1}^k q_j(x_{e_j})\right).
\]
Thus $\nu_0$ is the observation law under $Q$ and $\nu_k$ is the observation law under $P$. The distributions $\nu_i$ and $\nu_{i-1}$ differ only in the factor for edge $e_i$. Write $x_{-i}$ for all other observation coordinates and $w_i(x_{-i})$ for their common product probability. Then
\begin{align*}
 &\TV(\nu_i,\nu_{i-1})\\
 &=\tfrac12\sum_{x_{-i}}\sum_{x_{e_i}}w_i(x_{-i})|p_i(x_{e_i})-q_i(x_{e_i})|\\
 &=\left(\sum_{x_{-i}}w_i(x_{-i})\right)\TV(p_i,q_i)=\TV(p_i,q_i).
\end{align*}
Using the triangle inequality and then~\eqref{eq:observed},
\begin{equation}
 \TV(\nu_k,\nu_0)\le\sum_{i=1}^k\TV(\nu_i,\nu_{i-1})\le\Lambda\sum_{e\in A}\epsilon_e,\label{eq:producttv}
\end{equation}
where the last inequality uses~\eqref{eq:belieftv}. The next label is the deterministic function $U(z,A,X_A)$ of the observation vector. For any set $B$ of possible next labels, define $F_B=\{x_A\in\cS_A:U(z,A,x_A)\in B\}$. The same update rule $U$ is used under both models, so
\[
 K_P(B\mid z,A)=\nu_k(F_B),\qquad K_Q(B\mid z,A)=\nu_0(F_B).
\]
By the definition of total variation on the finite observation space,
\begin{align*}
 |K_P(B\mid z,A)-K_Q(B\mid z,A)|
 &=|\nu_k(F_B)-\nu_0(F_B)|\\
 &\le\TV(\nu_k,\nu_0).
\end{align*}
Taking the maximum over all sets $B$ and applying~\eqref{eq:producttv} proves $\TV(K_P(\cdot\mid z,A),K_Q(\cdot\mid z,A))\le\Lambda\sum_{e\in A}\epsilon_e$. Finally, $\epsilon_e\le\Delta(P,Q)$ for each $e$, which gives the stated uniform bound.
\end{proof}
\else
\begin{lemma}[Prediction and matching tensorization]\label{lem:tensor}
Write $\epsilon_e=\max_x\TV(P_e(x,\cdot),Q_e(x,\cdot))$. For each age $d\ge0$ and starting law $\mu$,
\begin{equation}
\TV(\mu P_e^d,\mu Q_e^d)\le\Lambda\epsilon_e.
\label{eq:power}\end{equation}
At any label $z$, both the absolute reward-mean difference and the TV distance between next-label laws under $P,Q$ for action $A$ are at most $\Lambda\sum_{e\in A}\epsilon_e\le |A|\Lambda\Delta(P,Q)$.
\end{lemma}
\noindent\emph{Argument.} Replace one transition at a time. Each error contracts by $\rho$ per remaining step, giving the geometric sum. Add the resulting belief errors for rewards. For observations, replace one factor at a time in their product law. Applying the same label update cannot increase TV.
\fi

\ifdefined\fullpaper
\subsection{Observation-indexed bias span}
\begin{lemma}[Observation-indexed bias span]\label{lem:span}
For every $Q\in\cP$, every $L\ge0$ and labels $z,z'$,
\begin{equation}
 |V^*_{Q,L}(z)-V^*_{Q,L}(z')|\le E\Lambda.\label{eq:finiteosc}
\end{equation}
For labels differing on $d$ edges, both the finite-value difference and the bias difference below are at most $d\Lambda$. Also the information-state control problem has a solution $(g_Q,h_Q)$ to the average-reward optimality equation
\begin{equation}
 g_Q+h_Q(z)=\max_{A\in\cM}\{\bar r_Q(z,A)+K_Q^A h_Q(z)\}.\label{eq:spanacoe}
\end{equation}
It satisfies
\begin{equation}
 \spn(h_Q):=\sup_z h_Q(z)-\inf_z h_Q(z)\le B_0:=E\Lambda.\label{eq:span}
\end{equation}
If $z,z'$ differ only at edge $e$, then
\begin{equation}
 |h_Q(z)-h_Q(z')|\le\Lambda.\label{eq:onebias}
\end{equation}
For every label $z$ and horizon $L\ge0$, the optimal expected $L$-slot reward satisfies
\begin{equation}
 Lg_Q-B_0\le V^*_{Q,L}(z)\le Lg_Q+B_0.\label{eq:bridge}
\end{equation}
\end{lemma}
\begin{proof}
We first compare two systems that both evolve according to the same model $Q$, but start from possibly different information labels $z$ and $z'$. The first system is called virtual and starts at $V_1=z$. The second is called real and starts at $R_1=z'$. They are two mathematical runs of the known-model control problem.

Fix a horizon $L$. A possibly randomized policy is a sequence $\phi=(\phi_t)_{t=1}^L$. Before slot $t$, the available history is
\[
 H_t=(z,A_1,X_{A_1,1},\ldots,A_{t-1},X_{A_{t-1},t-1}),
\]
where $z$ is the initial information label and $X_{A_s,s}=(X_{e,s})_{e\in A_s}$ is the vector observed when action $A_s$ is played in slot $s$. In particular, $H_1=(z)$.

Let $W$ be a randomization variable sampled before slot 1, independently of the channel processes. The policy chooses
\[
 A_t=\phi_t(H_t,W),\qquad t=1,\ldots,L.
\]
Thus $\phi_t$ maps the history available before slot $t$ and the policy's randomization variable to an action.

Let $V_t$ and $R_t$ be the current information labels in the virtual and real runs, respectively. Initially,
\[
 V_1=z,\quad R_1=z',\quad H_1^v=(z),\quad H_1^r=(z').
\]
Before slot $t$, their histories are
\begin{align*}
 H_t^v&=(z,A_1,X^v_{A_1,1},\ldots,A_{t-1},X^v_{A_{t-1},t-1}),\\
 H_t^r&=(z',A_1,X^r_{A_1,1},\ldots,A_{t-1},X^r_{A_{t-1},t-1}).
\end{align*}
At slot $t$, choose the action from the virtual history and play that action in both systems:
\begin{equation}
 A_t^v=A_t^r=:A_t=\phi_t(H_t^v,W).\label{eq:virtualaction}
\end{equation}
For each $e\in A_t$, define
\[
 p_{e,t}(u)=b_e^Q(V_t)(u),\qquad q_{e,t}(v)=b_e^Q(R_t)(v).
\]
Apply Preliminary Lemma~\ref{pre:couple} to $p_{e,t}$ and $q_{e,t}$, and denote the resulting joint distribution $C_{e,t}$.

The scheduler first obtains the real observations $X^r_{A_t,t}$. Conditional on $X^r_{e,t}=v$, it generates the virtual observation $X^v_{e,t}=u$ with probability
\[
 \frac{C_{e,t}(u,v)}{q_{e,t}(v)}\qquad\text{if }q_{e,t}(v)>0 .
\]
It performs this conditional sampling independently across the selected edges, using private randomness from $W$. Here we include in $W$ a separate sequence of independent uniforms for this purpose, independent of the randomization used by $\phi$. If $q_{e,t}(v)=0$, the rule at $v$ can be specified arbitrarily, because that real observation has probability zero. Consequently, for observation vectors $u$ and $v$,
\begin{equation}\begin{aligned}
 &\Pr\big(X^v_{A_t,t}=u,X^r_{A_t,t}=v\mid H_t^v,H_t^r,A_t\big)\\
 &\qquad=\prod_{e\in A_t} C_{e,t}(u_e,v_e).
\end{aligned}\label{eq:joint}\end{equation}
Summing over $v$ and using the first marginal of each $C_{e,t}$ gives
\[
 \Pr(X^v_{A_t,t}=u\mid H_t^v,H_t^r,A_t)
 =\prod_{e\in A_t} b_e^Q(V_t)(u_e).
\]
The right-hand side depends only on $H_t^v$ and $A_t$. Therefore, also
\[
 \Pr(X^v_{A_t,t}=u\mid H_t^v,A_t)
 =\prod_{e\in A_t} b_e^Q(V_t)(u_e),
\]
as required for the virtual run. The same calculation holds conditionally on the randomization used by $\phi$, since the uniforms used for the current observations are independent of it.

After generating the observations, update the two labels and histories by
\begin{align*}
 V_{t+1}&=U(V_t,A_t,X^v_{A_t,t}),&
 H^v_{t+1}&=(H_t^v,A_t,X^v_{A_t,t}),\\
 R_{t+1}&=U(R_t,A_t,X^r_{A_t,t}),&
 H^r_{t+1}&=(H_t^r,A_t,X^r_{A_t,t}).
\end{align*}
The action $A_t=\phi_t(H_t^v,W)$ is feasible for the real scheduler. Before slot $t$, it knows the initial virtual label $z$, all actions it has played, and the virtual observations it generated in earlier slots. It therefore knows $H_t^v$ and can choose $A_t$ as specified above.

For each edge $e$, let $\tau_{e,j}$ be the slot of its $j$th selection. Set $\tau_{e,j}=\infty$ if this selection does not occur during the first $L$ slots. Define $M_{e,j}=0$ when $\tau_{e,j}=\infty$. Otherwise define
\[
 M_{e,j}=\mathbf1\{X^v_{e,\tau_{e,j}}\ne X^r_{e,\tau_{e,j}}\}.
\]
Thus $M_{e,j}$ records whether the observations in the two runs disagree at the $j$th selection of $e$. Since $M_{e,1}$ is an indicator, $\E M_{e,1}\le1$.

Fix $j\ge2$ and $t\le L$. On the event $\{\tau_{e,j}=t\}$, the $(j-1)$th selection of $e$ necessarily occurred before slot $t$. Thus, on this event, $M_{e,j-1}=0$ means that its preceding observations agreed. The two runs then have the same last observed state and age for $e$, so their observations in slot $t$ agree under the coupling.

If $M_{e,j-1}=1$, let $a$ and $b$ be the last observed states in the two runs. They have the same age $d\ge1$ at slot $t$. The probability of disagreement under the coupling is
\[
 \TV(\delta_aQ_e^d,\delta_bQ_e^d)\le\rho^d\TV(\delta_a,\delta_b)\le\rho,
\]
where the first inequality follows by Preliminary Lemma~\ref{pre:dob}. Consequently,
\begin{align*}
 &\mathbf1\{\tau_{e,j}=t\}\Pr(X^v_{e,t}\ne X^r_{e,t}\mid H_t^v,H_t^r,A_t)\\
 &=\mathbf1\{\tau_{e,j}=t\}M_{e,j-1}\Pr(X^v_{e,t}\ne X^r_{e,t}\mid H_t^v,H_t^r,A_t)\\
 &=\mathbf1\{\tau_{e,j}=t\}M_{e,j-1}\TV\big(b_e^Q(V_t),b_e^Q(R_t)\big)\\
 &\le\rho\,\mathbf1\{\tau_{e,j}=t\}M_{e,j-1}.
\end{align*}
The event $\{\tau_{e,j}=t\}$ is determined when $A_t$ is chosen, before the slot-$t$ observations are generated. Also, $M_{e,j}=0$ when $\tau_{e,j}=\infty$. Hence
\begin{align*}
 \E M_{e,j}
 &=\sum_{t=1}^L\E\big[\mathbf1\{\tau_{e,j}=t\}\mathbf1\{X^v_{e,t}\ne X^r_{e,t}\}\big]\\
 &\le\rho\sum_{t=1}^L\E[\mathbf1\{\tau_{e,j}=t\}M_{e,j-1}]\\
 &\le\rho\,\E M_{e,j-1}.
\end{align*}
Together with $\E M_{e,1}\le1$, this proves
\begin{equation}
 \sum_{j\ge1}\E M_{e,j}\le\sum_{j\ge0}\rho^j=\Lambda.\label{eq:coupling}
\end{equation}

Let $Y_t^v$ and $Y_t^r$ be the slot-$t$ rewards in the virtual and real runs. Since both runs select $A_t$ and $0\le r_e(y)\le1$,
\begin{equation}
 |Y_t^v-Y_t^r|\le\sum_{e\in A_t}\mathbf1\{X^v_{e,t}\ne X^r_{e,t}\}.\label{eq:slotdiff}
\end{equation}
Each selected edge appears once in the sum over slots, at the slot of one of its selections. Hence, by the definition of $M_{e,j}$,
\begin{equation}
 \sum_{t=1}^L\sum_{e\in A_t}\mathbf1\{X^v_{e,t}\ne X^r_{e,t}\}
 =\sum_{e\in\mathcal E}\sum_{j\ge1}M_{e,j}.\label{eq:doublecount}
\end{equation}
Taking expectations,
\begin{equation}\begin{aligned}
 \E\left\{\sum_{t=1}^L\sum_{e\in A_t}\mathbf1\{X^v_{e,t}\ne X^r_{e,t}\}\right\}
 &=\sum_{e\in\mathcal E}\sum_{j\ge1}\E M_{e,j}\\
 &\le E\Lambda=B_0.
\end{aligned}\label{eq:totaldiff}\end{equation}
The inequality follows by applying~\eqref{eq:coupling} separately to each edge. Summing~\eqref{eq:slotdiff}, taking expectation under the joint construction and using the above gives
\begin{equation}
 \left|\E\sum_{t=1}^LY_t^v-\E\sum_{t=1}^LY_t^r\right|\le B_0,\label{eq:jointreturns}
\end{equation}
by the triangle inequality and~\eqref{eq:totaldiff}.

If $z$ and $z'$ differ only at edge $e_0$, the predicted observation distributions on every other edge initially agree. Under the coupling, observations on those edges agree whenever they are selected, so their labels continue to agree. Thus only edge $e_0$ contributes to~\eqref{eq:jointreturns}, and its right-hand side can be replaced by $\Lambda$.

The virtual run has the law of $\phi$ starting from $z$. The real run follows feasible actions starting from $z'$. Therefore
\[
 \E\sum_{t=1}^L Y_t^v=\E_z^{\phi,Q}\sum_{t=1}^L Y_t,\qquad
 \E\sum_{t=1}^L Y_t^r\le V^*_{Q,L}(z').
\]
Combining these relations with~\eqref{eq:jointreturns} yields
\[
 \E_z^{\phi,Q}\sum_{t=1}^L Y_t\le V^*_{Q,L}(z')+B_0 .
\]
The policy $\phi$ was arbitrary. Taking the supremum over $\phi$ and then interchanging $z$ and $z'$ gives
\begin{equation}
 |V^*_{Q,L}(z)-V^*_{Q,L}(z')|\le B_0,\label{eq:fincomp}
\end{equation}
with the sharper bound $\Lambda$ when $z,z'$ differ at only one edge. This proves~\eqref{eq:finiteosc}.

Now we prove~\eqref{eq:spanacoe}. For $0<\gamma<1$, define
\[
 V_\gamma(z)=\sup_\phi\E_z^{\phi,Q}\sum_{t=1}^\infty\gamma^{t-1}Y_t .
\]
Fix an arbitrary policy $\phi$ defined for all slots. Run the virtual system from $z$ using $\phi$, and run the real system from $z'$ using the same actions and the joint observation rule constructed above. All expectations below, unless marked otherwise, are under this joint construction.

For every finite $L$, the first $L$ slots of this construction satisfy~\eqref{eq:totaldiff}. The sum inside the expectation of~\eqref{eq:totaldiff} is nonnegative and increases with $L$. Monotone convergence therefore gives
\begin{equation}
 \E\sum_{t=1}^\infty\sum_{e\in A_t}\mathbf1\{X^v_{e,t}\ne X^r_{e,t}\}\le B_0.\label{eq:infdiff}
\end{equation}
Using~\eqref{eq:slotdiff}, we have
\begin{align}
 &\left|\E\sum_{t=1}^\infty\gamma^{t-1}Y_t^v-
 \E\sum_{t=1}^\infty\gamma^{t-1}Y_t^r\right|\nonumber\\
 &\le\E\left|\sum_{t=1}^\infty\gamma^{t-1}(Y_t^v-Y_t^r)\right|\nonumber\\
 &\le\E\sum_{t=1}^\infty\gamma^{t-1}|Y_t^v-Y_t^r|\nonumber\\
 &\le\E\sum_{t=1}^\infty\sum_{e\in A_t}\mathbf1\{X^v_{e,t}\ne X^r_{e,t}\}\le B_0.\label{eq:disccompare}
\end{align}
Here the third inequality uses $\gamma^{t-1}\le1$, and the last uses~\eqref{eq:infdiff}.

The virtual run has the law of $\phi$ under $Q$ starting from $z$. The actions in the real run are feasible under $Q$ starting from $z'$. Thus
\begin{align}
 \E\sum_{t=1}^\infty\gamma^{t-1}Y_t^v&=\E_z^{\phi,Q}\sum_{t=1}^\infty\gamma^{t-1}Y_t,\nonumber\\
 \E\sum_{t=1}^\infty\gamma^{t-1}Y_t^r&\le V_\gamma(z').\label{eq:discmarg}
\end{align}
Combining these relations with~\eqref{eq:disccompare} shows that every policy $\phi$ starting from $z$ satisfies
\begin{equation}
 \E_z^{\phi,Q}\sum_{t=1}^\infty\gamma^{t-1}Y_t\le V_\gamma(z')+B_0.\label{eq:discfirst}
\end{equation}
Taking the supremum over $\phi$ gives $V_\gamma(z)\le V_\gamma(z')+B_0$. The same argument with $z$ and $z'$ interchanged gives $V_\gamma(z')\le V_\gamma(z)+B_0$. Hence
\begin{equation}
 |V_\gamma(z)-V_\gamma(z')|\le B_0.\label{eq:discountspan}
\end{equation}
If $z$ and $z'$ differ only at edge $e_0$, observations on every other edge agree in the coupled runs. Then~\eqref{eq:discfirst} holds with $\Lambda$ in place of $B_0$. Repeating the displayed steps gives $|V_\gamma(z)-V_\gamma(z')|\le\Lambda$.

Choose a reference label $z_0$ and define
\[
 h_\gamma(z)=V_\gamma(z)-V_\gamma(z_0),\quad
 g_\gamma=(1-\gamma)V_\gamma(z_0).
\]
Equation~\eqref{eq:discountspan} implies $|h_\gamma(z)|\le B_0$ for all $z,\gamma$, and $|h_\gamma(z)-h_\gamma(z')|\le\Lambda$ for one changed coordinate. For $d$ changes, interpolate by replacing one coordinate at a time. Each intermediate point is a label. The triangle inequality gives $d\Lambda$ for both centered discounted and finite-horizon values. This inequality persists in the limit below. Each slot reward lies in $[0,H]$, so
\[
 0\le V_\gamma(z_0)\le\frac{H}{1-\gamma},\qquad 0\le g_\gamma\le H.
\]
Truncating any discounted return after $n$ slots removes at most $H\gamma^n/(1-\gamma)$, uniformly over policies and labels. The same bound holds after taking suprema. The finite discounted recursion therefore converges uniformly, and taking the maximum over finitely many actions gives
\[
 V_\gamma(z)=\max_{A\in\cM}\{\bar r_Q(z,A)+\gamma K_Q^A V_\gamma(z)\}.
\]
Substituting $V_\gamma(z)=V_\gamma(z_0)+h_\gamma(z)$ and using $K_Q^A1=1$ gives
\begin{equation}
 g_\gamma+h_\gamma(z)=\max_{A\in\cM}\{\bar r_Q(z,A)+\gamma K_Q^A h_\gamma(z)\}.\label{eq:centered}
\end{equation}

The label space is countable. Each edge records a state from a finite set and a nonnegative integer age, or a symbol indicating that it has not yet been observed and the elapsed time. Choose $\gamma_n\uparrow1$ and enumerate the label space as $z_1,z_2,\ldots$. The sequences $g_{\gamma_n}$ and $h_{\gamma_n}(z)$ are bounded. Choose a subsequence of $(\gamma_n)$ along which $g_{\gamma_n}$ converges. From that subsequence, choose a further one along which $h_{\gamma_n}(z_1)$ converges. Repeat this step for $h_{\gamma_n}(z_2),h_{\gamma_n}(z_3),\ldots$. A diagonal subsequence then satisfies
\[
 g_{\gamma_n}\longrightarrow g_Q,\quad h_{\gamma_n}(z)\longrightarrow h_Q(z)
 \quad\text{for every label }z .
\]
For fixed $z,A$, only finitely many observation vectors, and hence finitely many next labels, are possible. Thus $K_Q^A h_{\gamma_n}(z)$ is a finite sum that converges to $K_Q^A h_Q(z)$. The action set $\cM$ is finite, so the maximum in~\eqref{eq:centered} also passes to the limit. This proves~\eqref{eq:spanacoe}.

Passing the bounds in~\eqref{eq:discountspan} to the limit gives
\begin{align}
 \spn(h_Q)&\le B_0,\nonumber\\
 |h_Q(z)-h_Q(z')|&\le\Lambda\quad\text{if }z,z'\text{ differ at one edge}.\label{eq:limitspan}
\end{align}
This proves~\eqref{eq:span}.

Finally,~\eqref{eq:spanacoe} implies, for every label $z$ and action $A$,
\begin{equation}
 \bar r_Q(z,A)+K_Q^A h_Q(z)\le g_Q+h_Q(z).\label{eq:bellineq}
\end{equation}
Fix any policy $\phi$. At slot $t$, its history $H_t$ determines the current information label $Z_t$, and the policy chooses $A_t$. By the definition of the information-state transition kernel under $Q$,
\begin{align*}
 \E_z^{\phi,Q}[Y_t\mid H_t,A_t]&=\bar r_Q(Z_t,A_t),\\
 \E_z^{\phi,Q}[h_Q(Z_{t+1})\mid H_t,A_t]&=K_Q^{A_t}h_Q(Z_t).
\end{align*}
The second equality concerns an expectation. In general, $h_Q(Z_{t+1})$ is not equal to $K_Q^{A_t}h_Q(Z_t)$.

Inequality~\eqref{eq:bellineq} applied at $(Z_t,A_t)$ therefore gives
\begin{align}
 &\E_z^{\phi,Q}[Y_t+h_Q(Z_{t+1})\mid H_t,A_t]\nonumber\\
 &=\bar r_Q(Z_t,A_t)+K_Q^{A_t}h_Q(Z_t)\le g_Q+h_Q(Z_t).\label{eq:conditionalbell}
\end{align}
Taking expectations and rearranging,
\[
 \E_z^{\phi,Q}Y_t\le g_Q+\E_z^{\phi,Q}h_Q(Z_t)-\E_z^{\phi,Q}h_Q(Z_{t+1}).
\]
Sum over $t=1,\ldots,L$. The intermediate bias terms cancel, and $Z_1=z$, so
\begin{align}
 \E_z^{\phi,Q}\sum_{t=1}^LY_t
 &\le Lg_Q+h_Q(z)-\E_z^{\phi,Q}h_Q(Z_{L+1})\nonumber\\
 &\le Lg_Q+\spn(h_Q)\le Lg_Q+B_0.\label{eq:upperbridge}
\end{align}
Taking the supremum over $\phi$ proves the upper bound in~\eqref{eq:bridge}.

For each label $z$, choose an action $A^*(z)\in\arg\max_{A\in\cM}\{\bar r_Q(z,A)+K_Q^A h_Q(z)\}$. Such an action exists because $\cM$ is finite. Let $\phi^Q$ choose $A^*(Z_t)$ in every slot. For this policy~\eqref{eq:bellineq} above holds with equality. Repeating the conditional-expectation and telescoping steps gives
\begin{align*}
 \E_z^{\phi^Q,Q}\sum_{t=1}^L Y_t
 &=Lg_Q+h_Q(z)-\E_z^{\phi^Q,Q}h_Q(Z_{L+1})\\
 &\ge Lg_Q-B_0 .
\end{align*}
Since $\phi^Q$ is a feasible policy,
\begin{align*}
 V^*_{Q,L}(z)&=\sup_\phi\E_z^{\phi,Q}\sum_{t=1}^LY_t\\
 &\ge\E_z^{\phi^Q,Q}\sum_{t=1}^LY_t\ge Lg_Q-B_0 .
\end{align*}
This proves the lower bound in~\eqref{eq:bridge}.
\end{proof}
\else
\begin{lemma}[Observation-indexed bias span]\label{lem:span}
For $Q\in\cP$, there is a solution of~\eqref{eq:ACOE} with $\spn(h_Q)\le B_0:=E\Lambda$. Changing $d$ edge labels changes either $h_Q$ or $V^*_{Q,L}$ by at most $d\Lambda$. For every $z,L$,
\begin{equation}
|V_{Q,L}^*(z)-Lg_Q|\le B_0. \label{eq:bridge}
\end{equation}
\end{lemma}
\begin{proof}
\emph{Couple the observations.} Run a policy from one label virtually and use its actions from the other label. At each play, draw the virtual observation conditionally on the real one from a maximal coupling of the predictive laws, using fresh private randomness. Let $M_{e,k}$ indicate disagreement at edge $e$'s $k$th play, zero if absent. Agreement persists. After disagreement, at least one transition before the next play contracts TV by a factor at most $\rho$. Conditioning just before each play gives, for $k\ge2$,
\begin{equation}
\E M_{e,k}\le\rho\E M_{e,k-1},\qquad
\E\sum_{k\ge1}M_{e,k}\le\Lambda.                                   \label{eq:coupling}
\end{equation}
Only initially different edges contribute. Each mismatch costs at most one. Summing and reversing the roles gives the $d\Lambda$ bound for both finite and discounted optimal values.

\emph{Pass to average reward.} Fix a reference label $z_0$ and center the discounted values at $V_\gamma(z_0)$. The centered values are uniformly bounded, as is $(1-\gamma)V_\gamma(z_0)\in[0,H]$. A diagonal subsequence converges at every label. Each action has finitely many successors and each label finitely many actions, so the discounted Bellman equation passes to~\eqref{eq:ACOE}. Its limit inherits both span bounds. Summing the ACOE inequality over $L$ slots leaves only the initial and final biases, whose difference is at most $B_0$. This gives the upper bound in~\eqref{eq:bridge}. A maximizing selector gives equality before bounding the endpoints, hence also the lower bound.
\end{proof}

\fi
\ifdefined\fullpaper
\subsection{From prediction errors to regret}
\fi
\begin{lemma}[Componentwise ACOE perturbation]\label{lem:biaspert}
\ifdefined\fullpaper
Fix $P,Q\in\cP$. For every $z\in\mathcal Z$ and $A\in\cM$, the following bound holds for either bias.
\fi
For $R\in\{P,Q\}$ and the bias $h_R$ of Lemma~\ref{lem:span},
\begin{equation}
\begin{split}
|(K_P^A-K_Q^A)h_R(z)|&\le\Lambda^2\sum_{e\in A}\epsilon_e,\\
\epsilon_e&=\max_x\TV(P_e(x,\cdot),Q_e(x,\cdot)).
\end{split}                                                          \label{eq:biaspert}
\end{equation}
\ifdefined\fullpaper
Compare reward and continuation value at the same label and assignment. Define
\begin{equation}\label{eq:defsharp}
\begin{aligned}
c_\sharp(P,Q):={}&\sup_{\substack{z\in\mathcal Z,\ A\in\cM\\R\in\{P,Q\}}}
\big\{|\bar r_P(z,A)-\bar r_Q(z,A)|\\
&\qquad+|(K_P^A-K_Q^A)h_R(z)|\big\}.
\end{aligned}
\end{equation}
\fi
Consequently,
\begin{equation}
c_\sharp(P,Q)\le H(\Lambda+\Lambda^2)\Delta(P,Q)\ifdefined\fullpaper.\else,\fi                         \label{eq:csharp}
\end{equation}
\ifdefined\fullpaper\else Here $c_\sharp$ is the supremum over $z,A$ and $R\in\{P,Q\}$ of $|\bar r_P-\bar r_Q|+|(K_P^A-K_Q^A)h_R|$ at that label and action.\fi
\end{lemma}
\ifdefined\fullpaper
\begin{proof}
Fix $z$, $A$ and $R\in\{P,Q\}$. We want to compare two expectations of the same function $h_R$. In both expectations the current information label is $z$ and the assignment is $A$. The only difference is the distribution used to generate the observations on $A$.

\emph{Replace one observation law at a time.}
If $A$ is empty the update is deterministic and both sides of~\eqref{eq:biaspert} vanish. Otherwise order $A=\{e_1,\ldots,e_k\}$, set $p_i=b_{e_i}^P(z)$, $q_i=b_{e_i}^Q(z)$ and put
\[
 F(x_A)=h_R(U(z,A,x_A)).
\]
On $\prod_{j=1}^k\cS_{e_j}$ define, for $0\le i\le k$,
\begin{equation}
 \nu_i=\left(\bigotimes_{j\le i}p_j\right)
 \otimes\left(\bigotimes_{j>i}q_j\right).\label{eq:substitute}
\end{equation}
An empty product has mass one. Write $D_i=\E_{\nu_i}F$. The endpoints are the observation laws of $Q$ and $P$, respectively. The intermediate laws only compare expectations at this one decision.
In particular, $D_0=K_Q^A h_R(z)$ and $D_k=K_P^A h_R(z)$. Thus
\begin{equation}
 (K_P^A-K_Q^A)h_R(z)=\sum_{i=1}^k(D_i-D_{i-1}).\label{eq:hybrid}
\end{equation}

\emph{Bound a single change.} Fix $i$ and fix the observations $x_{-i}$ on the other $k-1$ edges. For $u\in\cS_{e_i}$, let $x_A(u)$ be the vector obtained by inserting $u$ in coordinate $i$ and define
\[
 f_{x_{-i}}(u)=F(x_A(u)).
\]
For example, if $A=\{e_1,e_2\}$ and $i=2$, we keep the observation on $e_1$ fixed and vary only the observation on $e_2$. In comparing $x_A(u)$ and $x_A(v)$, the updated label of $e_i$ is $(u,1)$ in the first case and $(v,1)$ in the second. Every other selected edge has the same observation in both cases. Every unselected edge has its age increased by one in both cases. Consequently, the two next labels differ in at most one edge. Equation~\eqref{eq:onebias} gives
\[
 |f_{x_{-i}}(u)-f_{x_{-i}}(v)|\le\Lambda
 \quad\text{for every }u,v\in\cS_{e_i}.
\]
In particular, the difference between the maximum and the minimum of $f_{x_{-i}}$ is at most $\Lambda$.

The common probability of the remaining observations under $\nu_i$ and $\nu_{i-1}$ is
\[
 w_i(x_{-i})=\prod_{j<i}p_j(x_{e_j})\prod_{j>i}q_j(x_{e_j}).
\] By~\eqref{eq:tvtest} and~\eqref{eq:belieftv},
\begin{align*}
 &|D_i-D_{i-1}|\\
 &=\left|\sum_{x_{-i}}w_i(x_{-i})\sum_u(p_i(u)-q_i(u))f_{x_{-i}}(u)\right|\\
 &\le\sum_{x_{-i}}w_i(x_{-i})
 \left|\sum_u(p_i(u)-q_i(u))f_{x_{-i}}(u)\right|\\
 &\le\sum_{x_{-i}}w_i(x_{-i})\Lambda\TV(p_i,q_i)\\
 &=\Lambda\TV(p_i,q_i)\le\Lambda^2\epsilon_{e_i}.
\end{align*}
Here the equality in the last line uses $\sum_{x_{-i}}w_i(x_{-i})=1$. Taking absolute values in~\eqref{eq:hybrid} and summing these bounds proves~\eqref{eq:biaspert}.

Finally, adding~\eqref{eq:rpert} gives
\begin{align*}
 &|\bar r_P(z,A)-\bar r_Q(z,A)|+|(K_P^A-K_Q^A)h_R(z)|\\
 &\le\Lambda\sum_{e\in A}\epsilon_e+\Lambda^2\sum_{e\in A}\epsilon_e\\
 &\le |A|(\Lambda+\Lambda^2)\Delta(P,Q)\\
 &\le H(\Lambda+\Lambda^2)\Delta(P,Q).
\end{align*}
Taking the supremum over $z,A,R$ proves~\eqref{eq:csharp}. The reason the global bound $E\Lambda$ does not enter this calculation is that we applied~\eqref{eq:tvtest} after fixing all but one observation.
\end{proof}
\else
\noindent\emph{Argument.} Replacing one observation law changes one next-label coordinate. Lemma~\ref{lem:span} bounds its bias oscillation by $\Lambda$; Lemma~\ref{lem:tensor} bounds the edge's prediction error by $\Lambda\epsilon_e$. Sum the products and add the reward error.
\fi

\begin{lemma}[Plug-in policy transfer]\label{lem:transfer}
\ifdefined\fullpaper
For $P,Q\in\cP$, let $\pi_Q$ choose at each label a maximizer in~\eqref{eq:spanacoe}. For every starting label $z$ and integer $L\ge0$, running this selector under $P$ gives
\else
If the $Q$-optimal selector is run under $P$ for $L$ rounds, then
\fi
\begin{equation}
\ifdefined\fullpaper
Lg_P-\E_z^{\pi_Q,P}\!\left[\sum_{t=1}^L Y_t\right]
\else
Lg_P-\E_P^{\pi_Q}\!\left[\sum_{t=1}^L Y_t\right]
\fi
\le2Lc_\sharp(P,Q)+B_0.                                              \label{eq:transfer}
\end{equation}
\end{lemma}
\ifdefined\fullpaper
\begin{proof}
\emph{Evaluate the fitted selector.} Fix an initial information label $z$. Write $c=c_\sharp(P,Q)$ and let $\pi_Q$ be a maximizing selector for the solution $(g_Q,h_Q)$ of~\eqref{eq:spanacoe}. For any label $z'$ put $a=\pi_Q(z')$. By the definition of $\pi_Q$,
\[
 \bar r_Q(z',a)+K_Q^a h_Q(z')=g_Q+h_Q(z').
\]
We now run this same policy under $P$. In particular, at label $z'$ it still chooses $a$. Its expected reward in that slot is now $\bar r_P(z',a)$, and the expected value of $h_Q$ at the next label is $K_P^a h_Q(z')$. Adding and subtracting the two terms in the preceding equality gives
\begin{align*}
 &\bar r_P(z',a)+K_P^a h_Q(z')\\
 &=g_Q+h_Q(z')+\bar r_P(z',a)-\bar r_Q(z',a)\\
 &\quad+(K_P^a-K_Q^a)h_Q(z')\\
 &\ge g_Q+h_Q(z')-c .
\end{align*}
The last inequality follows from the definition of $c$ with $R=Q$.

Let $Z_t$ be the information label before slot $t$, with $Z_1=z$. As in the proof of Lemma~\ref{lem:span}, write $H_t$ for the history before slot $t$. Since $A_t=\pi_Q(Z_t)$,
\begin{align}
 &\E_z^{\pi_Q,P}[Y_t+h_Q(Z_{t+1})\mid H_t,A_t]\nonumber\\
 &=\bar r_P(Z_t,A_t)+K_P^{A_t}h_Q(Z_t)\nonumber\\
 &\ge g_Q+h_Q(Z_t)-c .\label{eq:transferslot}
\end{align}
Taking expectations in~\eqref{eq:transferslot}, rearranging and summing over $t=1,\ldots,L$ gives
\begin{align}
 \E_z^{\pi_Q,P}\sum_{t=1}^L Y_t
 &\ge L(g_Q-c)\nonumber\\
 &\quad+\sum_{t=1}^L\E_z^{\pi_Q,P}
 [h_Q(Z_t)-h_Q(Z_{t+1})]\nonumber\\
 &=L(g_Q-c)+h_Q(z)-\E_z^{\pi_Q,P}h_Q(Z_{L+1})\nonumber\\
 &\ge L(g_Q-c)-B_0 .\label{eq:deploy}
\end{align}
Indeed, for every possible value of $Z_{L+1}$, the difference $h_Q(z)-h_Q(Z_{L+1})$ is at least $-\spn(h_Q)\ge-B_0$.

\emph{Compare the gains.} Equation~\eqref{eq:defsharp} is symmetric in $P,Q$. We use an auxiliary horizon $n$ while keeping the deployment length $L$ fixed. The right-hand side of~\eqref{eq:deploy} contains $g_Q$, whereas the statement of the lemma involves $g_P$. To compare these two quantities, interchange $P$ and $Q$ in the preceding argument. This is permissible because $c_\sharp(P,Q)$ bounds the two errors also for $R=P$. Thus, for any positive integer $n$,
\[
 \E_z^{\pi_P,Q}\sum_{t=1}^n Y_t\ge n(g_P-c)-B_0 .
\]
The policy $\pi_P$ uses only its own observations when run under $Q$, so its expected reward is at most $V^*_{Q,n}(z)$. By~\eqref{eq:bridge},
\[
 n(g_P-c)-B_0\le V^*_{Q,n}(z)\le ng_Q+B_0 .
\]
Subtracting $ng_Q$, adding $nc+B_0$ and dividing by $n$ yields $g_P-g_Q\le c+2B_0/n$. This holds for every $n$, with $P,Q$ fixed. Letting $n\to\infty$ gives $g_P-g_Q\le c$. Repeating the argument with $P,Q$ interchanged gives
\begin{equation}
 |g_P-g_Q|\le c .\label{eq:gaincomparison}
\end{equation}
\emph{Account for both losses.} For the original horizon $L$,
\begin{align*}
 Lg_P-\E_z^{\pi_Q,P}\sum_{t=1}^L Y_t
 &=L(g_P-g_Q)+Lg_Q-\E_z^{\pi_Q,P}\sum_{t=1}^L Y_t\\
 &\le Lc+Lc+B_0=2Lc+B_0,
\end{align*}
where the inequality follows from~\eqref{eq:gaincomparison} and~\eqref{eq:deploy}, respectively. This proves~\eqref{eq:transfer}.
\end{proof}
\else
\noindent\emph{Argument.} Evaluate $\pi_Q$ under $P$ and telescope its fitted bias. Its reward is at least $L(g_Q-c_\sharp)-B_0$. Reversing the models and taking the long-run average gives $g_Q\ge g_P-c_\sharp$, accounting for the second copy of $c_\sharp$.
\fi

\begin{theorem}[Strong regret for restless matching]\label{thm:main}
Let $G=K_{m,n}$, $m\le n$, with $H=m$, $C=n$, and $E=mn$.  Under Assumptions~\ref{ass:regularity}--\ref{ass:planner}, \ifdefined\fullpaper
for every $0<\delta<1$ and integer $q$ satisfying
\[
 q\ge\left\lceil\frac{16}{p_0}\log\frac{4ES}{\delta}\right\rceil,
 \qquad C(q+1)\le T,
\]
the expected regret of CCM$(T,q)$ satisfies
\else
run CCM$(T,q)$ with $C(q+1)\le T$ and $q$ satisfying Lemma~\ref{lem:estimate}.  Then, for $0<\delta<1$,
\fi
\begin{align}
\Reg_T(P)\le{}&HC(q+1)
+2H(\Lambda+\Lambda^2)T\beta(q,\delta)\nonumber\\[-1mm]
&+2B_0+\delta HT.                                                     \label{eq:mainbound}
\end{align}
\ifdefined\fullpaper
For $T>1$ take $\delta=1/T$. Define
\begin{align}
q_{\min}(T)&=\left\lceil\frac{16}{p_0}\log(4EST)\right\rceil,\nonumber\\
x_*&=\left[\frac{4(\Lambda+\Lambda^2)T}{C}
 \sqrt{\frac{S+\log(2EST)}{p_0}}\right]^{2/3},\nonumber\\
q(T)&=\max\{q_{\min}(T),\lceil x_*\rceil\}.\label{eq:runccm}
\end{align}
For fixed problem parameters this choice satisfies $C(q(T)+1)\le T$ for all sufficiently large $T$, and
\else
For $T>1$, take $\delta=1/T$ and the integer budget below. For sufficiently large $T$ the cover fits and
\fi
\begin{align}
\Reg_T(P)=O\!\Bigg(&
\left[HC\{H(\Lambda+\Lambda^2)\}^2
\frac{S+\log(EST)}{p_0}\right]^{1/3}T^{2/3}
\nonumber\\[-1mm]
&+HCq_{\min}+B_0+H\Bigg).                                           \label{eq:optimized}
\end{align}
\ifdefined\fullpaper
Here $q_{\min}=q_{\min}(T)$. Thus $\Reg_T(P)=\widetilde O(T^{2/3})$, where the tilde suppresses logarithmic factors in $T$. No term depends on $|\cM|$.
\else
Here $q_{\min}=O(p_0^{-1}\log(EST))$. This gives $\widetilde O(T^{2/3})$ for fixed parameters without a factor $|\cM|$.
\fi
\end{theorem}
\ifdefined\fullpaper
\begin{proof}
\emph{Condition on the cover.} During exploration, each of the $C$ assignments in the cover is played for $q+1$ consecutive slots. Thus the last slot of exploration is $\tau=C(q+1)$, and there are $L=T-\tau$ slots left. At the beginning of slot $\tau+1$ the scheduler has observed all the transitions used to compute $\widehat P$. It also knows the last observed state and the age of every edge.

Let $\mathcal D$ be the sigma algebra generated by the actions and observations through slot $\tau$. Fix the rule used to choose a minimizer in~\eqref{eq:project}. Then both $\widehat P$ and $Z_{\tau+1}$ are $\mathcal D$-measurable. Put
\[
 \mathcal B=\{\Delta(P,\widehat P)\le\beta(q,\delta)\}.
\]
By Lemma~\ref{lem:estimate}, $\Pr(\mathcal B)\ge1-\delta$.

Consider any realization of the exploration history having positive probability. For this realization, write $Q$ for the value of $\widehat P$ and $z$ for the value of $Z_{\tau+1}$. Suppose, for example, that the last observation of edge $e$ occurred in slot $s\le\tau$ and was $x$. If $e$ is selected in slot $\tau+1$, its conditional distribution in that slot is $\delta_xP_e^{\tau+1-s}$. The scheduler uses $\delta_xQ_e^{\tau+1-s}$ to make its decision, but this does not change the conditional distribution of the physical state. The same observation applies after each subsequent decision. Therefore, conditionally on this exploration history, the distribution of the remaining rewards is the distribution obtained by starting at $z$ and running $\pi_Q$ for $L$ slots under $P$.

By Lemma~\ref{lem:transfer},
\begin{align*}
 \E_z^{\pi_Q,P}\sum_{t=1}^L Y_t
 &\ge Lg_P-2Lc_\sharp(P,Q)-B_0\\
 &\ge Lg_P-2LH(\Lambda+\Lambda^2)\Delta(P,Q)-B_0,
\end{align*}
where the last inequality uses~\eqref{eq:csharp}. This holds for every $z$ and $Q$ just described. In particular, no independence between the estimated model and the label at the end of exploration is needed. Writing $D_0=H(\Lambda+\Lambda^2)$ and $\beta=\beta(q,\delta)$, we have on $\mathcal B$
\begin{equation}
 \E_P\left[\left.\sum_{t=\tau+1}^T Y_t\right|\mathcal D\right]
 \ge Lg_P-2LD_0\beta-B_0 .\label{eq:conditionalregret}
\end{equation}

\emph{Keep the oracle on its own history.} We next compare this quantity with the reward of the dynamic oracle. The oracle may have chosen different assignments during the first $\tau$ slots and need not have the same label as the learner in slot $\tau+1$. For this reason we apply~\eqref{eq:bridge} starting in slot 1, with the original label $z_1$ and horizon $T$. This gives
\[
 V^*_{P,T}(z_1)\le Tg_P+B_0.
\]
The left-hand side is an expected reward evaluated before exploration. It is a fixed number once $P,T,z_1$ are specified.

Define the random variable
\[
 R=V^*_{P,T}(z_1)-\E_P\left[\left.\sum_{t=1}^T Y_t\right|\mathcal D\right].
\]
By the tower property $\E_P R=\Reg_T(P)$. Since the first $\tau$ rewards are nonnegative, on $\mathcal B$ we obtain
\begin{align*}
 R&\le V^*_{P,T}(z_1)-\E_P\left[\left.\sum_{t=\tau+1}^T Y_t\right|\mathcal D\right]\\
 &\le Tg_P+B_0-(Lg_P-2LD_0\beta-B_0)\\
 &=(T-L)g_P+2LD_0\beta+2B_0\\
 &\le HC(q+1)+2TD_0\beta+2B_0 .
\end{align*}
The second inequality uses~\eqref{eq:conditionalregret}. The last uses $T-L=C(q+1)$, $L\le T$ and $0\le g_P\le H$. This calculation accounts for both occurrences of $B_0$, one for the oracle starting at $z_1$ and one for the learner starting at $Z_{\tau+1}$.

On $\mathcal B^c$ we still have $R\le HT$, since each slot reward is between zero and $H$. Consequently,
\begin{align*}
 \Reg_T(P)
 &=\E_P[\mathbf1_{\mathcal B}R]+\E_P[\mathbf1_{\mathcal B^c}R]\\
 &\le\Pr(\mathcal B)\big(HC(q+1)+2TD_0\beta+2B_0\big)\\
 &\quad+\Pr(\mathcal B^c)HT\\
 &\le HC(q+1)+2TD_0\beta+2B_0+\delta HT .
\end{align*}
This is~\eqref{eq:mainbound}. When $L=0$ the sum in~\eqref{eq:conditionalregret} is empty, and the same bound holds.

\emph{Derive the integer budget in~\eqref{eq:runccm}.} Let $T>1$ and put $\delta=1/T$. Substituting~\eqref{eq:confidence} into~\eqref{eq:mainbound} gives
\begin{align*}
 \Reg_T(P)&\le HC(q+1)+8TD_0\sqrt{\frac{S+\log(2EST)}{p_0 q}}\\
 &\quad+2B_0+H.
\end{align*}
Put
\[
 a=HC,\qquad b=8D_0\sqrt{\frac{S+\log(2EST)}{p_0}}.
\]
Only the two terms $aq$ and $bT/\sqrt q$ depend on $q$. First allow $q$ to take positive real values. For $f(x)=ax+bT/\sqrt x$,
\[
 f'(x)=a-\frac{bT}{2x^{3/2}},\qquad
 f''(x)=\frac{3bT}{4x^{5/2}}>0 .
\]
The derivative changes sign from negative to positive, so the minimum occurs at $x_*=(bT/(2a))^{2/3}$. Since $bT/\sqrt{x_*}=2ax_*$, we have $f(x_*)=3ax_*$.

The number of transitions must be an integer and must satisfy~\eqref{eq:minimumq}. Accordingly, set
\[
 q_{\min}=\left\lceil\frac{16}{p_0}\log(4EST)\right\rceil,\qquad
 q=\max\{q_{\min},\lceil x_*\rceil\}.
\]
Since $q\ge x_*$, the second term of $f$ can only decrease. Also $q\le x_*+1+q_{\min}$. Therefore
\begin{align*}
 f(q)&\le a(x_*+1+q_{\min})+bT/\sqrt{x_*}\\
 &=3ax_*+a(1+q_{\min})\\
 &=3\cdot2^{-2/3}a^{1/3}(bT)^{2/3}+a(1+q_{\min}).
\end{align*}
Now $a^{1/3}(bT)^{2/3}=(ab^2)^{1/3}T^{2/3}$ and
\[
 ab^2=64HC\{H(\Lambda+\Lambda^2)\}^2
              \frac{S+\log(2EST)}{p_0}.
\]
Substituting these expressions and adding $a+2B_0+H$ gives~\eqref{eq:optimized} whenever $C(q+1)\le T$. For fixed problem parameters, $x_*/T$ and $q_{\min}/T$ both tend to zero, so this condition holds for all sufficiently large $T$. The union bound in~\eqref{eq:union} was over transition rows. In particular, none of these terms involves the number of assignments.
\end{proof}
\else
\begin{proof}
Fix the exploration data, including the last label, and put $L=T-C(q+1)$ and $D_0=H(\Lambda+\Lambda^2)$. On the confidence event Lemmas~\ref{lem:biaspert} and~\ref{lem:transfer} give conditional exploitation reward at least $Lg_P-2LD_0\beta-B_0$. Subtract this from the fixed oracle bound $Tg_P+B_0$ of Lemma~\ref{lem:span}. Since $g_P\le H$ and failure costs at most $HT$, averaging gives~\eqref{eq:mainbound}. For $\delta=1/T$, put $a=HC$, $b=8D_0\sqrt{(S+\log(2EST))/p_0}$ and $q_{\min}=\lceil16p_0^{-1}\log(4EST)\rceil$. Minimizing $aq+bT/\sqrt q$ and rounding up gives $q=\max\{q_{\min},\lceil(bT/(2a))^{2/3}\rceil\}$ and~\eqref{eq:optimized}.
\end{proof}
\fi

\begin{corollary}[Finite planner]\label{cor:finite}
\ifdefined\fullpaper
Under the hypotheses of Theorem~\ref{thm:main}, fix an integer $D\ge1$. One admissible choice is $D=1$ for $\rho=0$ and otherwise
\[
 D=\max\{1,\lceil\log T/(-\log\rho)\rceil\}.
\]
\fi
After exploration, use finite-horizon backward induction under the fitted model with all ages above $D$ recorded as $D$, where $\rho^D\le1/T$. Bound~\eqref{eq:mainbound} increases by at most $2H(1+\Lambda)$.
\end{corollary}
\ifdefined\fullpaper
\begin{proof}
Fix a realization of the cover observations, let $Q=\widehat P$ for this realization, and put $L=T-C(q+1)$. All edges have now been observed. Let $z$ denote the label at the beginning of the first of the remaining $L$ slots.

\emph{Separate memory error from fitting error.}
We compare three quantities at the same initial label. These are the true optimum, the value predicted by the capped recursion, and the true reward of the policy selected by that recursion. Each adjacent comparison incurs one copy of the one-step error per remaining slot.
For any label $z'$ write $c_D(z')$ for the label obtained by replacing every age $y$ by $\min\{y,D\}$, leaving the last observed states unchanged. For example, suppose the last observed state of an edge is $s$ and its age is $D+2$. Under the fitted model the prediction at that age would be $\delta_s Q_e^{D+2}$. The finite planner uses $\delta_s Q_e^D$. If the edge is left unselected for one more slot, the planner again uses $\delta_s Q_e^D$.

More generally, if the edge is not selected, its new recorded age is
\[
 \min\{\min\{y,D\}+1,D\}=\min\{y+1,D\}.
\]
If it is selected, the new age is one in both descriptions. Consequently, for every observation vector $x_A$,
\[
 c_D(U(z',A,x_A))=c_D(U(c_D(z'),A,x_A)).
\]
This identity allows us to evaluate the finite planner at actual labels. Let $W_\ell(z')$ be its optimal expected reward over $\ell$ slots when initialized at $c_D(z')$. Write $\bar r_D$ and $K_D^A$ for the reward and next-label expectation computed using the capped predictions. Then $W_0=0$ and
\begin{equation}
 W_\ell(z')=\max_A\{\bar r_D(z',A)+K_D^A W_{\ell-1}(z')\}.
 \label{eq:cappedrec}
\end{equation}

For $y>D$, insert the uncapped fitted prediction. The discrepancy due to truncation alone is
\begin{align*}
 &\TV((\delta_s Q_e^{y-D})Q_e^D,\delta_s Q_e^D)\\
 &\qquad\le\rho^D\TV(\delta_s Q_e^{y-D},\delta_s)
 \le\rho^D .
\end{align*}
For $y\le D$ the two fitted predictions agree. Hence, for every age $y$,
\begin{align*}
 &\TV(\delta_s P_e^y,\delta_s Q_e^{\min(y,D)})\\
 &\le\TV(\delta_s P_e^y,\delta_s Q_e^y)
 +\TV(\delta_s Q_e^y,\delta_s Q_e^{\min(y,D)})\\
 &\le\Lambda\Delta(P,Q)+\rho^D=:u ,
\end{align*}
where the first term in the last line follows from~\eqref{eq:power}.

For two copies of the capped system, repeat the simulation in Lemma~\ref{lem:span}. After the first common play of an edge the two capped ages at the next play are both $\min(d,D)\ge1$. A disagreement therefore propagates with probability at most $\rho^{\min(d,D)}\le\rho$. The first discrepancy costs at most one. Summing the same geometric series shows that changing one label changes $W_\ell$ by at most $\Lambda$, uniformly in $\ell$. Applying the substitutions in Lemma~\ref{lem:biaspert} to $W_\ell$ gives for each $z,A$
\begin{align*}
 |\bar r_P-\bar r_D|&\le Hu,\\
 |(K_P^A-K_D^A)W_\ell|&\le H\Lambda u .
\end{align*}
Set $K=H(1+\Lambda)u$.

\emph{Compare optimal values.} Put
\[
 d_\ell=\sup_{z'}|V^*_{P,\ell}(z')-W_\ell(z')|,
\]
where the supremum is over labels for which every edge has been observed. For the same $z'$ and $A$ the difference between the corresponding expressions in~\eqref{eq:finiteDP} and~\eqref{eq:cappedrec} is
\begin{align*}
 &\bar r_P(z',A)+K_P^A V^*_{P,\ell-1}(z')
   -\bar r_D(z',A)-K_D^A W_{\ell-1}(z')\\
 &=\bar r_P(z',A)-\bar r_D(z',A)\\
 &\quad+(K_P^A-K_D^A)W_{\ell-1}(z')\\
 &\quad+K_P^A(V^*_{P,\ell-1}-W_{\ell-1})(z').
\end{align*}
The first two terms on the right have absolute values summing to at most $K$. The last is an expectation of a function whose absolute value is at most $d_{\ell-1}$, so its absolute value is at most $d_{\ell-1}$ as well.

If two lists of numbers $(a_A)$ and $(b_A)$ satisfy $|a_A-b_A|\le r$ for every $A$, then $a_A\le b_A+r\le\max_{A'}b_{A'}+r$. Maximizing the left-hand side and interchanging the two lists gives $|\max_A a_A-\max_A b_A|\le r$. Applying this observation here yields
\[
 d_\ell\le K+d_{\ell-1}\le 2K+d_{\ell-2}
 \le\cdots\le\ell K+d_0=\ell K,
\]
since both zero-slot values are zero. In particular,
\begin{equation}
 W_L(z)\ge V^*_{P,L}(z)-LK.\label{eq:capopt}
\end{equation}

\emph{Evaluate the chosen policy.} The left-hand side of~\eqref{eq:capopt} is the expected reward computed by the finite planner. We still need to bound the reward when its chosen actions are played on the true channels. Index the remaining slots by $t=1,\ldots,L$, so $Z_1=z$. At slot $t$ there are $\ell=L-t+1$ slots remaining, including the present one. By the choice of $A_t$,
\[
 W_\ell(Z_t)=\bar r_D(Z_t,A_t)+K_D^{A_t}W_{\ell-1}(Z_t).
\]
Under $P$, the conditional expectation instead satisfies
\begin{align*}
 &\E_P[Y_t+W_{\ell-1}(Z_{t+1})\mid H_t,A_t]\\
 &=\bar r_P(Z_t,A_t)+K_P^{A_t}W_{\ell-1}(Z_t)\\
 &\ge\bar r_D(Z_t,A_t)+K_D^{A_t}W_{\ell-1}(Z_t)-K\\
 &=W_\ell(Z_t)-K .
\end{align*}
Taking expectations and summing gives
\begin{align*}
 \E_P\sum_{t=1}^L Y_t
 &\ge\sum_{t=1}^L\E_P[W_{L-t+1}(Z_t)-W_{L-t}(Z_{t+1})]-LK\\
 &=W_L(z)-\E_P W_0(Z_{L+1})-LK\\
 &\ge V^*_{P,L}(z)-2LK .
\end{align*}
The equality uses cancellation at each intermediate label. The last inequality uses $W_0=0$ and~\eqref{eq:capopt}.

By~\eqref{eq:bridge}, $V^*_{P,L}(z)\ge Lg_P-B_0$. Also,
\begin{align*}
 2LK&=2LH(1+\Lambda)(\Lambda\Delta(P,Q)+\rho^D)\\
 &=2LH(\Lambda+\Lambda^2)\Delta(P,Q)
   +2LH(1+\Lambda)\rho^D .
\end{align*}
On $\mathcal B$ the first term is at most $2LD_0\beta$ in the notation of~\eqref{eq:conditionalregret}. Since $L\le T$ and $T\rho^D\le1$, the second term is at most $2H(1+\Lambda)$. Thus the conditional lower bound in~\eqref{eq:conditionalregret} is reduced by at most this amount. On $\mathcal B^c$ we use the same bound $HT$ as before. Averaging proves the corollary.
\end{proof}

\subsection{Restarting without knowing the horizon}
A restart discards estimation data. It does not reset any physical path. We compare each block to its length times $g_P$, so the oracle need never restart or share the learner's boundary labels.
Take successive epochs of planned lengths $N_j=2^j$, $j\ge0$. On entering epoch $j$ choose $\delta_j=(N_j+1)^{-2}$ and use fresh cover data. Conditional on the entering history, the initial states need not be stationary. Lemma~\ref{lem:estimate} applies for every starting law. Use a whole epoch for exploration if the required cover cannot fit.

For a completed epoch or a prefix of length $l\le N_j$, let $R_j(l)$ be its expected reward conditional on entry. Write $\tau_j=C(q_j+1)$ and $\beta_j=\beta(q_j,\delta_j)$. When the planned cover fits and meets the concentration threshold,
\begin{align*}
 lg_P-R_j(l)
 &\le H\min(l,\tau_j)+B_0\\
 &\quad+2N_j H(\Lambda+\Lambda^2)\beta_j+HN_j\delta_j .
\end{align*}
Indeed, for $l\le\tau_j$ nonnegative rewards suffice. Otherwise apply~\eqref{eq:transfer} conditionally for $l-\tau_j$ slots and bound a failed epoch by $HN_j$. This argument covers a final partial epoch without using data beyond the stopping horizon.

With $q_j=\lceil(N_j/C)^{2/3}\rceil$, the estimation term is of order $N_j^{2/3}\sqrt{\log(2N_j)}$ at fixed parameters. To attain the optimized logarithmic factor take instead
\[
 q_j=\max\left\{q_{\min,j},
 \left\lceil (N_j/C)^{2/3}(\log(2N_j))^{1/3}\right\rceil\right\},
\]
where $q_{\min,j}$ is the lemma's rounded threshold at $\delta_j$. For all sufficiently large $j$, the power term dominates the threshold and the cover fits. Exploration and estimation then both cost $O(N_j^{2/3}(\log(2N_j))^{1/3})$.

For $J$ the last epoch entered, $2^J\le T$ and
\[
 \sum_{j=0}^J N_j^{2/3}\le
 2^{2J/3}\sum_{i\ge0}2^{-2i/3}\le\frac{T^{2/3}}{1-2^{-2/3}}.
\]
Since $\log(2N_j)\le\log(2T)$ for $j\le J$, the weighted sum is bounded by $T^{2/3}(\log(2T))^{1/3}/(1-2^{-2/3})$. Also,
\[
 \sum_{j=0}^J HN_j\delta_j
 =H\sum_{j=0}^J\frac{2^j}{(2^j+1)^2}
 \le H\sum_{j=0}^\infty 2^{-j}=2H.
\]
To see how many bias terms remain, let $l_j$ be the actual number of slots in epoch $j$. Then $\sum_{j=0}^J l_j=T$, and taking expectations over the histories at the beginnings of the epochs gives
\[
 \Reg_T(P)\le B_0+\sum_{j=0}^J\big(l_j g_P-\E R_j(l_j)\big).
\]
The first $B_0$ comes from applying~\eqref{eq:bridge} once to the full oracle horizon. Each of the $J+1$ terms in the sum contributes at most one more $B_0$. This gives at most $(J+2)B_0$ in all. The finitely many initial epochs in which the cover cannot fit or the estimation threshold fails contribute at most $H$ times their combined length.
Thus for fixed parameters the adjusted schedule gives $\Reg_T(P)=O(T^{2/3}(\log(2T))^{1/3})$. Keeping the original schedule replaces the logarithmic exponent by $1/2$.
\else
\noindent\emph{Argument.} Capping changes each predicted observation law by at most $\rho^D$. Two finite-horizon Bellman comparisons, one for the optimum and one for the deployed selector, cost at most $2TH(1+\Lambda)\rho^D$ beyond the model-estimation term.

For unknown $T$, restart in epochs of length $N=2^j$ with $\delta_j=(N+1)^{-2}$ and fresh covers. Taking $q_j=\lceil(N/C)^{2/3}\rceil$ gives $O(T^{2/3}\sqrt{\log(2T)})$ for fixed parameters. Multiplying the unrounded budget by $(\log(2N))^{1/3}$ gives $O(T^{2/3}(\log(2T))^{1/3})$ by geometric summation. Charge early epochs missing either threshold in full.
\fi

\section{Polynomial-Time Approximation and Approximation Regret}\label{sec:indexmatching}
\ifdefined\fullpaper
We now replace joint planning by three calculations. First, a relaxation bounds the value of any schedule by charging for endpoint capacity and for each edge's elapsed time. Second, a scheduling rule earns enough reward plus potential change to cover the edge charges. Third, a comparison at a fixed decision transfers that inequality from a finite table to the physical channels. These steps respectively give the upper bound, the achievable fraction and the cost of learning.
\fi
Balanced-Price Matching (BPM) designates the edges whose observations it will use. Each edge's waiting threshold depends on prices at its two endpoints.

\begin{assumption}[Monotone model class]\label{ass:gmsclass}
If edge $e$ was last observed in state $k$ and has age $t\ge1$, its next
observed state is $j\ne k$ with probability
\begin{equation}
g_e(k,j,t)=f_{e,k}(t)\nu_e(k,j).                                  \label{eq:monosep}
\end{equation}
The functions are nondecreasing, positive at one and have a bounded continuous piecewise-linear rational breakpoint representation of polynomial size. Positive switching weights give a strongly connected graph. Write $K_e(t)$ for this stochastic matrix. Given the physical history and chosen matching, observations are independent with rows $K_e(t)_{k,\cdot}$ indexed by the last physical play. Diagonal entries supply the remaining mass. Rewards, switching weights and breakpoint data are explicit rationals for the complexity claims.
\end{assumption}

A bounded finite-piece linear age function is eventually constant. For genuine Markov powers this would force $P^D=P^{D+1}$ for some $D$. We use breakpoints as a planning representation and handle actual persistent Markov channels through approximation below. Charging the previously observed reward at each play changes an edge's cumulative reward by at most one.

\ifdefined\fullpaper
\subsection{An upper bound from play frequencies}
\fi
Let $x_{e,k,t}\ge0$ count plays per slot following state $k$ at age $t$, $r_{e,k}=r_e(k)$, and $\delta(v)$ denote edges incident to $v$. The relaxation maximizes $\sum_{e,k,t}r_{e,k}x_{e,k,t}$ subject to
\begin{align}
\sum_{e\in\delta(v),k,t}x_{e,k,t}&\le1, &&v\in U\cup V,       \label{eq:mwvertex}\\
\sum_{k,t}t x_{e,k,t}&\le1, &&e\in\mathcal E,                         \label{eq:mwlocal}
\end{align}
and, for each edge $e$ and state $j$, flow balance
\[
 \sum_t x_{e,j,t}=\sum_{k,t}x_{e,k,t}K_e(t)_{kj}.
\]
Each visit is followed by one departure except at block boundaries. The dual uses nonnegative vertex and time prices $\lambda_v,w_e$ and unrestricted state potentials $v_{e,k}$. Define
\begin{equation}
\begin{aligned}
\Delta v_{e,k}&=\sum_{j\ne k}\nu_e(k,j)(v_{e,j}-v_{e,k}),\\
c_e&=\lambda_u+\lambda_v,\qquad e=(u,v).
\end{aligned}
\end{equation}
The dual minimizes the sum on the right subject to the inequalities on the left for all $e,k,t$. Tight means equality.
\begin{equation}
c_e+t w_e\ge r_{e,k}+f_{e,k}(t)\Delta v_{e,k},\qquad
\sum_v\lambda_v+\sum_ew_e.                                  \label{eq:mwdual}
\end{equation}

\ifdefined\fullpaper
\subsection{Why every scheduling policy satisfies the relaxation}
Fix a horizon $L$ and a policy $\phi$. We do not assume that the frequencies of its plays have limits. We first derive the inequalities satisfied by their expectations for this finite $L$. This will allow us to apply the same argument to a different policy for each horizon.

There are two clocks. A matching consumes one slot on each incident vertex. A play of an edge at age $t$ accounts for $t$ elapsed slots on that edge, including the slots when other edges used its endpoints. This explains the different coefficients in~\eqref{eq:mwvertex} and~\eqref{eq:mwlocal}.
Start with known last observations and ages $a_e\ge1$. For a horizon $L$ define $N_{e,k,t}$ as the number of plays of $e$ with preceding state $k$ and age $t$. Set $x^L_{e,k,t}=\E N_{e,k,t}/L$. For any vertex $v$,
\begin{align*}
 \sum_{e\in\delta(v),k,t}x^L_{e,k,t}
 &=\frac1L\E\sum_{s=1}^L\sum_{e\in\delta(v)}\mathbf1\{e\in A_s\}\\
 &\le\frac1L\E\sum_{s=1}^L1=1.
\end{align*}
The equality counts each play of an incident edge once, according to its last state and age. The inequality holds because the assignment in slot $s$ contains at most one edge incident to $v$. This proves~\eqref{eq:mwvertex} for the finite-horizon frequencies.

Suppose an edge is played at slots $s_1<\cdots<s_b$. For $b>0$, its successive waiting times sum to
\[
 a_e+s_1-1+\sum_{i=2}^b(s_i-s_{i-1})=a_e+s_b-1 .
\]
For $b=0$ the sum is zero. Thus $\sum_{k,t}t x^L_{e,k,t}\le1+(a_e-1)/L$. A slot in the middle of a long wait uses one unit of this time budget even though no play of this edge occurs there.

Write $J_0$ for the last known state and $J_i$ for the observation on play $i$ of this edge. For each state $j$,
\begin{align*}
 &\sum_{i=1}^b(\mathbf1_{\{J_i=j\}}-\mathbf1_{\{J_{i-1}=j\}})\\
 &\qquad=\mathbf1_{\{J_b=j\}}-\mathbf1_{\{J_0=j\}} .
\end{align*}
The identity holds pathwise even at a random play count. To compute the expected number of arrivals, let $I_{s,k,t}$ indicate that $e$ is played in slot $s$ with preceding state $k$ and age $t$. This event is known given $H_s,A_s$. Consequently
\begin{align*}
 &\E[I_{s,k,t}\mathbf1\{X_{e,s}=j\}\mid H_s,A_s]\\
 &\qquad=I_{s,k,t}K_e(t)_{kj}.
\end{align*}
Taking expectations and summing over $s,k,t$ gives
\[
 \E\sum_{i=1}^b\mathbf1\{J_i=j\}
 =\sum_{k,t}\E[N_{e,k,t}]K_e(t)_{kj}.
\]
On the other hand, the number of departures from state $j$ is exactly $\sum_t N_{e,j,t}$. Dividing the difference by $L$ and using the preceding cancellation gives
\[
 \left|\sum_{k,t} x^L_{e,k,t}K_e(t)_{kj}
                 -\sum_t x^L_{e,j,t}\right|\le 1/L .
\]
The same cancellation for rewards gives
$\sum_{i=1}^b[r_{e,J_i}-r_{e,J_{i-1}}]=r_{e,J_b}-r_{e,J_0}$.
This explains the previous-state charge. On each edge only the first and last terms differ, hence the normalized objective is within $E/L$ of actual average reward.

Include age one and the positive integer floors and ceilings of all breakpoints in a set $\mathcal T_e$. For an integer age $t$ strictly between consecutive candidates $a,b$, no breakpoint lies in the interior of that segment. Set $\lambda=(b-t)/(b-a)$. Then
\[
 t=\lambda a+(1-\lambda)b,\quad
 K_e(t)=\lambda K_e(a)+(1-\lambda)K_e(b).
\]
Split the mass at $t$ in these proportions between the two ages. This preserves its reward, vertex use, flow and time. Beyond the last candidate the bounded final affine piece is constant. Move all later mass to that candidate, preserving everything except possibly decreasing time. If the entire law is constant, age one suffices.

For example, if two consecutive candidate ages are 3 and 7, a play at age 4 contributes $3/4$ of its mass to age 3 and $1/4$ to age 7. Its contribution to the time constraint is still $(3/4)3+(1/4)7=4$. No physical play is moved. This replacement concerns only the expected counts in the relaxation.

\emph{Pass to the limit after reducing the ages.}
Without the endpoint reduction the number of age coordinates would grow with $L$. The time budget bounds the frequency at ages $t\ge M$ by $(1+(a_e-1)/L)/M$. It need not make their time-weighted contribution small. The reduced list depends only on the given tables.
The resulting vectors lie in a fixed finite box because each coordinate is a play frequency in $[0,1]$. Choose horizons along which expected average reward approaches its limit superior and extract a convergent subsequence of the reduced vectors. In the limit the time excess and state discrepancies vanish, so the vector is feasible and has objective equal to that limit superior. This applies even if a different optimal policy is used for each $L$. If an edge initially lacks an observation, omit its first play in the counting argument. This changes total reward by at most one per edge and all remaining gaps lie inside the horizon.

For each play type, the expected change in state potential is
\[
 \sum_j K_e(t)_{kj}v_{e,j}-v_{e,k}
 = f_{e,k}(t)\Delta v_{e,k}.
\]
Multiply~\eqref{eq:mwdual} by a feasible $x_{e,k,t}$ and sum. Flow conservation makes the sum of these changes zero. For nonnegative prices the remaining terms satisfy
\begin{align*}
 \sum_{e,k,t}r_{e,k}x_{e,k,t}
 &\le\sum_v\lambda_v\sum_{e\in\delta(v),k,t}x_{e,k,t}\\
 &\quad+\sum_e w_e\sum_{k,t}t x_{e,k,t}\\
 &\le\sum_v\lambda_v+\sum_e w_e .
\end{align*}
Consequently every feasible price system bounds the oracle, including an oracle that exploits feedback from every edge of a full assignment. Under the general breakpoint model we use the limit superior of optimal finite-horizon average returns for this upper bound. The argument does not require an average-reward Bellman equation for that model.

\subsection{Solving one edge at a given activation price}
\fi
For activation price $c\ge0$, define the single-edge excess value
\begin{equation}
F_e(c)=\min_{h\ge0,v}\{h:c+th\ge r_{e,k}+f_{e,k}(t)\Delta v_{e,k},
\ \forall k,t\}.                                               \label{eq:singleH}
\end{equation}
It is continuous, convex, nonincreasing, $1$-Lipschitz, and polynomially
evaluable by a finite LP. Test age one and positive floors and ceilings of breakpoints. Interpolation covers intervening integers and the final piece is constant.
\ifdefined\fullpaper
Fix one edge and omit its index. Let $X$ be the nonnegative vectors on states and candidate ages satisfying state balance and $\sum_{k,t}t x_{k,t}\le1$. The only capacity constraint left after charging $c$ for activation is the edge's own time budget. To see the dual explicitly, add to $\sum_{k,t}(r_k-c)x_{k,t}$ the term $h(1-\sum t x_{k,t})$, $h\ge0$, and the inflow minus outflow at each state multiplied by $v_j$. Collecting terms gives
\[
 h+\sum_{k,t}x_{k,t}
       (r_k-c-th+f_k(t)\Delta v_k).
\]
Its supremum over unconstrained nonnegative $x$ is finite exactly when every coefficient in parentheses is nonpositive. In that case the supremum is $h$. An inequality holding at adjacent candidates holds at intermediate integer ages by interpolation. On the final constant piece $h\ge0$ makes the left side of~\eqref{eq:singleH} nondecreasing. The endpoint dual thus suffices for every integer age.

In particular, if one coefficient were positive, assigning arbitrarily large mass to that coordinate and zero to all the others would make this supremum infinite. If every coefficient is nonpositive the supremum is attained at the zero vector. This explains why there is one dual inequality for each pair $(k,t)$.

The primal is feasible at zero and compact since $\sum x_{k,t}\le1$. The dual is feasible at $h=1,v=0$. Finite linear programming duality~\cite{schrijver1986} gives attained optima and
\begin{equation}
 F_e(c)=\max_{x\in X}\{a(x)-cb(x)\},\quad
 \begin{aligned}
 a(x)&=\sum_{k,t}r_k x_{k,t},\\
 b(x)&=\sum_{k,t}x_{k,t}.
 \end{aligned}\label{eq:localdual}
\end{equation}
For a fixed occupation vector $x$, raising the price by $d$ reduces the objective by exactly $d\,b(x)$. Since $t\ge1$ and $0\le r_k\le1$,
\[
 0\le\sum_{k,t}r_kx_{k,t}\le\sum_{k,t}x_{k,t}
 \le\sum_{k,t}t x_{k,t}\le1 .
\]
This argument applies to every optimizer when several vertices tie.
Here $0\le a(x)\le b(x)\le1$. For $c_1,c_2\ge0$ and $0\le\alpha\le1$, every feasible $x$ satisfies
\begin{align*}
 &a(x)-(\alpha c_1+(1-\alpha)c_2)b(x)\\
 &=\alpha(a(x)-c_1 b(x))+(1-\alpha)(a(x)-c_2 b(x))\\
 &\le\alpha F_e(c_1)+(1-\alpha)F_e(c_2).
\end{align*}
Maximizing over $x$ proves convexity. For $c'\ge c$ every objective decreases by between zero and $c'-c$. Evaluating at an optimizer for $c$ and then using monotonicity yields
\[
 F_e(c)-(c'-c)\le F_e(c')\le F_e(c).
\]
This proves continuity and the Lipschitz bound even at changes of optimizer. It also gives $0\le F_e(c)\le(1-c)_+$ directly from the bounds on $a,b$ and the zero vector.
\fi

\begin{lemma}[Local thresholds]\label{lem:gmsthreshold}
If $w_e=F_e(c_e)>0$, for every optimal $v_e$ normalized by $\min_k v_{e,k}=0$, each
state has a tight constraint in~\eqref{eq:mwdual}.  Let $t_{e,k}$ be its
smallest tight integer endpoint.  If $\Delta v_{e,k}<0$, then $t_{e,k}=1$.
\end{lemma}
\ifdefined\fullpaper
\begin{proof}
Two implications are needed. Zero duality gap forces tightness on the support of an optimal occupation vector. Irreducibility then ensures that this support contains a play from every state. Without the second implication the first would give no threshold for an unvisited state.
Fix an edge $e$ for which $w_e>0$. In this proof we omit the subscript $e$ and write $c=c_e$, $h=w_e$. Let $x=(x_{k,t})$ be an optimal solution of~\eqref{eq:localdual} and let $(h,v)$ be any optimal solution of~\eqref{eq:singleH}. Subtracting $\min_j v_j$ from each $v_k$ leaves all the differences $v_j-v_k$ unchanged. Thus we may assume $\min_j v_j=0$.

For a state $k$ and a candidate age $t$, put
\[
 s_{k,t}=c+th-r_k-f_k(t)\Delta v_k .
\]
By feasibility $s_{k,t}\ge0$. We first show that $s_{k,t}=0$ whenever $x_{k,t}>0$. To see this, recall that
\[
 f_k(t)\Delta v_k=\sum_j K(t)_{kj}v_j-v_k .
\]
Multiplying by $x_{k,t}$ and summing over $k,t$ gives
\begin{align*}
 \sum_{k,t}x_{k,t} f_k(t)\Delta v_k
 &=\sum_j v_j\sum_{k,t}x_{k,t}K(t)_{kj}
    -\sum_k v_k\sum_t x_{k,t}\\
 &=\sum_j v_j\sum_t x_{j,t}-\sum_k v_k\sum_t x_{k,t}=0 .
\end{align*}
Here the second equality is precisely the flow balance equation at each state $j$. Since the two optimal objective values are equal,
\begin{align}
 0&=h-\sum_{k,t}(r_k-c)x_{k,t}\nonumber\\
 &=h\Big(1-\sum_{k,t}t x_{k,t}\Big)+\sum_{k,t}x_{k,t}s_{k,t}.
 \label{eq:slack}
\end{align}
Every term on the last line is nonnegative. Thus $x_{k,t}s_{k,t}=0$ for every $k,t$, as claimed. Also $h>0$, so~\eqref{eq:slack} implies $\sum_{k,t}t x_{k,t}=1$.

It remains to show that for each state $k$ there is at least one age $t$ with $x_{k,t}>0$. Put $m_k=\sum_t x_{k,t}$. We have just shown that at least one $m_k$ is positive. Suppose $m_k>0$ and $j\ne k$ satisfies $\nu(k,j)>0$. Then
\begin{align*}
 m_j&=\sum_{i,t}x_{i,t}K(t)_{ij}\\
 &\ge\sum_t x_{k,t}K(t)_{kj}\\
 &=\sum_t x_{k,t}f_k(t)\nu(k,j)\\
 &\ge m_k f_k(1)\nu(k,j)>0 .
\end{align*}
The first equality uses flow balance at $j$. The last inequality uses monotonicity of $f_k$ and $f_k(1)>0$. From a state with positive $m_k$ there is a directed path of positive switching weights to every other state. Applying the preceding implication successively along this path proves $m_j>0$ for every $j$. Since $m_j$ is a finite sum of nonnegative numbers, at least one of them is positive. This proves the existence of a tight candidate age at every state.

Finally, suppose $\Delta v_k<0$. For $t>1$,
\[
 s_{k,t}-s_{k,1}=(t-1)h-[f_k(t)-f_k(1)]\Delta v_k.
\]
The first term is strictly positive and the second term, including its minus sign, is nonnegative. Hence $s_{k,t}>s_{k,1}\ge0$ for every $t>1$. Since there is a tight age at $k$, it must be age one. Thus $t_{e,k}=1$.
\end{proof}
\else
\noindent\emph{Argument.} Strong connectivity propagates positive optimal play mass to every state. Complementary slackness then gives a tight age for each state.
\fi

Set $w_e=F_e(c_e)$ and choose vertex prices from the coupled balance equations
\begin{equation}
\lambda_v=\sum_{e\in\delta(v)}w_e,\qquad c_e=\lambda_u+\lambda_v. \label{eq:vectorbalance}
\end{equation}
The solution is the unique minimizer over $\lambda\ge0$ of
\begin{equation}
\Psi(\lambda)=\frac12\sum_v\lambda_v^2-
\sum_{e=(u,v)}\int_0^{\lambda_u+\lambda_v}F_e(s)\,ds,          \label{eq:pricepotential}
\end{equation}
a strongly convex potential. We use its gradient to compute prices.

\ifdefined\fullpaper
\paragraph{Existence and uniqueness of balanced prices}
Let $M_G$ be the unsigned vertex-edge incidence matrix. Thus $M_G^\top\lambda$ adds the two endpoint prices and $M_G w$ adds incident edge prices. For $s\ge0$ the derivative of $-\int_0^s F_e(u)\,du$ equals $-F_e(s)$ and is nondecreasing. This integral term is convex even at a kink of $F_e$. For $0\le a\le1$, the endpoint sum at $a\lambda+(1-a)\lambda'$ equals $a c_e+(1-a)c'_e$. Applying convexity at these two endpoint sums and using
\begin{align*}
 \|a\lambda+(1-a)\lambda'\|_2^2
 &=a\|\lambda\|_2^2+(1-a)\|\lambda'\|_2^2\\
 &\quad-a(1-a)\|\lambda-\lambda'\|_2^2
\end{align*}
gives
\begin{align*}
 \Psi(a\lambda+(1-a)\lambda')
 &\le a\Psi(\lambda)+(1-a)\Psi(\lambda')\\
 &\quad-\tfrac12 a(1-a)\|\lambda-\lambda'\|_2^2 .
\end{align*}
This proves strong convexity with parameter one. In particular, if there were two distinct minimizers, their midpoint would have a strictly smaller value.

Since $F_e\le1$ and $\lambda\ge0$,
\[
 \Psi(\lambda)\ge\tfrac12\|\lambda\|_2^2-
                       \sum_v\deg(v)\lambda_v .
\]
The quadratic dominates the linear term as the norm tends to infinity. A minimizing sequence is bounded and has a convergent subsequence in the closed orthant. Continuity gives a minimizer and strict convexity gives uniqueness. Its coordinate derivative is
\[
 G_v(\lambda)=\lambda_v-\sum_{e\in\delta(v)}F_e(c_e).
\]
At a positive coordinate, both directions are available so $G_v=0$. At a zero coordinate the derivative to the right must be nonnegative, while the formula gives $G_v\le0$. Thus $G_v=0$ there too. These are precisely~\eqref{eq:vectorbalance}. Conversely a zero gradient minimizes a convex function. This proof also covers isolated vertices, whose price is zero.

\paragraph{Why two endpoint charges appear}
For a single retained edge of value $w$, balance sets both endpoint prices to $w$. Its contribution to the upper bound is $w+w+w$. With shared endpoints the same count holds after summation because the incidence matrix has exactly two ones in each column. The scheduling proof only has to recover one copy of the total edge value.
\subsection{The designated schedule and physical completion}
\fi
Discard edges with $w_e=0$. On each remaining edge a state is \emph{good} if $\Delta v_{e,k}<0$ and \emph{bad} otherwise. A bad edge is ready at age $y\ge t_{e,k}$. To initialize, play each retained edge consecutively until it reaches a bad state. A minimum-potential state is bad and age-one irreducibility gives finite mean clearing time. Thereafter designate all good edges and greedily extend them to a maximal matching of good or ready edges. The next good edges form a subset of this matching.

Unmatched users may idle or use private zero-reward dummies. Let $\mathcal F_t$ contain the designated history and the randomized choices through the current action. A real completion is admissible if the designated observation vector conditional on $\mathcal F_t$ has its partial-play law. The controller discards all filler feedback, including during clearing. Independent autonomous channels satisfy this condition because integrating out an ignored play gives $P_e^aP_e^b=P_e^{a+b}$.
\ifdefined\fullpaper
\paragraph{What information is discarded}
An ignored observation can still affect a physical-play kernel. Suppose an edge was last observed in state $i$. Inserting one ignored play after $a$ transitions and observing again $b$ transitions later gives probability
\[
 \sum_j K_e(a)_{ij}K_e(b)_{jk}
\]
of state $k$. Without the insertion the probability is $K_e(a+b)_{ik}$. Equality for every starting state, destination and pair of gaps is exactly the matrix identity $K_e(a)K_e(b)=K_e(a+b)$. Repeatedly taking $b=1$ gives $K_e(t)=K_e(1)^t$. Conversely these powers compose, so a fixed list of ignored insertions can be removed one at a time.

For example, the cap $D=1$ makes $K(1)=K(2)=Q$. An ignored intermediate play would require $Q^2=Q$. For redraw persistence $0<\theta<1$ and at least two states with positive redraw mass, the persistence coefficients $\theta^2$ and $\theta$ differ. Thus the capped table cannot generally justify a physical completion. The true autonomous path still can.
For adaptive decisions on independent autonomous paths, condition on the designated history, including the initial observations, and on the controller's random choices through the action. Before the first decision the edge laws factor conditional on the known labels. Choosing the action reveals no new state. Upon receiving the designated vector, the conditional laws on those edges become point masses. Integrating out the filler observations leaves every other marginal unchanged. Independent physical transitions propagate each marginal one step, restoring the product prediction at the next decision. Induction proves the required conditional law, including during clearing. This argument requires that future decisions use no discarded feedback.

For general kernels one can instead restrict fillers to discarded edges whenever the free endpoints admit such a matching. Retained edges then have the same physical and designated gaps. If neither construction is available, the partial-matching guarantee still applies when idling is allowed.
\fi
Using ages since designated observations, define
\begin{equation}
\Phi_e(k,y)=v_{e,k}+w_e(\min\{y,t_{e,k}\}-1),\qquad
\Phi=\sum_{e:w_e>0}\Phi_e.                                             \label{eq:gmsphi}
\end{equation}

Its one-slot drift is the expected change in $\Phi$ from the current label to the next, conditional on the designated history and action.

\begin{theorem}[Balanced-price matching with a known model]\label{thm:gmsmatching}
\ifdefined\fullpaper
Under Assumption~\ref{ass:gmsclass}, start with a last observation and its age for every edge. Use partial matchings or full assignments satisfying the designated observation condition above, including during initialization. For nonnegative vertex prices set
\[
 w_e=F_e(c_e),\quad B=\sum_e w_e,\quad
 \xi=\sum_v\left|\lambda_v-\sum_{e\in\delta(v)}w_e\right|.
\]
Write $g_Q$ for the limit superior of optimal expected reward per slot over finite horizons from this start, and $\underline g_{\rm BPM}$ for BPM's limit inferior of expected reward per slot. Then
\begin{equation}\label{eq:twosides}
 g_Q\le3B+\xi,\qquad \underline g_{\rm BPM}\ge B-\xi .
\end{equation}
In particular balanced prices give $\underline g_{\rm BPM}\ge g_Q/3$. For $\epsilon>0$, the guarantee is $g_Q/(3+\epsilon)$ whenever $\xi\le\eta B$ and $0\le\eta\le\epsilon/(4+\epsilon)$. Given rational integer-endpoint tables, exact pricing and each designated decision have polynomial bit cost. The number of clearing slots is random. A full assignment also incurs the cost of completion.
\else
Under Assumption~\ref{ass:gmsclass}, start with known last observations and ages. Allow partial matchings or completions preserving the designated law. Put $g_Q=\limsup_{L\to\infty}V^*_{Q,L}(z)/L$. For nonnegative vertex prices let $w_e=F_e(c_e)$, $B=\sum_e w_e$ and $\xi=\sum_v|\lambda_v-\sum_{e\in\delta(v)}w_e|$. Then $g_Q\le3B+\xi$ and BPM's limit inferior of expected reward per slot is at least $B-\xi$. This gives $g_Q/3$ at balance and $g_Q/(3+\epsilon)$ if $\epsilon>0$ and $\xi\le\eta B$, $\eta=\epsilon/(4+\epsilon)$. With rational endpoint tables, exact pricing and each decision have polynomial bit cost plus completion cost.
\fi
\end{theorem}
\ifdefined\fullpaper
\begin{proof}
We first obtain an upper bound on the expected average reward of any policy. We then compare this bound with what the proposed policy earns. We do both calculations for the same prices $\lambda_v$ and $w_e=F_e(c_e)$. We allow the balance equations to hold with an error, so that the case of exact balance will follow by setting this error equal to zero.

For each vertex let
$d_v=\lambda_v-\sum_{e\in\delta(v)}w_e$.
Then $\xi=\sum_v|d_v|$. For a set $D$ of vertices, let $|e\cap D|$ denote the number of endpoints of $e$ in $D$. For example, an edge with both endpoints in $D$ occurs twice in the sum $\sum_{v\in D}\sum_{e\in\delta(v)}w_e$. An edge with exactly one endpoint in $D$ occurs once. Thus
\begin{align}
 \sum_{v\in D}\lambda_v
 &=\sum_{v\in D}\sum_{e\in\delta(v)}w_e+\sum_{v\in D}d_v\nonumber\\
 &=\sum_e|e\cap D|w_e+\sum_{v\in D}d_v .\label{eq:subsetprice}
\end{align}
Also,
\[
 \left|\sum_{v\in D}d_v\right|\le\sum_{v\in D}|d_v|\le\xi .
\]
In particular, taking $D=U\cup V$ in~\eqref{eq:subsetprice} gives
\[
 \sum_v\lambda_v=2\sum_e w_e+\sum_v d_v\le2B+\xi .
\]
At the given endpoint prices choose optimal local potentials for every edge, including edges whose $F_e$ vanishes. They make the dual feasible. The occupation upper bound therefore gives
\begin{equation}
 g_Q\le\sum_v\lambda_v+B\le3B+\xi .\label{eq:bpmupper}
\end{equation}
Dropping zero-price edges from scheduling does not remove their constraints from this comparison.

\medskip\noindent\emph{Initialization.}
Fix a retained edge $e$ and choose $k_0$ with $v_{e,k_0}=\min_j v_{e,j}$. Then
\[
 \Delta v_{e,k_0}=\sum_{j\ne k_0}\nu_e(k_0,j)(v_{e,j}-v_{e,k_0})\ge0.
\]
Thus $k_0$ is a bad state. We show that the expected number of consecutive plays needed to observe a bad state is finite, regardless of the state and age at which we start.

After the first play, each subsequent consecutive play has age one. For every possible state $i$ observed on the first play, choose a path $i=i_0,i_1,\ldots,i_l=k_0$ with positive switching weights and no repeated state. If $i=k_0$, no further play is needed. Otherwise $l\le|\cS_e|-1$ and the probability of following this path in $l$ consecutive transitions is
\[
 \prod_{a=0}^{l-1} f_{e,i_a}(1)\nu_e(i_a,i_{a+1})>0 .
\]
If the path reaches another bad state before $k_0$, the clearing procedure can stop there. Put $b_e=|\cS_e|$ and let $p_e$ be the minimum of the displayed products over all starting states, with the empty product equal to one. There are finitely many states, so $p_e>0$.

Let $N_e$ be the number of additional plays after the first play until a bad state is observed. Conditional on the history after $jb_e$ additional plays, if a bad state has not yet been seen, the probability of seeing one within the next $b_e$ plays is at least $p_e$. Consequently,
\begin{align*}
 \Pr(N_e>(j+1)b_e)&\le(1-p_e)\Pr(N_e>jb_e)\\
 &\le\cdots\le(1-p_e)^{j+1}.
\end{align*}
Since $N_e$ is nonnegative and integer valued,
\[
 \E N_e=\sum_{n\ge0}\Pr(N_e>n)
 \le b_e\sum_{j\ge0}(1-p_e)^j=b_e/p_e .
\]
This bound holds conditionally on the history at which we start clearing $e$. Summing $1+b_e/p_e$ over the finitely many retained edges shows that the total clearing time $S_0$ has finite expectation. If there are no retained edges, put $S_0=0$.

The word bad refers to the last designated observation. Once we have observed a bad state on one edge and start clearing another, the former edge may change its physical state. Its last designated observation, however, remains unchanged. In a full assignment this is also true if the edge is used as a filler, since the filler feedback is discarded and the designated observations have the stipulated conditional law.

Immediately after clearing every retained edge is bad. If the good edges at a decision form a matching, we can first designate all of them and extend greedily. Every edge outside this matching of designated plays was bad and stays bad in the designated record. Thus all good edges at the next decision belong to the matching just played, and each has age one. Induction proves feasibility and the age-one assertion at every subsequent decision.

\medskip\noindent\emph{Change of potential on one edge.}
Fix a slot $t>S_0$ and condition on $\mathcal F_t$. Thus we know the designated matching $M$, and for each retained edge we know its last designated state $k$ and its age $y$. We first consider $e\in M$. Omit the subscript $e$ on the local quantities. If the new observation is $j$, the next label of this edge is $(j,1)$ and
\[
 \Phi_e(j,1)=v_j+w(\min\{1,t_j\}-1)=v_j.
\]
In particular, the threshold $t_j$ of the newly observed state does not enter this value. The probability of observing $j$ is $K(y)_{kj}$. Hence
\begin{align*}
 \E[\Delta\Phi_e\mid\mathcal F_t]
 &=\sum_j K(y)_{kj}v_j-v_k-w(\min\{y,t_k\}-1)\\
 &=\sum_{j\ne k} K(y)_{kj}(v_j-v_k)\\
 &\quad-w(\min\{y,t_k\}-1)\\
 &=f_k(y)\Delta v_k-w(\min\{y,t_k\}-1).
\end{align*}
The second equality follows from $\sum_j K(y)_{kj}=1$. In the last equality we used~\eqref{eq:monosep}. Write $C_e(k,y)=r_k+\E[\Delta\Phi_e\mid\mathcal F_t]$.
The charge $r_k$ is known at decision time. By tightness,
\[
 r_k+f_k(t_k)\Delta v_k=c+t_k w .
\]
Suppose first that the edge is good. Then $\Delta v_k<0$. Lemma~\ref{lem:gmsthreshold} gives $t_k=1$, and we have shown that $y=1$. Thus
\[
 C_e(k,1)=r_k+f_k(1)\Delta v_k=c+w .
\]
Suppose instead that the edge is bad. Since it was designated it must be ready, i.e., $y\ge t_k$. In this case $\Delta v_k\ge0$, so $f_k(y)\Delta v_k\ge f_k(t_k)\Delta v_k$. Also $\min\{y,t_k\}=t_k$. It follows that
\begin{align*}
 C_e(k,y)&=r_k+f_k(y)\Delta v_k-w(t_k-1)\\
 &\ge r_k+f_k(t_k)\Delta v_k-w(t_k-1)\\
 &=c+t_kw-w(t_k-1)=c+w.
\end{align*}
Restoring edge indices yields for every designated edge
\begin{equation}
 r_{e,k}+\E[\Delta\Phi_e\mid\mathcal F_t]\ge c_e+w_e .
 \label{eq:gmsplaycredit}
\end{equation}
We next consider $e\notin M$ with $w_e>0$. Since every good edge is in $M$, this edge must be bad. Its next label is $(k,y+1)$ with probability one. Its potential increment is exactly
\[
 w_e\big(\min\{y+1,t_k\}-\min\{y,t_k\}\big)
 =\begin{cases}w_e&y<t_k,\\0&y\ge t_k.\end{cases}
\]
\medskip\noindent\emph{Summing over the edges.}
Let $N$ be the set of retained bad edges with $y<t_k$, and let $\mathcal G$ be the set of all good or ready retained edges. These two sets partition the retained edges. In particular $M\subseteq\mathcal G$. Let $k_e$ be the last observed state on $e$ and put
\[
 \widetilde Y_t=\sum_{e\in M}r_{e,k_e},\qquad
 \Delta\Phi=\sum_{e:w_e>0}\Delta\Phi_e .
\]
The following table lists lower bounds on conditional charge plus drift for a retained edge. Membership is determined before the new observation.
\begin{center}
\begin{tabular}{@{}ll@{}}
\toprule
Status at the decision & Credit\\
\midrule
Good, necessarily designated & $c_e+w_e$\\
Ready bad, designated & $c_e+w_e$\\
Ready bad, omitted & $0$\\
Bad, below threshold & $w_e$\\
\bottomrule
\end{tabular}
\end{center}
A ready omitted edge has reached its potential cap. Its contribution will be accounted for at a covered endpoint.
There are three contributions to the conditional expectation below. For $e\in M$ we apply~\eqref{eq:gmsplaycredit}. For $e\in N$ the potential increases by $w_e$. For $e\in\mathcal G\setminus M$ neither a charge nor a change in potential occurs. Consequently,
\begin{align}
 \E[\widetilde Y_t+\Delta\Phi\mid\mathcal F_t]
 &\ge\sum_{e\in M}(c_e+w_e)+\sum_{e\in N}w_e\nonumber\\
 &=\sum_{v\in V(M)}\lambda_v
   +\sum_{e\in M}w_e+\sum_{e\in N}w_e .\label{eq:matchcredit}
\end{align}
Here $V(M)$ is the set of endpoints of edges in $M$. The equality follows since $c_e=\lambda_u+\lambda_v$ for $e=(u,v)$ and no two edges in $M$ share an endpoint.

If an edge in $\mathcal G$ had neither endpoint in $V(M)$, the greedy extension could still add it. Since $M$ is maximal, this cannot happen. Thus $|e\cap V(M)|\ge1$ for every $e\in\mathcal G$, including those that were not designated. Applying~\eqref{eq:subsetprice} with $D=V(M)$ gives
\begin{align*}
 \sum_{v\in V(M)}\lambda_v
 &=\sum_e |e\cap V(M)|w_e+\sum_{v\in V(M)}d_v\\
 &\ge\sum_{e\in\mathcal G}|e\cap V(M)|w_e-\xi\\
 &\ge\sum_{e\in\mathcal G}w_e-\xi .
\end{align*}
For example, if two ready edges share one user and only the first is chosen, the user's balanced price already includes both edge prices. Substituting this inequality in~\eqref{eq:matchcredit} and dropping the nonnegative term $\sum_{e\in M}w_e$ now gives
\begin{equation}
 \E[\widetilde Y_t+\Delta\Phi\mid\mathcal F_t]
 \ge\sum_{e\in\mathcal G}w_e+\sum_{e\in N}w_e-\xi
 =B-\xi .\label{eq:gmsdrift3}
\end{equation}
Notice that we used only the fact that every edge in $\mathcal G$ has at least one endpoint in $V(M)$. We did not compare the weight of $M$ with the weight of any other matching.

\medskip\noindent\emph{From charged rewards to observed rewards.}
Normalize the local potentials to have minimum zero. Their sum has a finite upper bound
\[
 D_\Phi=\sum_{e:w_e>0}
 \big[\max_k v_{e,k}+w_e(\max_k t_{e,k}-1)\big].
\]
Write $\Phi_t$ for the potential before the decision in slot $t$, so that $\Delta\Phi=\Phi_{t+1}-\Phi_t$ in~\eqref{eq:gmsdrift3}. Put $I_t=\mathbf1\{S_0<t\}$. The event $\{S_0<t\}$ is known when we choose the assignment in slot $t$. Thus $I_t$ is $\mathcal F_t$-measurable. Taking $\widetilde Y_t=0$ during clearing, we obtain
\begin{align*}
 &\E[I_t(\widetilde Y_t+\Phi_{t+1}-\Phi_t)]\\
 &=\E[I_t\,\E[\widetilde Y_t+\Phi_{t+1}-\Phi_t\mid\mathcal F_t]]\\
 &\ge(B-\xi)\Pr(S_0<t).
\end{align*}
For every realization with $S_0<L$,
\[
 \sum_{t=1}^L I_t(\Phi_{t+1}-\Phi_t)=\Phi_{L+1}-\Phi_{S_0+1}\le D_\Phi .
\]
If $S_0\ge L$, the sum is zero. Also $\sum_{t=1}^L I_t=(L-S_0)_+$. Summing the preceding expectation inequality therefore gives
\[
 \E\sum_{t=1}^L I_t\widetilde Y_t
 \ge (B-\xi)\E[(L-S_0)_+]-D_\Phi .
\]

To compare this sum with the actual reward, fix an edge $e$. Let $J_0$ be its last designated observation at the end of clearing and $J_1,\ldots,J_b$ its subsequent designated observations through slot $L$. The charge on the first of these $b$ plays is $r_{e,J_0}$, whereas its actual reward is $r_{e,J_1}$. On the second play we charge $r_{e,J_1}$, and so on. Thus for $b\ge1$,
\[
 \sum_{i=1}^b r_{e,J_i}-\sum_{i=1}^b r_{e,J_{i-1}}
 =r_{e,J_b}-r_{e,J_0}\ge-1 .
\]
If there is no such play, both sums are zero. Summing over the edges and using nonnegativity of the clearing and filler rewards gives
\[
 \E\sum_{t=1}^L Y_t\ge(B-\xi)\E[(L-S_0)_+]-D_\Phi-E .
\]
Since $0\le L-\E[(L-S_0)_+]=\E[\min(L,S_0)]\le\E S_0<\infty$, we have $\E[(L-S_0)_+]/L\to1$. The constants $D_\Phi$ and $E$ do not depend on $L$. Dividing by $L$ and taking the limit inferior proves
\begin{equation}
 \liminf_{L\to\infty}\frac1L\E\sum_{t=1}^L Y_t\ge B-\xi .\label{eq:bpmlower}
\end{equation}

Combining~\eqref{eq:bpmupper} and~\eqref{eq:bpmlower} proves~\eqref{eq:twosides}. In particular
\[
 g_Q/3-\underline g_{\rm BPM}\le \xi/3+\xi=4\xi/3 .
\]
The first term pays for the oracle upper bound and the second for the scheduling lower bound. The same arithmetic will apply to a single conditional step before telescoping.
If the prices balance exactly, then $\xi=0$. Equations~\eqref{eq:bpmupper} and~\eqref{eq:bpmlower} give $g_Q\le3B$ and expected average reward at least $B$, respectively. This proves the factor three.

Now suppose $\xi\le\eta B$ with $0\le\eta\le\epsilon/(4+\epsilon)$. If $B=0$ then $\xi=0$ and~\eqref{eq:bpmupper} implies $g_Q=0$. Otherwise $\eta<1$ and
\[
 g_Q\le(3+\eta)B,\qquad B-\xi\ge(1-\eta)B>0 .
\]
Since $(4+\epsilon)\eta\le\epsilon$, we have $4\eta\le\epsilon(1-\eta)$. Hence
\[
 \frac{g_Q}{B-\xi}\le\frac{3+\eta}{1-\eta}
 =3+\frac{4\eta}{1-\eta}\le3+\epsilon .
\]
Together with~\eqref{eq:bpmlower} this proves the claimed approximation for inexact prices.

For any maximizing occupation vertex in~\eqref{eq:localdual}, $w_e=a_e-b_e c_e$ with $b_e\in[0,1]$. Substituting into balance gives a positive definite linear system for the prices. Its unknown active vertices are used only to bound denominators. Appendix~\ref{app:pricebits} proves that a rounded contraction iteration followed by rational recovery finds the exact solution in polynomial bit cost without enumerating the vertices. The same appendix shows how to extract tight ages and scan the eligible edges. A full assignment additionally pays for the stipulated completion procedure.
\end{proof}
\else
\begin{proof}
Summing~\eqref{eq:vectorbalance} over vertices gives
$\sum_v\lambda_v=2B$; dual feasibility therefore gives $g_Q\le3B$.
For a selected good edge, $t_{e,k}=1$; for a selected ready bad edge,
$y\ge t_{e,k}$ and $\Delta v_{e,k}\ge0$. After clearing, a good edge is played at age one. A ready bad edge earns at least its threshold credit because $f_{e,k}$ is nondecreasing. In both cases the tight dual constraint gives
\begin{equation}
r_{e,k}+\E[\Delta\Phi_e\mid\mathcal F_t,e\text{ designated}]\ge c_e+w_e. \label{eq:gmsplaycredit}
\end{equation}
Each nonready bad edge gains $w_e$ potential. Every good edge is designated, and an undesignated ready edge has zero drift. If $M$ is the designated matching,
$V(M)$ its covered vertices, $\mathcal G$ the good-or-ready edges, and $N$ the nonready bad retained edges,
write $\widetilde Y_t$ for the sum of previously observed rewards on $M$. Then
\begin{align}
\E[\widetilde Y_t+\Delta\Phi\mid\mathcal F_t]
&\ge\sum_{v\in V(M)}\lambda_v+\sum_{e\in M}w_e+\sum_{e\in N}w_e\nonumber\\
&\ge\sum_{e\in\mathcal G}w_e+\sum_{e\in N}w_e=B.                    \label{eq:gmsdrift3}
\end{align}
The last inequality follows because maximality gives each $e\in\mathcal G$ a covered
endpoint and~\eqref{eq:vectorbalance} expands the covered price as
$\sum_ew_e|e\cap V(M)|$. Telescoping and finite mean clearing time give average reward at least $B$. At inexact prices, any vertex subset has total residual of magnitude at most $\xi$. The oracle upper bound becomes $3B+\xi$ and the per-slot credit is at least $B-\xi$, giving $(3+\eta)/(1-\eta)\le3+\epsilon$ (zero upper bound if $B=0$ and $\xi\le\eta B$). Completion adds nonnegative reward. The relaxation bounds even a full-assignment oracle using all its observations.

\emph{Exact prices.} Each $F_e$ has an active affine piece $a_e-b_ec$ at balance from a local occupation vertex. For incidence matrix $M_G$, the prices solve $(I+M_G\operatorname{diag}(b)M_G^\top)\lambda=M_Ga$, with $0\le b_e\le1$. This nonsingular system and the local bases give a computable denominator bound $J$ of polynomial bit length by Cramer's rule. Rounded gradient steps with exact rational edge LPs reach accuracy $1/(4J^2)$ in polynomial time. Continued fractions recover the exact prices~\cite{schrijver1986}. A final edge LP and tightness tests give each threshold.
\end{proof}
\fi

\ifdefined\fullpaper
\paragraph{When a real filler changes the next observation}
The completion hypothesis protects the next designated observation. We test it by holding the designated rule fixed and changing only the edge used to fill idle slots. To disprove a factor of three it suffices to find one feasible comparison policy earning more than three times the completed policy's reward.
Consider $K_{1,2}$ with a rewarding edge paying one in state $g$ and zero in state $b$, and a second edge with independent fair states and zero reward~\cite{paddingatlas}. The rewarding edge has switching probabilities
\[
 K(t)_{bg}=\begin{cases}1/16&t=1,\\3/4&t\ge2,\end{cases}
 \qquad K(t)_{gb}=3/4\quad(t\ge1).
\]
Linear interpolation between ages one and two gives a monotone representation. Here $K(2)_{bg}=3/4$ whereas $K(1)^2_{bg}=(15/16)(1/16)+(1/16)(1/4)=19/256$. A physical observation inserted in a two-slot gap therefore changes the prediction even if its outcome is discarded.

The zero-reward edge has local value zero by taking $v=0,h=0$. Let the rewarding edge have $w=1/7$. Balance gives each of its endpoints price $1/7$, hence $c=2/7$. Normalize $v_b=0$ and write $s=v_g$. The good age-one and bad age-two constraints are
\[
 c+w\ge1-3s/4,\qquad c+2w\ge3s/4.
\]
Adding yields $2c+3w\ge1$. At this $c$ no smaller $w$ is possible. Taking $s=16/21$ makes both tight. The bad age-one right side is $s/16=1/21<3/7$. Later bad ages have the same right side as age two, and later good ages have the same right side as age one. The increasing left sides verify the remaining constraints. Thus the proposed prices balance and the first tight bad age is two.

If the controller fills every otherwise empty slot with the rewarding edge, it physically plays that edge every slot. Its stationary good probability satisfies
\[
 x=(1-x)/16+x/4,\qquad 13x=1.
\]
Its limiting reward per slot is $1/13$. A policy alternating the two edges reaches the rewarding edge at age two. The stationary good probability at those plays satisfies
$x=3(1-x)/4+x/4$, hence $x=1/2$. The rewarding plays occur half the time, for a rate of $1/4$. Both embedded chains are positive, so convergence follows by contraction independently of the initial state. Since $3/13<1/4$, the first completion loses even the factor-three guarantee. Using the zero-reward edge as filler leaves the designated gaps intact and avoids this problem.
\fi

For $\alpha\ge1$, define approximation-regret by
\begin{equation}
\Reg_T^{(\alpha)}(P)=\frac1\alpha V_{P,T}^*(z_1)-
\E_P^\pi\!\left[\sum_{t=1}^T Y_t\right].                      \label{eq:alpharegret}
\end{equation}

For transfer to a physical channel, use the same designated history in both models. Only designated edges have random next potentials; all other retained edges age deterministically.

\begin{lemma}[Transfer of a planning certificate]\label{lem:certificate}
Fix $\alpha\ge1$, $u,\kappa\ge0$ and known last observations and ages. Use identical rewards and a completion preserving the designated law when needed. Let a monotone finite-breakpoint planner have age-one entries at least $p_0$ and predictive TV error at most $u$ per edge at every label relative to regular $P$. Let $g_{\rm plan}$ be the supremum over partial-matching policies using their own histories of the limit inferior of expected reward per slot in this planner. At every initialized designated history, suppose BPM's conditional previous-state charge plus expected potential drift is at least $g_{\rm plan}/\alpha-\kappa$ under the planner. Then the same conditional quantity under $P$ is at least
\[
g_P/\alpha-Hu\big((1+\Lambda)/\alpha+1/p_0\big)-\kappa .
\]
\end{lemma}
\ifdefined\fullpaper
\begin{proof}
The hypothesis is pointwise. Even at a history of zero probability under the planner, evaluate its one-step expression by applying the planner kernel to the specified label and action. This avoids conditioning a planner trajectory on a null event. Write $R$ for the observation model used by the planner. For an edge $e$ and label $z$, let $p_e$ and $q_e$ be the distributions of its next observation under $P$ and $R$, respectively, if it is selected at $z$. By assumption,
\[
 \TV(p_e,q_e)\le u
\]
for every $e$ and $z$. We will use this inequality twice. First we compare the expected reward of the same policy under $P$ and $R$. Then, for a given decision of BPM, we compare the expected changes in its potential under the two models.

\medskip\noindent\emph{Comparison of the two gains.}
Let $\pi_P$ be a maximizing selector for $(g_P,h_P)$ in~\eqref{eq:spanacoe}, with $Q=P$. Consider the following policy in the planner model. Starting at the given label $z$, it chooses $\pi_P(z)$, observes the states on the chosen edges under $R$, and updates its label using these observations. At each subsequent slot it again applies $\pi_P$ to its own current label. The policy can keep the actual ages by remembering the slots in which it selected each edge. Also every full assignment is an allowable partial matching. Thus this is one of the policies over which the supremum defining $g_{\rm plan}$ is taken.

For any label $z'$ and action $A$, the calculation in~\eqref{eq:rewardone} gives
\[
 |\bar r_P(z',A)-\bar r_R(z',A)|
 \le\sum_{e\in A}\TV(p_e,q_e)\le Hu,
\]
where $p_e,q_e$ are now evaluated at $z'$. To compare the expected next values of $h_P$, fix all but one of the observations as in~\eqref{eq:hybrid}. Lemma~\ref{lem:span} bounds the resulting range of $h_P$ by $\Lambda$. Applying~\eqref{eq:tvtest} to each selected edge gives
\[
 |(K_P^A-K_R^A)h_P(z')|\le\sum_{e\in A}\Lambda\TV(p_e,q_e)
 \le H\Lambda u.
\]
Consequently, for $A=\pi_P(z')$,
\begin{align*}
 &\bar r_R(z',A)+K_R^A h_P(z')\\
 &\ge\bar r_P(z',A)+K_P^A h_P(z')-Hu-H\Lambda u\\
 &=g_P+h_P(z')-H(1+\Lambda)u .
\end{align*}
In the last equality we used the optimality of $A$ under $P$. No optimality under $R$ is needed.

At the planner's label $Z_t$ the left-hand side is the conditional expectation of $Y_t+h_P(Z_{t+1})$ given $H_t,A_t$ under $R$. Taking expectations and summing over $t=1,\ldots,n$, we obtain
\begin{align*}
 \E_z^{\pi_P,R}\sum_{t=1}^n Y_t
 &\ge n(g_P-H(1+\Lambda)u)\\
 &\quad+h_P(z)-\E_z^{\pi_P,R}h_P(Z_{n+1})\\
 &\ge n(g_P-H(1+\Lambda)u)-B_0 .
\end{align*}
Divide by $n$ and take the limit inferior. Since the policy just constructed is feasible in the planner model,
\begin{align}
 g_{\rm plan}
 &\ge\liminf_{n\to\infty}\frac1n\E_z^{\pi_P,R}\sum_{t=1}^n Y_t\nonumber\\
 &\ge g_P-H(1+\Lambda)u .\label{eq:gainplan}
\end{align}
Here we used a single policy for every $n$. In particular, the proof does not interchange the supremum over policies with a limit over horizons.

\medskip\noindent\emph{Range of a local potential.}
Fix a retained edge and omit its index. Normalize $v$ so that $\min_j v_j=0$. We first show that $c+w\le1$. Indeed, setting all the state potentials equal to zero and taking $h=(1-c)_+$ in~\eqref{eq:singleH} gives, for every $k,t$,
\[
 c+th\ge c+(1-c)_+\ge1\ge r_k .
\]
Thus $w=F_e(c)\le(1-c)_+$. Since $w>0$, we must have $c<1$, and hence $c+w\le1$.

Choose $k_0,j_*$ such that $v_{k_0}=0$ and $v_{j_*}=\max_j v_j$. At state $k_0$ and age one the dual inequality gives
\begin{align*}
 1&\ge c+w\\
 &\ge r_{k_0}+\sum_j K(1)_{k_0j}v_j-v_{k_0}\\
 &\ge K(1)_{k_0j_*}v_{j_*}\ge p_0 v_{j_*}.
\end{align*}
The third inequality uses $r_{k_0}\ge0$ and $v_j\ge0$ for every $j$. Thus $\spn(v)=v_{j_*}\le1/p_0$. At the tight age $t_k$ of any state $k$ we also have
\[
 c+t_k w=r_k+\sum_j K(t_k)_{kj}v_j-v_k\le1+1/p_0 .
\]
It follows that for every age $y$,
\begin{align}
 0\le\Phi_e(k,y)&=v_k+w(\min\{y,t_k\}-1)\nonumber\\
 &\le v_k+t_kw\le1+2/p_0.\label{eq:phirange}
\end{align}

\medskip\noindent\emph{Comparison at a given history.}
Fix the designated history after initialization and the matching $M$ chosen at the current decision. In comparing the two models we keep this history and this matching fixed. Thus $\widetilde Y_t$ and the current potential $\Phi_t$ have the same values in both calculations. An edge outside $M$ has the same next designated label under both laws. If $e\in M$ and the observation is $j$, the next potential of $e$ is
\[
 \Phi_e(j,1)=v_{e,j}+w_e(\min\{1,t_{e,j}\}-1)=v_{e,j}.
\]
In particular, only the range of $v_e$ enters the comparison on this edge.

Write $C_P$ and $C_R$ for the two conditional expectations of $\widetilde Y_t+\Phi_{t+1}-\Phi_t$. Subtracting the common terms gives
\begin{align*}
 |C_P-C_R|
 &=\left|\sum_{e\in M}\sum_j(p_e(j)-q_e(j))v_{e,j}\right|\\
 &\le\sum_{e\in M}\spn(v_e)\TV(p_e,q_e)\\
 &\le |M|u/p_0\le Hu/p_0 .
\end{align*}
Here the first inequality is~\eqref{eq:tvtest}. By the assumed certificate and~\eqref{eq:gainplan},
\begin{align*}
 C_P&\ge C_R-Hu/p_0\\
 &\ge g_{\rm plan}/\alpha-\kappa-Hu/p_0\\
 &\ge (g_P-H(1+\Lambda)u)/\alpha-\kappa-Hu/p_0\\
 &=g_P/\alpha-Hu\big((1+\Lambda)/\alpha+1/p_0\big)-\kappa .
\end{align*}
This proves the stated inequality. The probabilities of reaching the given history under $P$ and $R$ need not be equal.
\end{proof}

\paragraph{Reading the two error terms}
With $u=0$, the only slack is the planner's $\kappa$. With $\kappa=0$, dividing the benchmark by $\alpha$ scales the comparison of the two gains by $1/\alpha$. The reset error $Hu/p_0$ is incurred by the deployed decision itself. It is paid even when the benchmark has already been divided. This distinction determines the coefficient of $u$ in Theorem~\ref{thm:redraw}.
We record two consequences for a finite block of slots. For a true transition matrix with entries at least $p_0$ and any $y\ge1$,
\[
 P^y(i,j)=\sum_kP^{y-1}(i,k)P(k,j)
 \ge p_0\sum_k P^{y-1}(i,k)=p_0 .
\]
Thus, even on the first clearing play of an edge, the probability of observing a specified minimum-potential state is at least $p_0$. On every subsequent attempt the same bound holds conditionally on the preceding failures. If $N$ is the number of plays needed to observe a bad state on this edge, then $\Pr(N>n)\le(1-p_0)^n$. Therefore
\[
 \E N=\sum_{n\ge0}\Pr(N>n)\le\sum_{n\ge0}(1-p_0)^n=1/p_0 .
\]
Summing over retained edges gives expected clearing time at most $E/p_0$, also when clearing is stopped at the end of the horizon.

Finally, by~\eqref{eq:phirange}, $0\le\Phi_t\le E(1+2/p_0)$. When summing the conditional inequalities after clearing, the difference of the two endpoint potentials therefore costs at most $E(1+2/p_0)$. Converting the previous-state charges to actual rewards costs at most another $E$, as in the proof of Theorem~\ref{thm:gmsmatching}. Together these terms are at most $E(2+2/p_0)$, independently of the block length.
\else
\noindent\emph{Argument.} The true optimal selector can designate its entire matching in the planner model. Its true bias bounds the loss there by $H(1+\Lambda)u$ per slot. For a retained edge, $0<w\le(1-c)_+$ by taking $v=0$ in~\eqref{eq:singleH}. At a minimum-potential state the age-one inequality yields $p_0\spn(v)\le c+w\le1$. Only designated edges have random next potentials, each resetting to $v_j$ at age one. Thus transferring drift costs at most $Hu/p_0$.
\fi

\subsection{Persistent-redraw channels}
\ifdefined\fullpaper
An edge retains its state with probability $\theta_e$ and otherwise redraws it from a fixed distribution $\pi_e$. Its matrix is $P_e=\theta_e I+\mathbf 1 \omega_e^\top$, where $\omega_e=(1-\theta_e)\pi_e$. The redraw can return the previous state. In particular, for binary transition probabilities $a=P(1\mid0)$ and $b=P(1\mid1)$ with $b\ge a$, take $\theta=b-a$ and $\omega=(1-b,a)$. For a multirate link, consider a quantized signal-to-noise ratio held through a geometrically distributed coherence interval. At a refresh the link draws a new level independently from $\pi_e$. Persistent redraw represents this model exactly. With three or more levels, an origin-dependent choice of the next level, such as transitions restricted to neighboring levels, generally requires a different model.
\else
With probability $\theta_e$ an edge keeps its state. Otherwise it redraws from $\pi_e$, possibly returning to the same state. Thus $P_e=\theta_e I+\mathbf1\omega_e^\top$, where $\omega_e=(1-\theta_e)\pi_e$. For binary edges with $a=P(1\mid0)\le b=P(1\mid1)$, take $\theta=b-a$ and $\omega=(1-b,a)$.
\fi
\begin{proposition}[Characterization]\label{prop:character}
For any strictly positive finite-state Markov matrix, monotone separability~\eqref{eq:monosep} at every integer age (without the breakpoint condition) is equivalent to persistent redraw with $0\le\theta<1$.
\end{proposition}
\ifdefined\fullpaper
\begin{proof}
For a single state the only matrix is $[1]$, which has a redraw representation with $\theta=0$. The off-diagonal requirements are vacuous. For larger state spaces we first identify the limiting row, then recover a row-specific multiplier, and finally show that stationarity makes all multipliers equal.
Let $P$ be a strictly positive transition matrix on a finite state space $\cS$ with $s=|\cS|\ge2$. We first show that the rows of $P^t$ converge to a common probability distribution as $t$ tends to infinity.

For any probability distribution $\mu$ on $\cS$ and any integer $n\ge1$, put
\[
 \mu_n=\frac1n\sum_{t=0}^{n-1}\mu P^t .
\]
Each $\mu_n$ is a probability distribution. Since $\cS$ is finite, there is a subsequence along which every coordinate of $\mu_n$ converges. Denote the limiting distribution by $\pi$. Now
\begin{align*}
 \mu_n P-\mu_n
 &=\frac1n\left(\sum_{t=1}^n\mu P^t-\sum_{t=0}^{n-1}\mu P^t\right)\\
 &=\frac1n(\mu P^n-\mu).
\end{align*}
Each coordinate of the last expression is at most $1/n$ in absolute value. Taking limits along the chosen subsequence therefore gives $\pi P=\pi$.

Put $p_*=\min_{i,j}P(i,j)$. By strict positivity and finiteness $p_*>0$. For any $j$, stationarity gives
\[
 \pi_j=\sum_i\pi_i P(i,j)\ge p_*\sum_i\pi_i=p_*.
\]
Also, for any $i,i'$,
\begin{align*}
 \TV(P(i,\cdot),P(i',\cdot))
 &=1-\sum_j\min\{P(i,j),P(i',j)\}\\
 &\le1-sp_*<1 .
\end{align*}
Since $\pi P^t=\pi$, Preliminary Lemma~\ref{pre:dob} gives
\begin{align*}
 |P^t(i,j)-\pi_j|&\le\TV(\delta_iP^t,\pi P^t)\\
 &\le(1-sp_*)^t\TV(\delta_i,\pi)\longrightarrow0 .
\end{align*}
The first inequality follows by taking the singleton set $\{j\}$ in the definition of total variation. In particular, the limit $\pi_j$ is the same for every starting state $i$.

\emph{Recover the off-diagonal ratios.} Suppose that~\eqref{eq:monosep} holds at every positive integer age. Fix a state $i$. For any $j\ne i$ we have
\[
 P^t(i,j)=f_i(t)\nu(i,j),\qquad t\ge1 .
\] Since $P(i,j)>0$ and $f_i(1)>0$, the weight $\nu(i,j)$ is positive. Dividing by it gives
\[
 f_i(t)=\frac{P^t(i,j)}{\nu(i,j)}
 \longrightarrow \ell_i=\frac{\pi_j}{\nu(i,j)}>0 .
\]
The left side is the same sequence whichever off-diagonal destination is used, so the limit is common to the row. In particular $\nu(i,j)=\pi_j/\ell_i$ for each $j\ne i$. Since $f_i$ is nondecreasing and $f_i(1)>0$, we have $0<f_i(1)\le\ell_i$. Set $c_i=f_i(1)/\ell_i$, so $0<c_i\le1$. For $j\ne i$,
\[
 P(i,j)=f_i(1)\nu(i,j)=c_i\pi_j .
\]
The diagonal entry is determined by the row sum:
\[
 P(i,i)=1-\sum_{j\ne i}P(i,j)
 =1-c_i\sum_{j\ne i}\pi_j=1-c_i+c_i\pi_i .
\] Thus the entire row is $(1-c_i)\delta_i+c_i\pi$.

In column $j$ stationarity now reads
\begin{align*}
 \pi_j&=\sum_i\pi_i[(1-c_i)\mathbf1_{\{i=j\}}+c_i\pi_j]\\
 &=\pi_j(1-c_j)+\pi_j\sum_i\pi_i c_i .
\end{align*}
Since $\pi_j>0$, dividing by $\pi_j$ gives
\[
 1=1-c_j+\sum_i\pi_i c_i,\qquad
 c_j=\sum_i\pi_i c_i .
\]
The expression on the right does not depend on $j$. Thus all the $c_j$ have the same value, say $c$. Putting $\theta=1-c$, we have $0\le\theta<1$ and
\[
 P(i,j)=\theta\mathbf1\{i=j\}+(1-\theta)\pi_j
\]
for all $i,j$. This proves one direction.

\emph{Verify every age.} Conversely, suppose $P$ has this form. Let $R(i,j)=\pi_j$ for all $i,j$. Then $(R^2)(i,j)=\sum_k\pi_k\pi_j=\pi_j$, so $R^2=R$. We claim that $P^t=\theta^t I+(1-\theta^t)R$ for all $t\ge1$. The assertion holds at $t=1$. If it holds at age $t$, then
\begin{align*}
 P^{t+1}
 &=(\theta^t I+(1-\theta^t)R)(\theta I+(1-\theta)R)\\
 &=\theta^{t+1}I+\theta^t(1-\theta)R+(1-\theta^t)R\\
 &=\theta^{t+1}I+(1-\theta^{t+1})R .
\end{align*}
Here the second equality uses $RP=\theta R+(1-\theta)R^2=R$. This proves the claim by induction. Off the diagonal this is $(1-\theta^t)\pi_j$. Take $f_i(t)=1-\theta^t$ and $\nu(i,j)=\pi_j$. The factor is positive at one and has increment $(1-\theta)\theta^t\ge0$. At $\theta=0$ every positive age already has law $\pi$. For $0<\theta<1$ the factor approaches one without becoming constant, explaining the need for truncation in the finite planner.

In a binary chain the two probabilities of reaching state one differ by $b-a=\theta$. For $b\ge a$ the choice $\omega=(1-b,a)$ has sum $1-\theta$ and reproduces both rows. If $b<a$, no nonnegative persistence gives these rows. The general learning guarantee still applies under its regularity assumptions.
\end{proof}
\else
\begin{proof}
Let $\pi$ be stationary. Since $P^t(i,j)\to\pi_j>0$, separability forces the age-one off-diagonal entries in row $i$ to have the form $P(i,j)=c_i\pi_j$: divide their age-one factor by its positive limit. Monotonicity gives $0<c_i\le1$. Row sums give $P(i,\cdot)=(1-c_i)\delta_i+c_i\pi$. Stationarity in column $j$ now reads $\pi_j=\pi_j(1-c_j)+\pi_j\sum_i\pi_i c_i$. Hence all $c_j$ are equal. Conversely, powers of a redraw matrix have off-diagonal entries $(1-\theta^t)\pi_j$, as required. The characterization covers every positive binary chain with $b\ge a$. For $b<a$ the efficient theorem does not apply; Theorem~\ref{thm:main} still applies under regularity.
\end{proof}
\fi

\begin{theorem}[Efficient learning for persistent redraw]\label{thm:redraw}
\ifdefined\fullpaper
Let $1\le m\le n$, $T\ge1$, $C=n$ and $b_T=\lceil\log_2(2T)\rceil$. Use the supplied rational bounds, or the conservative dyadic bounds specified in the proof for real inputs. With these effective bounds, choose the least positive integers $q,D$ satisfying
\[
 C^2q^3\ge T^2 b_T,\qquad T\rho^D\le1.
\]
Use residual tolerance $\xi_0=1/T$. Stop at $T$ even if the cover or initialization is unfinished. The fit and scheduling rule are specified below.
\fi
On $K_{m,n}$ let independent autonomous redraw channels have entries at least $p_0$ and $0\le\theta_e\le\rho<1$. One CCM--BPM learner, given these bounds, satisfies
\[
 \Reg_T^{(3)}(P)\le C_0 T^{2/3}(\log(2T))^{1/3}
\]
with $C_0$ depending only on the graph, state-size and regularity bounds, against the original finite-horizon full-assignment optimum. With rational supplied inputs, fitting from counts, preprocessing the planner and each scheduling decision have bit cost polynomial in graph and state sizes, input bit length, numerical $\Lambda$, and $\log(2T)$.
\end{theorem}
\ifdefined\fullpaper
\begin{proof}
Fix $T\ge1$. We describe the learner and bound its expected reward on the true channels. We will use $P$ for the true transition matrices and $Q$ for the fitted transition matrices. The finite tables constructed from $Q$ will be denoted by $K_e(y)$. In particular $K_e(y)$ describes a prediction made by the learner when the last designated observation of $e$ was $y$ slots ago.

When $p_0$ and $\rho$ are rational, we use them as supplied. For the statistical assertion with real bounds, choose positive dyadic numbers $p'_0$ and $a$ such that
\[
 p_0/2<p'_0\le p_0,\qquad (1-\rho)/2<a\le1-\rho .
\]
Then $\rho'=1-a$ satisfies $\rho\le\rho'<1$. The true entries are at least $p'_0$ and the true persistence parameters are at most $\rho'$. Thus we may use $p'_0,\rho'$ in the construction. To simplify notation we continue to write $p_0,\rho$ for the bounds used by the learner.

Let $b_T=\lceil\log_2(2T)\rceil$. Choose the least positive integers $q,D$ satisfying
\begin{equation}
 C^2q^3\ge T^2 b_T,\qquad T\rho^D\le1 .
 \label{eq:learnbudget}
\end{equation}
Set $\tau=C(q+1)$ and choose price tolerance $\xi_0=1/T$. If the horizon ends during the cover, stop there. Otherwise every edge has been observed. Use fixed tie rules for all choices below. This specifies the same algorithm for small and large horizons. The concentration threshold is used only to analyze it.

\medskip\noindent\emph{Estimation of the redraw model.}
Fix an edge $e$ and omit its index. For each origin $i$ let $N(i)$ and $C(i,j)$ be the counts in~\eqref{eq:counts}. If $N(i)>0$, put $\widetilde p_{ij}=C(i,j)/N(i)$. Otherwise put $\widetilde p_{ij}=1/|\cS_e|$. For this learner we use the uniform distribution in the second line of~\eqref{eq:empirical}. The proof of Lemma~\ref{lem:estimate} still applies, since the calculation of the row error there uses the empirical row only on $\{N(i)\ge k\}$, where $k>0$.

For any candidate $\theta,\omega$ put $Q_{ij}=\theta\mathbf1\{i=j\}+\omega_j$. We minimize $s$ subject to
\begin{align*}
 0\le\theta&\le\rho,\qquad \omega_j\ge0,\qquad
 \sum_j\omega_j=1-\theta,\\
 Q_{ij}&\ge p_0\quad\text{for every }i,j,\\
 \tfrac12\sum_j|\widetilde p_{ij}-Q_{ij}|&\le s\quad\text{for every }i .
\end{align*}
For a fixed candidate the least such $s$ is exactly the largest row TV error on this edge. The feasible set of $(\theta,\omega)$ is closed and bounded and contains the true parameters. The maximum of finitely many continuous row errors is continuous, so the minimum is attained.

Let $s_e^*$ be this minimum on edge $e$. For any admissible collection $Q'$ of redraw matrices,
\[
 \Delta(\widetilde P,Q')\ge
 \max_{i}\TV(\widetilde P_e(i,\cdot),Q'_e(i,\cdot))\ge s_e^*
\]
for every $e$. In particular, $\Delta(\widetilde P,Q')\ge\max_e s_e^*$. Choosing one minimizing matrix on each edge gives a feasible collection $Q$ with $\Delta(\widetilde P,Q)=\max_e s_e^*$. Thus the separate fits give exactly a minimizer in~\eqref{eq:project} for this class.

For two distinct origins the fitted row difference is $\theta(\delta_i-\delta_j)$, so its TV is $\theta\le\rho$. Thus both true and fitted models satisfy the regularity used in Lemmas~\ref{lem:estimate} and~\ref{lem:tensor}. For $T\ge2$ take $\delta=1/T$. When $q$ meets the threshold, the event $\mathcal B=\{\Delta(P,Q)\le\beta(q,\delta)\}$ has probability at least $1-\delta$.

\medskip\noindent\emph{Prediction at the designated ages.}
On each fitted edge set $\pi_j=\omega_j/(1-\theta)$. Since $\theta\le\rho<1$, this is well defined. Also $\pi_j\ge0$ and $\sum_j\pi_j=1$. At designated age $y$ the planner uses
\[
 K_e(y)_{ij}=\theta^{d}\mathbf1_{\{i=j\}}+(1-\theta^d)\pi_j,
 \qquad d=\min(y,D).
\]
By Proposition~\ref{prop:character} this is the fitted power $Q_e^d$. Use the integer knots $1,\ldots,D$, interpolate linearly between knots and hold the final value constant. The resulting switching factors are positive at age one and nondecreasing. Positivity of the fitted entries gives a complete switching graph. The planner satisfies Assumption~\ref{ass:gmsclass} and its age-one entries are at least $p_0$.

For $y>D$ we have
\begin{align*}
 \TV(\delta_i Q_e^y,\delta_i Q_e^D)
 &=\tfrac12\sum_j|(\theta^y-\theta^D)(\mathbf1\{i=j\}-\pi_j)|\\
 &=(\theta^D-\theta^y)\TV(\delta_i,\pi)\\
 &\le\theta^D\le\rho^D .
\end{align*}
For $y\le D$ the planner uses the fitted row itself. Consequently, for every $e,i,y$, on $\mathcal B$,
\begin{align*}
 &\TV(\delta_i P_e^y,K_e(y)_{i,\cdot})\\
 &\le\TV(\delta_i P_e^y,\delta_i Q_e^y)+\TV(\delta_i Q_e^y,K_e(y)_{i,\cdot})\\
 &\le\Lambda\Delta(P,Q)+\rho^D\le\Lambda\beta(q,\delta)+\rho^D .
\end{align*}
The first term in the last line follows from~\eqref{eq:power}. Thus the hypothesis of Lemma~\ref{lem:certificate} holds with
\begin{equation}
 u=\Lambda\beta(q,\delta)+\rho^D .\label{eq:learnererror}
\end{equation}
This bound is simultaneous over all ages. In particular it applies when the next age at which an edge is selected depends on the observations of other edges.

\medskip\noindent\emph{Choice of prices and assignments.}
Find nonnegative prices with actual residual $\xi\le\xi_0$ by Appendix~\ref{app:pricebits}. At these prices solve the local problems exactly. The planner is evaluated on partial matchings. Equation~\eqref{eq:bpmupper} in Theorem~\ref{thm:gmsmatching} upper-bounds every such policy's gain by $3B+\xi$, so $g_{\rm plan}\le3B+\xi$. Equation~\eqref{eq:gmsdrift3} gives a conditional credit at least $B-\xi$ on every initialized scheduling slot. Subtracting these bounds gives
\[
 \frac{g_{\rm plan}}3-(B-\xi)
 \le\frac{3B+\xi}{3}-B+\xi=\frac{4\xi}{3}.
\]
Thus the certificate uses $\alpha=3$ and $\kappa=4\xi_0/3$. This deduction does not divide by $B$.

On $K_{m,n}$ a partial matching of size $a$ leaves $m-a$ users and $n-a\ge m-a$ channels. Pair the free users with distinct free channels and discard the extra observations, including during clearing. These are plays on the physical paths. Integrating them out uses $P_e^sP_e^t=P_e^{s+t}$ in the true model. The truncated tables need not satisfy this identity because they are queried only at designated ages.

\medskip\noindent\emph{Expected reward on the true channels.}
As in the proof of Theorem~\ref{thm:main}, write $\mathcal D$ for the sigma algebra of the cover history and condition on a realization in $\mathcal B$. Write $\E_c$ for expectation given this history, and put $L=T-\tau$. Index the remaining slots by $s=1,\ldots,L$. Let $S_0$ be the number of these slots spent clearing. In particular, if clearing has not ended by slot $T$, we have $S_0=L$. Put
\[
 A_0=\frac{1+\Lambda}{3}+\frac1{p_0},\qquad
 d=HA_0u+\frac{4\xi_0}{3}.
\]
For $s>S_0$, Lemma~\ref{lem:certificate} and the preceding choice of $\alpha,\kappa$ give
\[
 \E_c[\widetilde Y_{\tau+s}+\Phi_{\tau+s+1}-\Phi_{\tau+s}\mid
     \mathcal F_{\tau+s}]\ge g_P/3-d .
\]
The event $\{S_0<s\}$ is determined before observing the outcomes in slot $\tau+s$. Multiplying by its indicator, taking expectations and summing over $s$, as in the proof of~\eqref{eq:bpmlower}, gives
\begin{align*}
 &\E_c\sum_{s=1}^L\mathbf1\{S_0<s\}
 (\widetilde Y_{\tau+s}+\Phi_{\tau+s+1}-\Phi_{\tau+s})\\
 &\qquad\ge\sum_{s=1}^L\Pr(S_0<s\mid\mathcal D)(g_P/3-d)\\
 &\qquad=(L-\E_c S_0)(g_P/3-d).
\end{align*}
The last equality follows since exactly $L-S_0$ of the indicators are one.

By~\eqref{eq:phirange}, removing the potential difference costs at most $E(1+2/p_0)$. Replacing the charges by actual designated rewards costs at most another $E$. Write $D_1=E(2+2/p_0)$ for the sum of these two bounds. All other rewards, including the exploration and clearing rewards, are nonnegative. Thus
\begin{align}
 \E_c\sum_{t=1}^T Y_t
 &\ge(L-\E_c S_0)(g_P/3-d)-D_1\nonumber\\
 &=Lg_P/3-(\E_c S_0)g_P/3-(L-\E_c S_0)d-D_1\nonumber\\
 &\ge Lg_P/3-HE/(3p_0)-Td-D_1.\label{eq:redrawreward}
\end{align}
Here we used $\E_c S_0\le E/p_0$, $g_P\le H$ and $0\le L-\E_c S_0\le T$. We bounded the two terms separately since $g_P/3-d$ need not be positive.

Apply~\eqref{eq:bridge} to the original full-assignment oracle starting at $z_1$. By~\eqref{eq:redrawreward},
\begin{align*}
 &\tfrac13 V^*_{P,T}(z_1)-\E_c\sum_{t=1}^T Y_t\\
 &\le (Tg_P+B_0)/3-Lg_P/3+HE/(3p_0)+Td+D_1\\
 &\le(H\tau+B_0+HE/p_0)/3+Td+D_1 .
\end{align*}
The last inequality uses $T-L=\tau$. For histories in $\mathcal B^c$, the same difference is at most $HT$ since $V^*_{P,T}(z_1)\le HT$ and all rewards are nonnegative. Taking expectations over the cover histories and using $\Pr(\mathcal B^c)\le\delta$ therefore gives
\begin{align}
 \Reg_T^{(3)}(P)
 &\le HT A_0(\Lambda\beta(q,\delta)+\rho^D)
       +4T\xi_0/3\nonumber\\
 &\quad+(H\tau+B_0+HE/p_0)/3\nonumber\\
 &\quad+E(2+2/p_0)+\delta HT .\label{eq:redrawtotal}
\end{align}
To see which terms grow, put $\xi_0=\delta=1/T$ and use $T\rho^D\le1$. For a feasible cover meeting the confidence threshold and $T\ge2$, the preceding display implies
\begin{align*}
 \Reg_T^{(3)}(P)&\le HC(q+1)/3+HT A_0\Lambda\beta(q,1/T)+K_0,\\
 K_0&=HA_0+4/3+H+(B_0+HE/p_0)/3\\
 &\quad+E(2+2/p_0).
\end{align*}
Here $HA_0$ covers age truncation, $4/3$ covers pricing and $H$ covers estimation failure. The remaining constants account for the oracle, clearing and the two endpoint corrections.
Only the terms for the oracle and lost benchmark slots are divided by three. Endpoint losses incurred by the learner are paid in full.

\medskip\noindent\emph{Dependence on the horizon.}
Let $x=(T^2 b_T/C^2)^{1/3}$. By~\eqref{eq:learnbudget}, $q$ is the least integer greater than or equal to $x$. Hence
\[
 Cx\le\tau=C(q+1)\le C(x+2)=C^{1/3}T^{2/3}b_T^{1/3}+2C .
\]
For fixed problem parameters, $q/\log(2T)\to\infty$ and $\tau/T\to0$. Thus there is a finite $T_0\ge2$ such that for every $T\ge T_0$ we have both $q\ge(16/p_0)\log(4EST)$ and $\tau\le T$. These are precisely the conditions used to obtain~\eqref{eq:redrawtotal} with $\delta=1/T$.

Since $q\ge x$, the other term that grows with $T$ satisfies
\begin{align*}
 T\beta(q,1/T)
 &=4T\sqrt{\frac{S+\log(2EST)}{p_0 q}}\\
 &\le\frac{4C^{1/3}}{\sqrt{p_0}}T^{2/3}
 \frac{(S+\log(2EST))^{1/2}}{b_T^{1/6}}.
\end{align*}
Now $b_T\ge\log(2T)/\log 2$ and $S+\log(2EST)=S+\log(ES)+\log(2T)$. The fraction on the last line is therefore of order $(\log(2T))^{1/2-1/6}=(\log(2T))^{1/3}$. The terms $T\rho^D,T\xi_0,T\delta$ are bounded by one. Equation~\eqref{eq:redrawtotal} proves the required order for large $T$. For each excluded positive integer horizon, including $T=1$, the ratio $HT/[T^{2/3}(\log(2T))^{1/3}]$ is finite. Increasing $C_0$ to dominate their finite maximum proves the claim for all $T$. Omitting $b_T$ in the block choice, as in the shorter empirical cover, gives the weaker square-root logarithmic factor.

\medskip\noindent\emph{Cost of the construction.}
We can compute $b_T$ from the binary length of $2T-1$ and find $q$ by integer comparisons in~\eqref{eq:learnbudget}. If $\rho=0$ take $D=1$. Otherwise $\log\rho\le-(1-\rho)$ gives $\rho^d\le e^{-d/\Lambda}$, so $D\le1+\Lambda\log T$, also for $T=1$. Exact multiplication of rational powers suffices to test the stopping rule. The fit uses linear inequalities after introducing one absolute-deviation variable per entry. Its rational solution has polynomial bit length. Each table entry uses at most $D$ powers of a fitted parameter. Appendix~\ref{app:pricebits} bounds the remaining price iterations, local solves and scheduling steps, with precision depending on $\log T$. This proves the stated preprocessing and per-decision costs. The time to collect the observations is counted separately in physical slots.
\end{proof}
\else
\begin{proof}
\emph{Fit and truncate.} Use rational inputs directly. For real bounds use conservative rational values $p'_0\in(p_0/2,p_0]$ and $\rho'\in[\rho,(1+\rho)/2)$, dropping primes below. Project each empirical matrix in maximum row TV onto $Q=\theta I+\mathbf1\omega^\top\ge p_0$ entrywise, $0\le\theta\le\rho$, $\omega\ge0$ and $\sum_j\omega_j=1-\theta$. Truth is feasible, so Lemma~\ref{lem:estimate} applies. Take the least $D\ge1$ with $T\rho^D\le1$, so $D\le1+\Lambda\log T$. At designated age $y$ use $Q^{\min(y,D)}$. Because $Q^y(k,\cdot)=\theta^y\delta_k+(1-\theta^y)\pi$, the switching factor is monotone up to $D$ and constant thereafter under this approximation. Capping costs at most $\rho^D$ in TV, giving total error $u=\Lambda\Delta(P,Q)+\rho^D$ by~\eqref{eq:power}.

\emph{Compute and deploy.} Linearizing absolute values gives $O(S^2)$ variables and constraints per edge. Rational LP yields polynomial-length fits~\cite{schrijver1986}. Each coefficient through age $D$ has bit length $O(D)$ times the fit length. Iterate until $\xi\le1/T$. Complete its designated matching on the physical channels and ignore filler feedback. The true powers $P_e^aP_e^b=P_e^{a+b}$ justify completion even though the capped planning kernels need not compose.

\emph{Accumulate regret.} The planner's dual upper bound $3B+\xi$ and drift lower bound $B-\xi$ give $\kappa=4\xi/3$ in Lemma~\ref{lem:certificate}. Set $\delta=1/T$ for $T\ge2$. Clearing costs at most $E/p_0$ slots in expectation because each play reaches a minimum-potential state with probability at least $p_0$. For fixed problem parameters the total shortfall is $O(q+T\sqrt{\log(2T)/q}+T\rho^D+T\xi+1)$ once Lemma~\ref{lem:estimate} applies. Choose the least positive $q$ with $C^2q^3\ge T^2\lceil\log_2(2T)\rceil$. The cover fits for all sufficiently large $T$, and $T\rho^D,T\xi\le1$. Truncating an unfinished cover at $T$ costs at most $HT$, so enlarging $C_0$ covers the finitely many small horizons.
\end{proof}
\fi

\ifdefined\fullpaper\else
\subsection{Allowing planner error}
\begin{proposition}[Approximate planning decomposition]\label{prop:planning}
Suppose a stationary randomized policy for $Q$ has scalar gain at least $g_Q-\varepsilon_{\rm plan}$ and a Poisson bias $u_Q$ of span at most $B_0$. Let $b$ bound the change in $u_Q$ when only one edge label changes. For an exploitation block of length $L$, its expected shortfall from $Lg_P$ under $P$ is at most
\[
 B_0+L\varepsilon_{\rm plan}+LH\Lambda(2+\Lambda+b)\Delta(P,Q),
\]
where $\Delta$ is maximum transition-row total variation. A global span bound allows $b=B_0$. The sharper exact-planner coefficient follows when $b\le\Lambda$.
\end{proposition}
\begin{proof}
Average the one-step reward and transition comparisons over the policy's action distribution at a fixed label. By the argument of Lemma~\ref{lem:biaspert}, the reward error costs at most $H\Lambda\Delta$ and the transition error applied to $u_Q$ costs at most $bH\Lambda\Delta$. Telescoping the policy's Poisson equation costs another $B_0$ in endpoint terms. Finally, Lemma~\ref{lem:transfer} bounds $g_P-g_Q$ by $H\Lambda(1+\Lambda)\Delta$. Adding the planning shortfall per slot gives the claim.
\end{proof}
\fi
\section{Numerical Results}\label{sec:numerical}
\subsection{Value of remembering selected edges}
Consider $K_{2,2}$ with four independent stationary binary edges, unit reward in state one, and symmetric probability $s$ of retaining the current state. Every fixed perfect matching earns one per slot in expectation. Over eight slots, exact dynamic programming gives expected rewards of $8.0000$, $8.7752$, and $9.8081$ at $s=0.5,0.7,0.9$, respectively. The gain over a fixed matching reaches $22.60\%$ at $s=0.9$.
\ifdefined\fullpaper
The experiments distinguish three sources of performance differences. Exact enumeration isolates the value of observations. Repeated trajectories measure the cost of fitting and acting on one specified model. The larger graph uses a computable upper bound because the joint dynamic optimum is unavailable. In particular, a gap to that upper bound includes any looseness of the relaxation.
To compute Table~\ref{tab:pilot} without age truncation, we enumerate both perfect matchings and all four selected-state outcomes at each decision using rational arithmetic. For an unobserved edge with prior good probability $b$, the next belief is $1-s+(2s-1)b$; for an observed edge substitute its observed bit for $b$. A partial matching cannot improve the optimum here because its completion supplies nonnegative reward and optional extra information.
\begin{table}[ht]\centering
\caption{Eight-slot expected successes on $K_{2,2}$. Persistence $s$ varies while all four stationary good probabilities remain $1/2$.}\label{tab:pilot}
\begin{tabular}{rrrr}\toprule
$s$ & Fixed & Dynamic optimum & Gain over fixed\\\midrule
0.50 & 8 & 8.0000 & 0.00\%\\
0.70 & 8 & 8.7752 & 9.69\%\\
0.90 & 8 & 9.8081 & 22.60\%\\\bottomrule
\end{tabular}\end{table}
At $s=0.5$, observing an edge reveals nothing about its next state. As a check, the two-slot optimum in the opening example is $2+(2s-1)/4$ for $s\ge1/2$. The calculation reproduces this identity for every row.

\subsection{Sensitivity to misspecified persistence}
Fix the true persistence at $s=0.9$. For each supplied $\hat s$, optimize the eight-slot policy under $\hat s$, then evaluate its decisions under the true observation probabilities. Both models update beliefs along the same observation branches. Ties favor the diagonal matching.
\begin{table}[ht]\centering
\caption{Sensitivity to the planning model on $K_{2,2}$ with true persistence $0.9$.}\label{tab:mismatch}
\begin{tabular}{rr}\toprule
Assumed persistence & Eight-slot expected successes\\\midrule
0.3 & 6.6200\\
0.5 & 8.0000\\
0.7 & 9.7626\\
0.9 & 9.8081\\\bottomrule
\end{tabular}\end{table}
Table~\ref{tab:mismatch} shows why the direction of correlation matters. Assuming persistence of $0.7$ costs only $0.0455$ expected successes on this instance. Assuming $0.3$ makes a failure look like favorable news about the next slot. The resulting policy earns less than the fixed assignment's eight successes in expectation. At $\hat s=0.5$ both actions are always tied: the tie rule alone yields eight. Negative correlation at $\hat s=0.3$ is a diagnostic outside the efficient theorem's class.

\fi
\subsection{Learning and planning costs}
\ifdefined\fullpaper
We ran 2,048 replications at each $T=64,128,256,512,1024$ with $q=\lceil(T/C)^{2/3}\rceil$. These variants use specialized fits and exact finite-horizon planning. On $K_{2,2}$ the stay probability $s=0.9$ corresponds to $\theta=2s-1$. We round the pooled stay fraction over $4q$ transitions to the nearest of $0.5,0.7,0.9$. On $K_{2,3}$ independent edges give i.i.d.\ Bernoulli samples over time. We fit each mean from $q$ samples.
The true mean rows are $(.75,.65,.20)$ and $(.80,.30,.55)$. The best assignment earns $1.45$ per slot. For $K_{2,2}$ backward induction tracks the latest matching's count and the other matching's last count and age.
\else
At $T=64,128,256,512,1024$ we ran 2,048 trials using $q=\lceil(T/C)^{2/3}\rceil$ and exact finite-horizon planning. On symmetric $K_{2,2}$ ($s=.9$) we round the pooled stay rate over $4q$ transitions to the nearest of $.5,.7,.9$. On $K_{2,3}$ we fit each independent Bernoulli edge mean from $q$ samples. CLRMR uses one bonus per edge with multiplier two and an initial sample clock of one. The regret fits $0.426T^{0.631}$ and $0.996T^{0.620}$ describe these five horizons only.
\fi
\ifdefined\fullpaper
\begin{figure}[t]\centering
\includegraphics[width=.83\columnwidth]{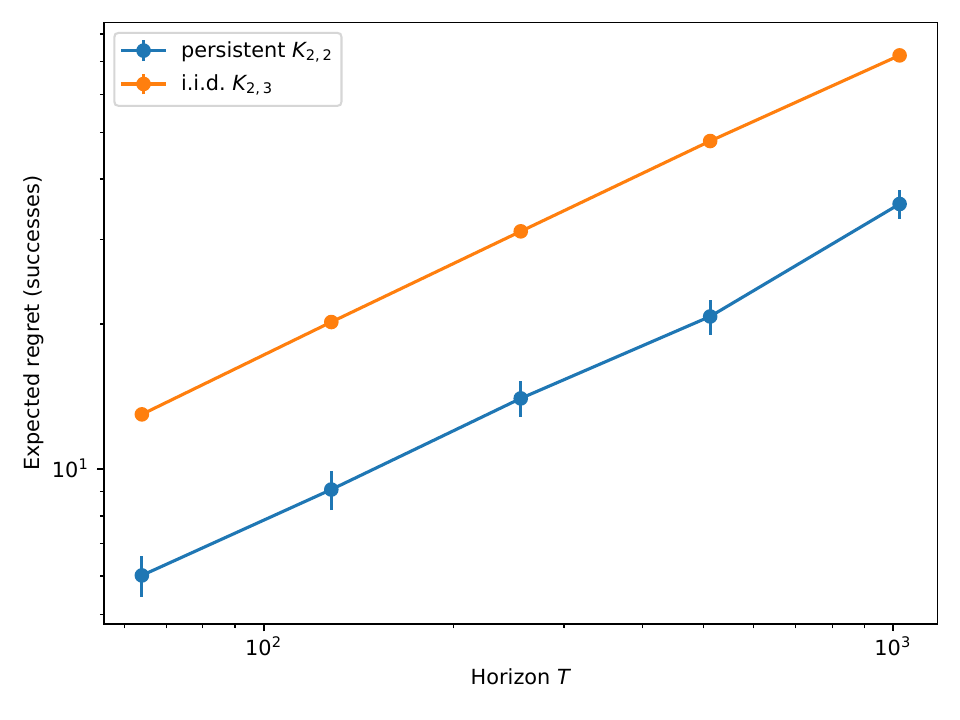}
\caption{Strong regret of CCM with finite-horizon exact planning. Bars are $\pm1.96$ Monte Carlo standard errors. Log--log least-squares fits are $0.426T^{0.631}$ on $K_{2,2}$ and $0.996T^{0.620}$ on $K_{2,3}$. Five horizons illustrate scaling on these instances.}\label{fig:emp}
\end{figure}
A log--log slope summarizes the sampled horizons. Theorem~\ref{thm:main} supplies an upper bound, so it predicts neither equality with a power law nor a particular fitted exponent. The bars quantify sampling uncertainty at each horizon.
At $T=1024$, cumulative regret was $35.50\pm2.46$ and $72.20\pm1.94$, respectively (Fig.~\ref{fig:emp}). Table~\ref{tab:pol} uses common channel trajectories. Known-model myopic scheduling keeps the current matching on ties. For BPM we select eligible edges in random greedy order and complete the matching with real edges. At $s=.9$ the true-parameter calculation gives bad-state threshold five and a dual value of approximately $1.56305$ per slot.
\begin{table}[ht]\centering
\caption{Reward per slot on $K_{2,2}$, $T=1024$. The optimal expected reward per slot is $1.2575$.}\label{tab:pol}
\begin{tabular}{lr}\toprule Policy & Reward\\\midrule
Known model: exact / myopic & 1.2575 / 1.2209\\
Known BPM: total / designated only & 1.2063 / 1.0721\\
CCM: fitted exact / fitted myopic & 1.2228 / 1.1924\\
CCM--BPM: ignore / use padding feedback & 1.1794 / 1.1803\\
CLRMR / fixed & 1.0108 / 1.0000\\\bottomrule
\end{tabular}\end{table}
As a units check, the rounded entries in Table~\ref{tab:pol} give $1024(1.2575-1.2228)=35.5328$ cumulative successes. Rounding each rate to four decimals can change their scaled difference by up to $1024(0.0001)=0.1024$, consistent with the reported $35.50$.
After the cover, the fitted and true-model continuations earned the same reward in these trials. The cover cost $35.50$ successes and BPM cost a further $44.43$, including initialization. Both BPM variants earn padding rewards. Using filler feedback changed the mean by less than $0.001$ per slot. The certificate requires ignoring this feedback because resetting an age early can erase waiting credit.

\else
At $T=1024$, cumulative regret was $35.50\pm2.46$ on $K_{2,2}$ and $72.20\pm1.94$ on $K_{2,3}$ ($1.96$ standard errors). Table~\ref{tab:pol} compares policies on common trajectories. On $K_{2,2}$ exploration accounted for all $35.50$ lost successes. BPM cost another $44.43$ including initialization. Both variants earn filler rewards. The proof requires ignoring filler feedback.
\begin{table}[ht]\centering
\caption{Reward per slot on $K_{2,2}$, $T=1024$.}\label{tab:pol}
\begin{tabular}{lr}\toprule Policy & Reward\\\midrule
Known model: exact / myopic & 1.2575 / 1.2209\\
Known BPM: total / designated only & 1.2063 / 1.0721\\
CCM: fitted exact / fitted myopic & 1.2228 / 1.1924\\
CCM--BPM: ignore / use filler data & 1.1794 / 1.1803\\
CLRMR / fixed & 1.0108 / 1.0000\\\bottomrule
\end{tabular}\end{table}
\fi
\ifdefined\fullpaper
\paragraph{A case where a fixed assignment performs poorly} On $K_{1,64}$ take $T=64$, stationary good probability $.05$ and $\theta=.99$. Myopic sensing is optimal for these identical positively correlated single-play channels~\cite{ahmad2009single}. Stay after success and probe a fresh channel after failure: a previously failed channel has belief below $.05$. A successful edge stays good with probability $.9905$, and a fresh edge succeeds with probability $.05$. Hence $z_1=.05$, $z_{t+1}=.05+(.9905-.05)z_t$. The optimal mean is $.63688$ per slot; the fixed policy earns $.05$, just $7.85\%$ of optimum.
\paragraph{Replication details} For the small DP, given two success probabilities $x,y$, the next count distribution is $((1-x)(1-y),x+y-2xy,xy)$. On staying, update the observed count and increment the other age; on switching, the formerly current matching's count becomes the other count with age two. At a stationary start both channels have belief one half. With eight slots, a myopic rule that switches on ties also obtains $9.8081$ (enumerate the same recursion with the action fixed by the rule). The longer-horizon table uses the specified stay-on-ties rule. In CLRMR we use the regenerative block index in Algorithm 1 of~\cite{gai2012clrmr} with exploration multiplier two. We initialize the index clock at one and increment it once per sampled slot during initialization and the sampling sub-blocks. The multiplier is an empirical choice. Each selected edge contributes a separate bonus $\sqrt{2\log(t_2)/m_e}$, where $t_2$ is the clock and $m_e$ counts samples of edge $e$. On $K_{2,2}$, edges of the same perfect matching have equal counts, so their two bonuses add. On $K_{2,3}$ we integrate the cover reward unconditionally and average the true expected continuation reward of each fitted action. For the symmetric BPM computation let $w_t=(1-(2s-1)^t)/[2(4+t)]$. The tight good-state constraint at age one and bad-state constraint at the maximizing $t$ give local price $\max w_t/(1-s+5\max w_t)$, since the sum of endpoint prices is four times the local price. The implementation checks integer ages through the age cap and uses the same seed for each policy's channel path. All simulated rewards include real padded edges unless explicitly marked designated.
\fi
\subsection{Learning 24 heterogeneous restless edges}
On $K_{4,6}$ we drew a separate stationary success probability and persistence for each edge, then held the graph fixed across 32 independent channel trajectories of $T=4096$ slots. Both CCM variants use six blocks with $q=\lceil(T/6)^{2/3}\rceil=78$ and $D=204$ for BPM. The logarithmic rule in Theorem~\ref{thm:redraw} gives $q=183$. We fitted each transition matrix by the LP of Theorem~\ref{thm:redraw} and computed BPM prices by projected gradient on $\Psi$. Fitted myopic scheduling used the same estimates to maximize immediate expected reward.

\begin{table}[t]\centering
\caption{Successes per slot on $K_{4,6}$, including exploration and initialization. Uncertainties are Monte Carlo standard errors.}\label{tab:hetero}
\begin{tabular}{lr}\toprule
Policy or benchmark & Successes per slot\\\midrule
CCM--BPM & $2.485\pm0.010$\\
CCM with fitted myopic scheduling & $2.611\pm0.013$\\
CLRMR & $1.690\pm0.025$\\
Finite-horizon LP upper bound & $3.236$\\\bottomrule
\end{tabular}\end{table}
CCM--BPM earned $76.8\%$ of the finite-horizon upper bound (Table~\ref{tab:hetero}). We obtained the bound from the true transition laws by adding the per-edge endpoint terms to a feasible average-reward dual. Fitted myopic earned $0.125$ more successes per slot than BPM using unrounded paired rates (standard error $0.011$). Median wall time for the 24 fits and price computation together was $39$ ms; BPM took another $86$ ms to schedule the remaining 3622 slots on a Xeon Platinum 8573C.

\ifdefined\fullpaper
\paragraph{Instance and policy implementation} We drew $\pi_e(1)$ uniformly from $[.12,.62]$ and $\theta_e$ from $[.65,.94]$ independently (NumPy generator seed 781), then initialized every trajectory at stationarity. The estimator used $p_0=.002$, $\rho=.96$ and a uniform empirical row for an unvisited origin. The six exploration blocks occupied 474 slots. At each price iterate we evaluated the binary local LP by eliminating its two state potentials. With $a_t=\pi_e(1)(1-\theta_e^t)$ and $b=(1-\pi_e(1))(1-\theta_e)$ under the fit, the good constraint is tight at age one on a retained edge. Pairing it with a bad constraint at age $t$ gives
\[
 F_e(c)=\max\!\left\{0,\max_{1\le t\le204}
 \frac{a_t(1-c)-bc}{a_t+tb}\right\}.
\]
The first maximizing age is the bad-state threshold when $F_e(c)>0$. The timing experiment used SciPy/HiGHS for floating-point fits and stopped projected gradient at total absolute residual at most $1/T$. BPM cleared retained edges, chose ready edges in random greedy order, and counted rewards from deterministic padding while ignoring its observations. Each replication used one shared path for the three policies.

\paragraph{Eliminating the two potentials}
The six blocks use $6(78+1)=474$ slots, leaving $4096-474=3622$ slots for clearing and scheduling. All reported per-slot averages use the full 4096 slots. The following calculation eliminates the LP variables used to choose a threshold at each price iterate.
To derive the binary formula, set the potential difference $s=v_1-v_0$. A nonnegative $s$ makes the good constraint strongest at age one, since its switching probability increases with age and its drift is negative. For a proposed local value $h$, the age-one good constraint and each bad constraint require
\[
 (1-c-h)/b\le s,\qquad s\le(c+th)/a_t .
\]
Both $b$ and $a_t$ are positive. These bounds require
\[
 a_t(1-c)-bc\le (a_t+tb)h
\]
for every $t$. They are necessary even if $s$ has unknown sign. Conversely choose $h$ as the maximum in the displayed formula above and take $s=\max\{0,(1-c-h)/b\}$. Every upper bound on $s$ is nonnegative, so all the inequalities hold. At a positive maximum a maximizing age forces equality in both constraints. This proves the threshold rule and also explains the zero in the formula for a discarded edge.

\paragraph{A finite-horizon reference value}
For the true model minimize the dual~\eqref{eq:mwdual} with $s_e=v_{e,1}-v_{e,0}\ge0$. The age-one good constraint suffices as above. For $t\ge205$ the bad-state switch probability is at most $\pi_e(1)$ and the left side increases with $t$. The extra constraint $c_e+205w_e\ge\pi_e(1)s_e$ therefore covers all omitted ages. We check the solver output using the exact rational values of the stored binary floating-point parameters and prices. Let $d$ be the maximum positive deficit over the good constraint, bad ages $1,\ldots,204$ and the tail constraint on all edges, or zero if none. Increasing each $w_e$ by $d$ increases every left side by $td\ge d$ and the objective by $Ed$. The resulting feasible dual costs $3.21490$ per slot rounded up.

For clarity, take one edge played $b'$ times in the horizon and write $J_i$ for its $i$th observed state. At plays $2,\ldots,b'$ apply the corresponding dual inequality conditional on the preceding history. Summing the resulting inequalities in expectation gives
\begin{align*}
 \E\sum_{i=2}^{b'}r_{e,J_{i-1}}
 &\le c_e\E[(b'-1)_+]+Tw_e+s_e .
\end{align*}
Indeed the inter-play gaps sum to at most $T$ and the expected changes in state potential telescope to a difference of magnitude at most $s_e$. Formally one sums over slots with the predictable indicator of a play after the first, so this also holds for a random number of plays. For $b'>0$ the left side counts all rewards except the last, worth at most one. For $b'=0$ the empty sum costs nothing. Sum over edges. A vertex can pay its price at most once per slot. Thus
\[
 V^*_{P,T}(z_1)/T\le\sum_v\lambda_v+\sum_e w_e+
                       \frac1T\sum_e(1+s_e).
\]
Including this endpoint allowance gives the per-slot reference bound $3.23528$ rounded upward, then $3.236$ rounded upward for the table.
\fi
\section{Discussion and Conclusions}
\ifdefined\fullpaper
The general learning theorem compares CCM with the full dynamic optimum and admits a finite, exponential planner. For the positive Markov chains characterized by Proposition~\ref{prop:character}, CCM with BPM instead gives a one-third benchmark with efficient model fitting and planning. On the 24-edge instance, both policies that fitted transition laws outperformed regenerative learning, and the myopic planner earned the highest reward.

The price of the efficient guarantee becomes apparent when the optimum grows linearly with $T$. A learner attaining precisely one third of that optimum has zero approximation regret and linear strong regret. Thus the empirical ranking of two planners on a fixed graph and the proved worst-case guarantees answer different questions.
Choosing an optimistic model after the fixed cover still balances $q$ exploration samples per edge against an exploitation error of order $T/\sqrt q$. An adaptive scheduler revisits edges at data-dependent gaps $y$, so its observations inform $P_e^y$ directly. A $\widetilde O(\sqrt T)$ analysis would need to control prediction errors at the ages its matchings actually use while accounting for the reward spent collecting informative observations. Whether this is possible with polynomial statistical dependence on graph size remains open.

\ifdefined\arxivpaper\clearpage\fi
\section*{Research artifacts}
\ifdefined\arxivpaper
The ancillary directory \texttt{anc/} contains \texttt{oracle.py}, \texttt{review.py} and \texttt{heterogeneous.py}, including the exact check of the finite-horizon upper bound. The experiments use synthetic trajectories generated from the supplied seeds.
\fi

The repository \url{https://github.com/ANRGUSC/restless-matchings} provides the code and \href{https://github.com/ANRGUSC/restless-matchings/tree/ac1eeadd638cffd5ff27c2a60b978c8f8b88f84d/lean-proofs}{Lean~4 proofs}. The file \href{https://github.com/ANRGUSC/restless-matchings/blob/ac1eeadd638cffd5ff27c2a60b978c8f8b88f84d/wiopt2027/PROOF-AUDIT.md}{\texttt{wiopt2027/PROOF-AUDIT.md}} maps all 13 results to Lean and lists WiOpt and extended edition pages. The \emph{Guide to the proofs} on page~\pageref{guide:proofs} uses this PDF's page numbers.

Proof Rosetta at \url{https://anrgusc.github.io/restless-matchings/} links the archived checks and later refinements.
\else
Can adaptive sampling yield $\widetilde O(\sqrt T)$ regret with polynomial graph dependence? A gap of $y$ slots reveals a transition of $P_e^y$, so error control must follow the ages actually used.

Proof Rosetta links the code and Lean proofs, including the randomized policy in Proposition~\ref{prop:planning}, at \url{https://anrgusc.github.io/restless-matchings/}.
\fi
\ifdefined\fullpaper
\texttt{SharpEstimation} and \texttt{SharpRegret} prove the sharper bounds in Lemma~\ref{lem:estimate} and Theorem~\ref{thm:main}. The \href{https://github.com/ANRGUSC/restless-matchings/blob/ac1eeadd638cffd5ff27c2a60b978c8f8b88f84d/lean-proofs/Proofs/RandomizedPlanning.lean}{\texttt{RandomizedPlanning}} module proves Proposition~\ref{prop:planning} for stationary randomized policies and recovers the deterministic recursion for point masses.
\fi

\section*{AI use and author contributions}
Bhaskar Krishnamachari contributed key research ideas and guided the development of the results through multiple iterations. Mevan Wijewardena helped review, develop, clarify and revise several detailed derivations and proofs. Generative AI (primarily ChatGPT including GPT-6.2 Astra, GPT-6.3 Astra and other models) helped develop mathematical arguments, draft proofs, implement numerical experiments, formalize results in Lean, and review and revise the manuscript. The authors retain overall responsibility for the paper.

\ifdefined\fullpaper
\ifdefined\arxivpaper\appendix\else\appendices\fi
\section{Further planning results}
\begin{proposition}[Approximate planning decomposition]\label{prop:planning}
Fix $P,Q\in\cP$, any starting label $z$ and integer $L\ge0$. Evaluate the same action probabilities at each label in both models.
Suppose a stationary randomized policy for $Q$ has scalar gain at least $g_Q-\varepsilon_{\rm plan}$ and a Poisson bias $u_Q$ of span at most $B_0$. Let $b$ bound the change in $u_Q$ when only one edge label changes. For an exploitation block of length $L$, its expected shortfall from $Lg_P$ under $P$ is at most
\[
 B_0+L\varepsilon_{\rm plan}+LH\Lambda(2+\Lambda+b)\Delta(P,Q),
\]
where $\Delta$ is maximum transition-row total variation. A global span bound allows $b=B_0$. The sharper exact-planner coefficient follows when $b\le\Lambda$.
\end{proposition}
\begin{proof}
Fix $P,Q\in\cP$ and let $\pi$ be the stationary policy in the proposition. For every label $z$, write $\pi(a\mid z)$ for the probability that the policy chooses action $a$ at $z$. The rule $\pi$ is the same in the two models. In particular, for a given $z$ the action probabilities are the same even though the probability of reaching $z$ may be different. For $R=P,Q$ define
\begin{align*}
 \bar r_R^\pi(z)&=\sum_a\pi(a\mid z)\bar r_R(z,a),\\
 K_R^\pi u(z)&=\sum_a\pi(a\mid z)K_R^a u(z).
\end{align*}
The policy is fixed in both expressions. By assumption there is a scalar $g_Q^\pi\ge g_Q-\varepsilon_{\rm plan}$ such that
\[
 g_Q^\pi+u_Q(z)=\bar r_Q^\pi(z)+K_Q^\pi u_Q(z).
\]
This is the Poisson equation for the fitted policy. Unlike the optimality equation, it averages with the given action probabilities.

Write $d=\Delta(P,Q)$. For fixed $z,a$, the immediate reward error is at most $H\Lambda d$ by~\eqref{eq:rpert}. To compare the expected next values, hold every selected observation except one fixed. Two outcomes on the remaining edge change only one coordinate of the successor. By the hypothesis on $u_Q$ the range of the resulting function is at most $b$. Equation~\eqref{eq:tvtest} bounds the change of its expectation by $b\Lambda d$. Summing over the selected edges, as in the proof of Lemma~\ref{lem:biaspert}, therefore gives
\[
 |(K_P^a-K_Q^a)u_Q(z)|\le |a|b\Lambda d\le Hb\Lambda d.
\]
This holds for each action $a$. To see what happens when the action is randomized, put
\[
 D_a(z)=\bar r_P(z,a)-\bar r_Q(z,a)+(K_P^a-K_Q^a)u_Q(z).
\]
We have just proved that $|D_a(z)|\le H\Lambda(1+b)d$. Thus
\begin{align*}
 &|\bar r_P^\pi(z)+K_P^\pi u_Q(z)-g_Q^\pi-u_Q(z)|\\
 &=|\bar r_P^\pi(z)+K_P^\pi u_Q(z)-\bar r_Q^\pi(z)-K_Q^\pi u_Q(z)|\\
 &=\left|\sum_a\pi(a\mid z)D_a(z)\right|\\
 &\le\sum_a\pi(a\mid z)|D_a(z)|\le H\Lambda(1+b)d .
\end{align*}
Here the first equality uses the Poisson equation and the last inequality uses $\sum_a\pi(a\mid z)=1$.

Now run $\pi$ under $P$ starting at $Z_1=z$. Conditional on the history $H_t$ before the action is chosen, the label $Z_t$ is known but $A_t$ may still be random. Thus
\begin{align*}
 &\E_z^{\pi,P}[Y_t+u_Q(Z_{t+1})\mid H_t]\\
 &=\sum_a\pi(a\mid Z_t)\big(\bar r_P(Z_t,a)+K_P^a u_Q(Z_t)\big)\\
 &=\bar r_P^\pi(Z_t)+K_P^\pi u_Q(Z_t)\\
 &\ge g_Q^\pi+u_Q(Z_t)-H\Lambda(1+b)d .
\end{align*}
Taking expectations and summing over $t=1,\ldots,L$, we get
\begin{align*}
 \E_z^{\pi,P}\sum_{t=1}^L Y_t
 &\ge Lg_Q^\pi-LH\Lambda(1+b)d\\
 &\quad+u_Q(z)-\E_z^{\pi,P}u_Q(Z_{L+1})\\
 &\ge Lg_Q^\pi-LH\Lambda(1+b)d-B_0 .
\end{align*}
The last inequality follows from the assumed span of $u_Q$. Write $R_L$ for the expected reward on the left. Adding and subtracting $Lg_Q$ and $Lg_Q^\pi$ gives
\begin{align*}
 Lg_P-R_L
 &=L(g_P-g_Q)+L(g_Q-g_Q^\pi)+(Lg_Q^\pi-R_L)\\
 &\le LH\Lambda(1+\Lambda)d+L\varepsilon_{\rm plan}\\
 &\quad+LH\Lambda(1+b)d+B_0\\
 &=B_0+L\varepsilon_{\rm plan}+LH\Lambda(2+\Lambda+b)d .
\end{align*}
For the first term we used~\eqref{eq:gaincomparison} and~\eqref{eq:csharp}. For the second we used $g_Q^\pi\ge g_Q-\varepsilon_{\rm plan}$. The third was bounded above. This proves the proposition.

If only $\spn(u_Q)\le B_0$ is known, then $|u_Q(z)-u_Q(z')|\le B_0$ for every pair of labels, in particular for labels differing at one edge. Thus one may take $b=B_0$. If $b\le\Lambda$, then $\Lambda(2+\Lambda+b)\le2(\Lambda+\Lambda^2)$, giving the coefficient in the exact planning bound.
\end{proof}

\section{Why the Clairvoyant Comparator Is Too Strong}
Consider one user and two channels. At each slot their states $X_1(t),X_2(t)$ are independent fair bits, fresh across slots. Reward is the selected bit. This is a special case of the regular model with all transition entries $1/2$. Even a policy given the true transition matrices in advance cannot predict the current bits from its history.

Let $\mathcal D_t$ contain all past observations and the random choices through the decision $A_t\in\{1,2\}$. Conditional independence of the current bits from this information gives
\begin{align*}
 \E[X_{A_t}(t)\mid\mathcal D_t]
 &=\sum_{i=1}^2\mathbf1_{\{A_t=i\}}\E[X_i(t)\mid\mathcal D_t]\\
 &=\tfrac12 .
\end{align*}
Taking expectations gives $\E X_{A_t}(t)=1/2$ for every $t$, regardless of the policy. A scheduler observing both bits before deciding can select an edge with reward one whenever at least one bit equals one. Its expected reward in slot $t$ is therefore
\begin{align*}
 \E\max\{X_1(t),X_2(t)\}
 &=1-\Pr(X_1(t)=0,X_2(t)=0)\\
 &=1-\Pr(X_1(t)=0)\Pr(X_2(t)=0)\\
 &=1-\tfrac12\cdot\tfrac12=\tfrac34 .
\end{align*}
The second equality uses independence of the two channels. The expected gap summed over $T$ slots is
\[
 T(1-1/4)-T/2=T/4 .
\]
The two policies may know exactly the same transition law. The gap is the value of observing current innovations before acting. The same-information oracle earns $T/2$ in this example.

\section{Optimistic Planning after the Cyclic Cover}
Define $\mathcal C_q=\{Q\in\cP:\Delta(Q,\widehat P)\le\beta(q,\delta)\}$. This intersects rowwise confidence constraints with the admissible model class. It is nonempty because it contains $\widehat P$. When a maximum exists, select
\[
 Q^+\in\arg\max_{Q\in\mathcal C_q}g_Q .
\]
For example, a closed admissible class of finite transition matrices is compact, and~\eqref{eq:gaincomparison} with~\eqref{eq:csharp} gives continuity. More generally take a feasible $Q^+$ within $\varepsilon>0$ of the supremum. The gain is bounded by $H$, so this choice exists. A fixed choice for each possible cover record suffices because there are finitely many such records at a fixed horizon.

On the event $\mathcal B$ of Theorem~\ref{thm:main}, $\Delta(P,\widehat P)\le\beta(q,\delta)$, so $P\in\mathcal C_q$. By the choice of $Q^+$,
\[
 g_{Q^+}\ge\sup_{Q\in\mathcal C_q}g_Q-\varepsilon\ge g_P-\varepsilon.
\]
Also $Q^+\in\mathcal C_q$. Both distances from $\widehat P$ are therefore at most $\beta(q,\delta)$ and the triangle inequality gives
\[
 \Delta(P,Q^+)\le\Delta(P,\widehat P)
                    +\Delta(\widehat P,Q^+)\le2\beta(q,\delta).
\]
Optimism controls only the signed gain difference $g_P-g_{Q^+}$. The policy still acts using a possibly incorrect model. Both $P$ and $Q^+$ can lie on the boundary of the same confidence ball, so the deployment comparison must allow its diameter.
Let $L=T-C(q+1)$. Recall that~\eqref{eq:deploy} bounds the expected reward of the selector in terms of the gain of the model used to choose it. In the present case this model is $Q^+$. Conditional on the cover record, we therefore have
\begin{align*}
 Lg_P-\E_P^{\pi_{Q^+}}\sum_{t=1}^L Y_t
 &\le L(g_P-g_{Q^+})+Lc_\sharp(P,Q^+)+B_0\\
 &\le L\varepsilon+2LH(\Lambda+\Lambda^2)\beta+B_0 .
\end{align*}
Here the rewards are indexed from the start of exploitation and $\beta=\beta(q,\delta)$. For an attained maximum use $\varepsilon=0$. The doubled radius takes the place of the second gain comparison. Applying the oracle bound and failure calculation of Theorem~\ref{thm:main} gives~\eqref{eq:mainbound} plus at most $T\varepsilon$. Choosing $\varepsilon=1/T$ adds at most one. The price of optimism is computational, since the method must choose a model as well as plan in it.

\section{Bit complexity of the BPM planner}\label{app:pricebits}
An edgeless graph has zero reward and needs no price computation. Otherwise we count bit operations on binary integers and rationals. Our LP subroutine is an exact polynomial-time rational LP algorithm~\cite[Ch.~13]{schrijver1986}. On feasible input of finite optimal value it returns a rational optimizer. One may use standard form and an optimal basic solution. Its coordinates have polynomial encoding length by Cramer's rule, and the algorithm's polynomial bit bound includes its intermediate calculations. The same subroutine is used at all prices, including ties.

\paragraph{Finite edge LPs}
Include age one and the positive integer floors and ceilings of every breakpoint in the edge's candidate set $\mathcal T_e$. On each intervening segment, the LP inequality is affine in age, and beyond the final breakpoint its right side is constant. Thus these endpoints suffice even when a breakpoint's numerical value is exponentially large. Their bit lengths and the cost of evaluating the rational kernels there are polynomial in the explicit input. If an edge has $s$ states and $d_e=|\mathcal T_e|$ candidate ages,~\eqref{eq:singleH} uses $s+1$ variables and $sd_e+1$ inequalities before fixing one potential to zero. It is feasible with $v=0,h=1$ and bounded below by zero for every $c\ge0$.

The fixed local occupation polytope $X_e$ has variables $x_{k,t}\ge0$, the time bound $\sum_{k,t}t x_{k,t}\le1$, and state-flow balance
\[
 \sum_t x_{j,t}=\sum_{k,t} K_e(t)_{kj}x_{k,t}\quad(j\in\cS_e).
\]
By LP duality $F_e(c)=\max_{x\in X_e}\sum_{k,t}(r_{e,k}-c)x_{k,t}$. The polytope is nonempty and compact. At any price a vertex attains the maximum, with intercept $a_e=\sum r_{e,k}x_{k,t}$ and slope $-b_e=-\sum x_{k,t}$. Both $a_e$ and $b_e$ belong to $[0,1]$.

\paragraph{A computable bound on exact price denominators}
Write $M_G$ for the incidence matrix, $n_V=|U|+|V|$ and $\Delta_G$ for the maximum degree. At the unique balanced price $\lambda^*$ choose any maximizing vertex of each $X_e$. Substitution into~\eqref{eq:vectorbalance} yields
\begin{equation}
 (I+M_G\operatorname{diag}(b)M_G^\top)\lambda^*=M_G a .
 \label{eq:pricecell}
\end{equation}
To see this directly, write $w=a-\operatorname{diag}(b)M_G^\top\lambda^*$ and use $\lambda^*=M_Gw$. Moving the price term to the left gives~\eqref{eq:pricecell}. For every nonzero vector $x$ the quadratic form of its matrix is
\[
 \|x\|_2^2+\sum_{e=(u,v)}b_e(x_u+x_v)^2\ge\|x\|_2^2>0 .
\]
Thus the matrix is nonsingular even at a tie or a zero edge price. We need only the existence of one such choice of bases.

We next bound the denominators appearing in this system. For each edge, introduce a slack variable for the local time constraint. Keep a maximal independent set of the equality rows, and multiply each retained row by the product of the denominators appearing in that row, including its right-hand side. The resulting system has integer coefficients. Let $d\ge1$ bound the number of independent rows on any one edge and let $A\ge1$ bound the magnitudes of the resulting entries and right-hand sides.

Fix the maximizing vertex chosen on edge $e$. Denote a corresponding nonsingular basis matrix by $B_e$ and let $d_e'$ be its order. The basic coordinates solve $B_e x_B=b_B$ and all nonbasic coordinates vanish. Cramer's rule gives
\[
 (x_B)_i=\frac{\det B_e^{(i)}}{\det B_e},
\]
where $B_e^{(i)}$ replaces column $i$ by the integer right-hand side $b_B$. Thus every coordinate has a denominator dividing $D_e=|\det B_e|$. Each row of $B_e$ has Euclidean norm at most $\sqrt{d_e'}A$. By Hadamard's inequality,
\[
 1\le D_e\le(\sqrt{d_e'}A)^{d_e'}\le(dA)^d=:K.
\]
The same $D_e$ works for all coordinates on this edge. This is useful when adding the terms in $a_e$ and $b_e$.

Let $R$ be the product of the denominators of all the rewards. Since $b_e$ is a sum of the coordinates of $x$ and $a_e$ is the corresponding reward-weighted sum, $D_e b_e$ and $R D_e a_e$ are integers. Consequently
\[
 Z=R\prod_{e\in\mathcal E}D_e\le R K^E
\]
is a common denominator for every $a_e,b_e$. Multiplying~\eqref{eq:pricecell} by $Z$ gives an integer matrix and an integer right-hand side. The diagonal entry of the original matrix at vertex $v$ is $1+\sum_{e\in\delta(v)}b_e\le1+\Delta_G$. The off-diagonal entry for $u,v$ is a sum over edges incident to both vertices and is at most $\Delta_G$. Thus the absolute value of every entry after multiplication is at most $Z(1+\Delta_G)$.

Applying Hadamard's inequality once more and then Cramer's rule, the reduced denominator of any coordinate of $\lambda^*$ is at most
\begin{align*}
 [\sqrt{n_V}Z(1+\Delta_G)]^{n_V}
 &\le[n_V(1+\Delta_G)RK^E]^{n_V}\\
 &=:J .
\end{align*}
Although the matrices $B_e$ depend on the unknown optimal prices, $d,A,R$ are determined by the input. In particular, computing $J$ requires no knowledge of $B_e$. We have used $RK^E$ only as an upper bound on $Z$. It need not be a multiple of $Z$.

Only $\log J$ enters the running time. It is polynomial in the input length because clearing a row adds at most the sum of its denominator bit lengths, $d$ is at most the LP size, and $\log R$ is bounded by the total reward encoding length. Computing $J$ uses these input bounds without enumerating any vertices or identifying the maximizing ones.

\subsection{From a distance target to a finite computation}
The bound $J$ concerns the exact solution $\lambda^*$. In order to use it we need a way of approximating $\lambda^*$ without knowing which occupation vector maximizes~\eqref{eq:localdual} at that solution. We now show how to do this by solving the local problems at a sequence of known rational prices.

Write $M=M_G$, and let $\lambda,\lambda'$ be two nonnegative price vectors. Put $c=M^\top\lambda$ and $c'=M^\top\lambda'$. If $c_e\ne c'_e$ set
\[
 s_e=-\frac{F_e(c_e)-F_e(c'_e)}{c_e-c'_e},
\]
and otherwise set $s_e=0$. The local LP bound gives $0\le s_e\le1$. In either case the difference of edge values is $-s_e(c_e-c'_e)$. Hence
\begin{align*}
 G(\lambda)-G(\lambda')&=A(\lambda-\lambda'),\\
 A&=I+M\operatorname{diag}(s)M^\top .
\end{align*}
We used a secant for each edge. This remains valid when the interval crosses several different maximizing bases.

For a vector $x$ on vertices,
\begin{align*}
 x^\top A x
 &=\|x\|_2^2+\sum_{e=(u,v)}s_e(x_u+x_v)^2\\
 &\le\|x\|_2^2+2\sum_v\deg(v)x_v^2\\
 &\le(1+2\Delta_G)\|x\|_2^2 .
\end{align*}
All added squares are nonnegative, so $x^\top A x\ge\|x\|_2^2$. Put $L=1+2\Delta_G$ in this appendix. Every eigenvalue of the symmetric matrix $I-A/L$ lies in $[0,1-1/L]$. For a given $\lambda$, put $T(\lambda)=\lambda-G(\lambda)/L$. Subtracting the updates at two price vectors gives
\begin{align*}
 T(\lambda)-T(\lambda')
 &=\lambda-\lambda'-\tfrac1L(G(\lambda)-G(\lambda'))\\
 &=(I-A/L)(\lambda-\lambda').
\end{align*}
By the eigenvalue bound,
\[
 \|T(\lambda)-T(\lambda')\|_2
 \le(1-1/L)\|\lambda-\lambda'\|_2 .
\]
In particular, $G(\lambda^*)=0$, so $T(\lambda^*)=\lambda^*$. Taking $\lambda'=\lambda^*$ gives the distance to the exact solution after one update.

Balance and $0\le F_e\le1$ give $0\le\lambda^*_v\le\Delta_G$. If an updated coordinate $a$ is negative, replacing it by zero reduces its distance to $\lambda_v^*$ from $\lambda_v^*-a$ to $\lambda_v^*$. If $a>\Delta_G$, replacing it by $\Delta_G$ reduces the distance from $a-\lambda_v^*$ to $\Delta_G-\lambda_v^*$. All other coordinates are left unchanged. Thus clipping each coordinate to this interval cannot increase the Euclidean distance to $\lambda^*$. Round next to the nearest multiple of $2^{-p}$, breaking ties downwards. Both endpoints are grid points. The Euclidean norm of the rounding change is at most $\sqrt{n_V}\,2^{-p}$. Starting at zero, put $d_i=\|\lambda^{(i)}-\lambda^*\|_2$ and $r=1-1/L$. Then
\begin{align*}
 d_{i+1}&\le r d_i+\sqrt{n_V}\,2^{-p},\\
 d_k&\le r^k d_0+\sqrt{n_V}\,2^{-p}\sum_{i=0}^{k-1}r^i\\
 &\le e^{-k/L}\sqrt{n_V}\Delta_G+L\sqrt{n_V}\,2^{-p}.
\end{align*}
The second term stays bounded independently of the number of updates. This is why fixed precision throughout the iteration suffices.

For $0<z\le1$, choose the least $p\ge0$ with $2^p\ge2Ln_V/z$ and take
\[
 k=L\left\lceil\log_2(1+2n_V\Delta_G/z)\right\rceil .
\]
The grid term is at most $z/(2\sqrt{n_V})\le z/2$. Since $\log_2 x\ge\log x$ for $x\ge1$,
\[
 e^{-k/L}\sqrt{n_V}\Delta_G
 \le\frac{\sqrt{n_V}\Delta_G}{1+2n_V\Delta_G/z}\le z/2 .
\]
Thus $d_k\le z$. For rational $z$ the ceiling is the least integer $j$ with $2^j z\ge z+2n_V\Delta_G$. Integer comparisons after clearing denominators suffice for both choices.

\paragraph{Two stopping rules}
The distance guarantee serves different purposes in the two theorems. To implement the learner we need a verifiable bound on the sum of absolute balance errors. To return an exact solution we need an interval containing only one rational with an admissible denominator. The first test depends on the requested tolerance, the second on the input encoding.
Suppose first that it suffices to satisfy the balance equations within a prescribed total error. Recall that the residual at vertex $v$ is $G_v(\lambda)=\lambda_v-\sum_{e\in\delta(v)}F_e(c_e)$. Thus $\xi=\sum_v|G_v(\lambda)|=\|G(\lambda)\|_1$. The previous spectral estimate gives $\|G(\lambda)-G(\lambda^*)\|_2\le L\|\lambda-\lambda^*\|_2$. Cauchy--Schwarz yields
\[
 \|G(\lambda)\|_1\le\sqrt{n_V}\|G(\lambda)\|_2
 \le L\sqrt{n_V}\|\lambda-\lambda^*\|_2 .
\]
Hence $z=\xi_0/(Ln_V)$ suffices for a desired residual $\xi_0\le1$ in Theorem~\ref{thm:redraw}.

For Theorem~\ref{thm:gmsmatching} instead use $z=1/(4J^2)$. The denominator bound is computed before the iteration. If $a/b$ and $a'/b'$ are distinct reduced fractions of denominator at most $J$, then
\[
 |a/b-a'/b'|=\frac{|ab'-a'b|}{bb'}\ge1/J^2 .
\]
At most one such fraction lies within $z$ of a computed coordinate. The true one lies there and has approximation error at most $1/(4J^2)<1/(2b^2)$. By the continued-fraction criterion it appears among the convergents of that coordinate~\cite[Ch.~6]{schrijver1986}. Compute them by the Euclidean algorithm, test denominators and distances exactly, and take the unique qualifying rational. An exact zero is covered by the same test. Because $0\le\lambda_v^*\le\Delta_G$, its numerator is at most $J\Delta_G$. Recompute all edge values and check~\eqref{eq:vectorbalance} to verify the result.

A stored coordinate has $O(p+\log(1+\Delta_G))$ bits. The sum of two such dyadics has the same denominator and at most one extra numerator bit. In each iteration call the exact edge LP once per edge at these prices. Each returned rational has polynomial encoding length by the rational LP bound. To sum incident values at a vertex, one may multiply their denominators. The product's bit length is at most the sum of their bit lengths. Converting to that denominator and adding at most $\Delta_G$ terms requires only polynomially many additional bits. Division by $L$, clipping and rounding all use integer operations on these intermediate values. The next iteration begins anew at the chosen dyadic precision, so large intermediate denominators never accumulate across iterations.

The number of iterations is polynomial in graph size and $\log(1/z)$ because $L=1+2\Delta_G$ is bounded in terms of the explicit graph. For exact recovery $\log(1/z)=\log4+2\log J$, and the determinant argument above bounds $\log J$ polynomially. Thus neither enumeration of active bases nor a loop of length $J$ is needed.

\paragraph{Extracting and running the policy}
The price algorithm produces numbers, while the policy needs a decision at every state. To make the conversion explicit, order the candidate ages once. At the final prices, solve one local LP per edge and drop precisely those with $w_e=0$. On the others subtract the smallest potential, compute $\Delta v_{e,k}$ and select the smallest tight candidate age in each state by exact rational comparisons. Lemma~\ref{lem:gmsthreshold} guarantees such a candidate for any optimal potential. The potential calculation and endpoint tests use $O(s^2d_e)$ rational operations per edge once the LP is solved. The matching step marks endpoints of the good edges, then scans eligible edges in a fixed order. Ages need only be stored up to the largest threshold. Each slot, including clearing, takes $O(E+n_V)$ comparisons and updates on polynomial-length data. On $K_{m,n}$ with autonomous channels, pairing the free users with distinct free channels completes the assignment in $O(n_V)$ additional operations. If only discarded edges may be used as fillers, solve a bipartite matching problem on their free endpoints to find a completion when one exists.

\paragraph{Fitting and constructing the redraw planner}
For empirical entries $\widetilde p_{ij}$, minimize $u$ over $\theta,\omega_j,d_{ij},u$ under the redraw constraints in Theorem~\ref{thm:redraw} and
\[
 \big|\widetilde p_{ij}-\theta\mathbf1_{i=j}-\omega_j\big|\le d_{ij},
 \qquad \sum_jd_{ij}\le2u .
\]
For fixed $\theta,\omega$, the smallest feasible $d_{ij}$ is the absolute error of entry $(i,j)$. For this choice the smallest $u$ is one half of the maximum of the row sums of those errors. Thus minimizing $u$ gives exactly the fit used in Theorem~\ref{thm:redraw}. Splitting each absolute value and writing the normalization as two inequalities gives $s^2+s+2$ variables and $3s^2+2s+4$ inequalities. There are $s^2$ deviations, $s$ redraw masses, one persistence and one objective variable. The two sides of every absolute value account for $2s^2$ inequalities and imply nonnegative deviations. Entry lower bounds add $s^2$. The row budgets and nonnegative masses add $2s$, the two persistence bounds add two and the normalization adds two. Nonnegativity of the objective follows from the row budgets. Counts require $O(\log(2T))$ bits, with a uniform row for an unvisited origin. The exact LP algorithm gives a polynomial-length optimizer even if the unknown true transition matrix has irrational entries. Choose a fixed deterministic solver and tie rule, so only the known inputs and cover observations specify the fitted policy. The block size $q$ is the least integer satisfying its cubic inequality and is computable by binary search. Find $D$ by multiplying the known rational $\rho$ until $T\rho^D\le1$. From a fit of bit length $b_Q$, compute $\pi=\omega/(1-\theta)$ and $\theta^t$ for $1\le t\le D$. Numerators and denominators of each predicted probability have $O((t+1)b_Q)$ bits by the redraw formula. This gives $O(s^2D)$ rational entries per edge with $D\le1+\Lambda\log T$.

In total there are $E$ fitting LPs, $kE$ local LPs for the rounded updates and $E$ final local LPs. For tolerance $\xi_0=1/T$, $k=O(L\log(2+n_V^2 L(1+\Delta_G)T))$. This bounds the work to turn cover counts into a scheduler in the stated bit model. Collecting the cover samples takes $\tau$ physical slots, and running for $T$ slots incurs $T$ per-slot decision costs. Dependence on numerical $\Lambda$ through $D$ is pseudo-polynomial in the binary encoding of $\Lambda$.
\fi
\ifdefined\fullpaper
\ifdefined\arxivpaper\else\IEEEtriggeratref{14}\fi
\else
\IEEEtriggeratref{9}
\fi

\end{document}